%% file: main.tex
\documentclass[reprint,amsmath,amssymb,aps,pra,superscriptaddress,nobalancelastpage]{revtex4-2}

\usepackage{booktabs}
\usepackage{physics2}
\usepackage{graphicx}
\usepackage{xcolor}
\usepackage{quantikz}
\usepackage[caption=false]{subfig}
\usepackage{siunitx}
\usepackage{hyperref}

\graphicspath{{figures/}}
\usephysicsmodule{ab,braket}
\DeclareMathOperator{\Li}{Li}

\def\BibTeX{{\rm B\kern-.05em{\sc i\kern-.025em b}\kern-.08em
    T\kern-.1667em\lower.7ex\hbox{E}\kern-.125emX}}

\newcommand{\rainsratio}{\mathcal{R}_\text{Rains}}
\newcommand{\simratio}{\mathcal{R}_{\text{sim}}}

\begin{document}
\title{Multiplexing requirements for entanglement distribution in distributed quantum computing}

\author{Ada Warren}
\affiliation{Department of Electrical \& Computer Engineering, University of Toronto, Toronto, ON, Canada}
\affiliation{IonQ Canada, Toronto, ON, Canada}

\author{Y. Batuhan Yilmaz}
\affiliation{Department of Electrical \& Computer Engineering, University of Toronto, Toronto, ON, Canada}
\affiliation{IonQ Canada, Toronto, ON, Canada}

\author{Johannes Borregaard}
\affiliation{IonQ Canada, Toronto, ON, Canada}

\author{Hans-Arno Jacobsen}
\affiliation{Department of Electrical \& Computer Engineering, University of Toronto, Toronto, ON, Canada}

\author{Aharon Brodutch}
\email{brodutch@ionq.co}
\affiliation{IonQ Canada, Toronto, ON, Canada}

\begin{abstract}
Fault-tolerant distributed quantum computers will require a steady supply of high-fidelity Bell pairs between quantum processing units, but hardware constraints limit the number of parallel interconnects. A central design question is how many interconnects a given entanglement distribution protocol and hardware configuration requires to produce distilled Bell pairs at a target rate and fidelity. Evaluating this across protocols with different generation and error rates typically requires detailed distillation simulations, which are computationally expensive. We show that Rains' bound, an upper bound on distillable entanglement, provides a useful, computationally inexpensive metric for comparing multiplexing requirements. We apply it to compare the double-click protocol, which relies on coincident photon pair detection, with a memory-assisted variant that allows for asynchronous photon detection to increase the generation rate at the cost of a higher error rate. Rains' bound predicts the parameter regimes where the rate gain outweighs the error penalty, leading to lower multiplexing requirements for the memory-assisted protocol. Gate-level simulations using the DEJMPS entanglement distillation protocol confirm this prediction, with the Rains-bound estimate of the relative multiplexing gain agreeing with the simulated ratio to within a factor of about 3. For a target rate of \qty{10}{\kilo\hertz} and final Bell pair infidelity below \qty{1}{\percent}, the simulations show more than an order-of-magnitude reduction in the number of interconnects required for the memory-assisted protocol at low photon arrival probabilities and low photon storage errors. 

\end{abstract}
\maketitle

\section{Introduction}
Scaling a monolithic quantum computer to utility scale is challenging due to hardware constraints such as manufacturing, cryogenic cooling, I/O control, limited connectivity, and inter-qubit crosstalk~\cite{krinner2019engineering,van2019impact,zhao2022quantum,bravyi2010tradeoffs,klimov2024optimizing,awschalom2021development,knollmann2026remote,monroe2014large}. A promising approach is to distribute computation across smaller quantum processing units (QPUs) connected by quantum interconnects that generate Bell pairs. The Bell pairs enable nonlocal operations, including logical gates between QPUs~\cite{menssen2026strategic,simmons2024scalable}, syndrome measurements on distributed logical qubits~\cite{singh2025modular}, and logical state teleportation~\cite{stack2026transversal}. Their performance depends on how quickly and reliably the entanglement can be generated across the interconnect~\cite{hughes2025trapped,main2025distributed,saha2025high,dobbs2025advantage,awschalom2021development,sinclair2025fault,menssen2026strategic,ainley2026error}.

High-rate entanglement generation is likely to require spatial multiplexing of the interconnects as the number of qubits per QPU grows~\cite{knollmann2026remote}. To reach the required fidelity, raw Bell pairs can be distilled~\cite{bennett1996purification,bennett1996mixed} or used with error-correcting codes to ensure faithful operation~\cite{sinclair2025fault,marqversen2026fault}. At the same time, physical constraints such as chip size and collection optics limit the number of parallel interconnects~\cite{knollmann2026remote}. A key design question is how many interconnects a given protocol and hardware configuration requires in order to deliver Bell pairs at a given target rate and fidelity. Metrics such as secret key rate~\cite{devetak2005distillation,erven2008entangled,peev2009secoqc}, fidelity--rate trade-offs~\cite{humphreys2018deterministic,stephenson2020high,inc2024distributed}, remote gate fidelity~\cite{inc2024distributed,feng2025chip}, and distillable entanglement~\cite{pirandola2015general,seshadreesan2019continuous,dhara2023entangling} have been considered to characterize a single interconnect, but not the system-level multiplexing requirement. Evaluating it across a range of parameters with detailed distillation simulations can be computationally expensive. 

Here, we use Rains' bound~\cite{rains1999bound,rains2001semidefinite}, an upper bound on distillable entanglement, to make a computationally inexpensive comparison of system-level multiplexing requirements across protocols and identify the regimes where each is advantageous. We apply the bound to compare a linear-optics double-click protocol with a memory-assisted variant. The double-click protocol is insensitive to phase fluctuations in the link, but its requirement for coincident detection of two photons limits the generation rate~\cite{hofmann2012heralded,ritter2012elementary,stephenson2020high,van2022entangling,main2025distributed}. Single-click protocols can increase the rate, but their fidelity depends on how well phase and recoil errors can be controlled~\cite{barrett2005efficient,hermans2023entangling,knollmann2026remote,apolin2026recoil}. We therefore focus on a memory-assisted variant of the double-click protocol that relaxes the coincidence requirement while retaining the double-click protocol's insensitivity to phase fluctuations. Coherent storage and asynchronous Bell state measurements (BSMs) have been demonstrated with silicon-vacancy (SiV) centers~\cite{bhaskar2020experimental}, and a recent trapped-ion--SiV link provides a further example of experimental progress in hybrid networking~\cite{hartung2026quantum}. The added memory errors of such approaches raise the question of how well the memory must perform for the rate increase to reduce the required multiplexing. We use Rains' bound to identify this crossover and compare its estimate of the relative multiplexing requirements with full-circuit simulations using the DEJMPS distillation scheme~\cite{deutsch1996quantum}. 

The Rains-bound analysis favors the memory-assisted protocol over a broad range of effective photon arrival probabilities and photon storage errors, including arrival probabilities of \qtyrange{1}{10}{\percent} and photon storage errors of \qtyrange{1}{10}{\percent}. The DEJMPS simulations show the same advantage in the low-arrival-probability, low-photon-storage-error regime, with more than an order of magnitude fewer interconnects for a target average rate of 10 kHz and final distilled-pair infidelity below \qty{1}{\percent}, relevant to fault-tolerant logical interconnects~\cite{marqversen2026fault}. Over the range of Fig.~\ref{fig:ratio_comparison} (photon storage error less than about \qty{5}{\percent}), the Rains-bound estimate of the relative multiplexing advantage agrees with the simulated ratio to within a factor of about 3. This shows that Rains' bound can be used to identify which entanglement distribution scheme is favored across a parameter range before performing detailed simulations to determine the specific number of interconnects. 

The rest of the paper is organized as follows: Sec.~\ref{sec:distillable_entanglement} introduces the theoretical tools such as distillable entanglement and Rains' bound, and explains the DEJMPS protocol for entanglement distillation; Sec.~\ref{sec:entanglement_distribution_protocols} explains the entanglement distribution protocols at the hardware level; Sec.~\ref{sec:err} specifies the error model; Sec.~\ref{sec:results} presents the results; and Sec.~\ref{sec:conclusions} concludes the paper with final remarks.  

\section{Distillable entanglement} \label{sec:distillable_entanglement}
The Bell pairs shared between QPUs facilitate a quantum channel~\cite{bennett1996mixed}. We can quantify the usefulness of the corresponding quantum channel by the distillable entanglement of the noisy quantum state $\rho$ that facilitates the channel. This quantity allows the performance of an interconnect to be assessed independently of the distillation protocol. One-shot distillable entanglement, $E^\delta_1(\rho)$~\cite{khatri2020principles,arnon2023computational}, quantifies the maximum number of Bell states with fidelity $\geq 1 - \delta$ that can be extracted from a single copy of $\rho$ using only local operations and classical communication (LOCC). Because the one-shot quantity depends on $\delta$ and on the number of qubits in $\rho$, it is common to use the asymptotic distillable entanglement~\cite{khatri2020principles},
\begin{equation}
    E_\infty(\rho)= \inf_{\delta \in (0,1]}\liminf_{N\rightarrow \infty} E^\delta_1\left(\rho^{\otimes N}\right)/N.
\end{equation}

Asymptotic distillable entanglement is weakly additive~\cite{donald2002uniqueness,eisert2006entanglement}, which can be seen by substituting $\rho^{\otimes k}$ into the definition:
\begin{align}
    E_\infty\left(\rho^{\otimes k}\right) &= \inf_{\delta \in (0,1]}\liminf_{N\rightarrow \infty} E^\delta_1\left((\rho^{\otimes k})^{\otimes N}\right)/N \nonumber \\
    &= \inf_{\delta \in (0,1]}\liminf_{N \rightarrow \infty} kE^\delta_1\left(\rho^{\otimes kN}\right)/(kN) \nonumber \\
    &= k E_\infty(\rho).
\end{align}
This property allows us to relate the amount of multiplexing required by one interconnect to that of another to generate equivalent amounts of entanglement.

Let $N_\infty(\rho_1)$ and $N_\infty(\rho_2)$ be the number of parallel channels per entangled bit (ebit) of distillable entanglement in the asymptotic limit for states $\rho_1$ and $\rho_2$, respectively, such that $E_\infty\left(\rho_1^{\otimes N_\infty(\rho_1)}\right)=E_\infty\left(\rho_2^{\otimes N_\infty(\rho_2)}\right)=1$. It directly follows from weak additivity that
\begin{equation}
    \frac{N_\infty(\rho_1)}{N_\infty(\rho_2)}=\frac{E_\infty(\rho_2)}{E_\infty(\rho_1)}.
\end{equation}
This identity ascribes a clear operational meaning to $E_\infty(\rho)$. However, since explicit analytical formulas for $E_\infty(\rho)$ are generally unknown, we focus on an upper bound.

While there are many upper bounds~\cite{vedral1997quantifying,horodecki2000asymptotic,christandl2004squashed}, Rains' bound~\cite{rains2001semidefinite}, $R(\rho)=\min_{\sigma} ( S(\rho \Vert \sigma) + \log_2 \operatorname{Tr}|\sigma^\Gamma| )$, is among the tightest known computable upper bounds on distillable entanglement for Bell-diagonal states. Here, $S(\rho \Vert \sigma)$ is the quantum relative entropy between states $\rho$ and $\sigma$, and $\sigma^\Gamma$ is the partial transpose of $\sigma$.  It can be shown~\cite{vedral1997quantifying,rains1999bound} that for a Bell-diagonal state $\rho = a \ketbra{\Psi^+}{\Psi^+} + b \ketbra{\Psi^-}{\Psi^-} + c \ketbra{\Phi^+}{\Phi^+} + d \ketbra{\Phi^-}{\Phi^-}$, Rains' bound takes a simple form:
\begin{equation}
    R(\rho) = \begin{cases}
        1 + \lambda \log_2{\lambda} + (1 - \lambda) \log_2(1 - \lambda) & \frac{1}{2} \leq 
    \lambda \leq 1 \\
        0 & 0 \leq \lambda < \frac{1}{2},
    \end{cases}
    \label{eq:rains}
\end{equation}
where $\lambda = \max(a, b, c, d)$. This simple form of Rains' bound allows a computationally inexpensive comparison between different entanglement distribution protocols.

While the theoretical limits bound the entanglement rate, the achieved rate in practice depends on the distillation protocol used~\cite{bennett1996purification,deutsch1996quantum}. To test the validity of the Rains-bound comparison, we run simulations with the DEJMPS protocol~\cite{deutsch1996quantum}. We implement this specific protocol due to its efficacy with a small number of Bell pairs. The protocol takes two noisy Bell pairs as inputs and uses $R_X(\pm \pi/2)$ gates, bilateral CNOTs, measurements, and classical communication to effectively perform a nonlocal parity check, consuming one pair in the process. For two Bell-diagonal inputs of equal fidelity above $\frac{1}{2}$, if the parity check succeeds, the remaining Bell pair has a higher fidelity than either input. This can be repeated to further improve fidelity up to a limit that depends on gate errors. Because DEJMPS is not an optimal protocol, it does not generally preserve distillable entanglement. Gate and measurement errors reduce the distilled entanglement further. As a result, DEJMPS generally diverges further from an ideal (asymptotically optimal) protocol as the number of distillation rounds increases. 

\section{Entanglement distribution protocols} \label{sec:entanglement_distribution_protocols}

\begin{table}[htbp]
    \caption{System parameters and operational ranges.}
    \label{tab:parameters}
    \begin{tabular*}{\linewidth}{@{\extracolsep{\fill}} l l @{}}
        \toprule
        \textbf{Parameter} & \textbf{Range} \\
        \midrule
        Time per attempt ($t_0$)        & \qtyrange{1}{10}{\micro\second} \\
        QPU lifetime ($\tau_i$)         & \qtyrange{0.01}{1}{\second} \\
        Nucleus lifetime ($\tau_n$)     & \qtyrange{0.1}{1}{\second} \\
        \addlinespace
        Photon arrival probability ($p_a$)                 & \numrange{0.01}{0.1} \\
        Ion preparation error probability ($\epsilon_p$)   & \numrange{0.01}{0.1} \\
        Two-qubit QPU gate error probability ($\epsilon_g$)  & \numrange{0.001}{0.01} \\
        Two-qubit memory gate error probability ($\epsilon_m$) & \numrange{0.001}{0.01} \\
        Photon storage error probability ($\epsilon_s$)    & \numrange{0.01}{0.1} \\
        Nanophotonic cavity reflectance ($r_C$)            & \numrange{0.5}{0.8} \\
        \bottomrule
    \end{tabular*}
\end{table}

\begin{figure}
    \centering
    \subfloat[Linear-optics double-click protocol.]{%
        \includegraphics[width=\linewidth]{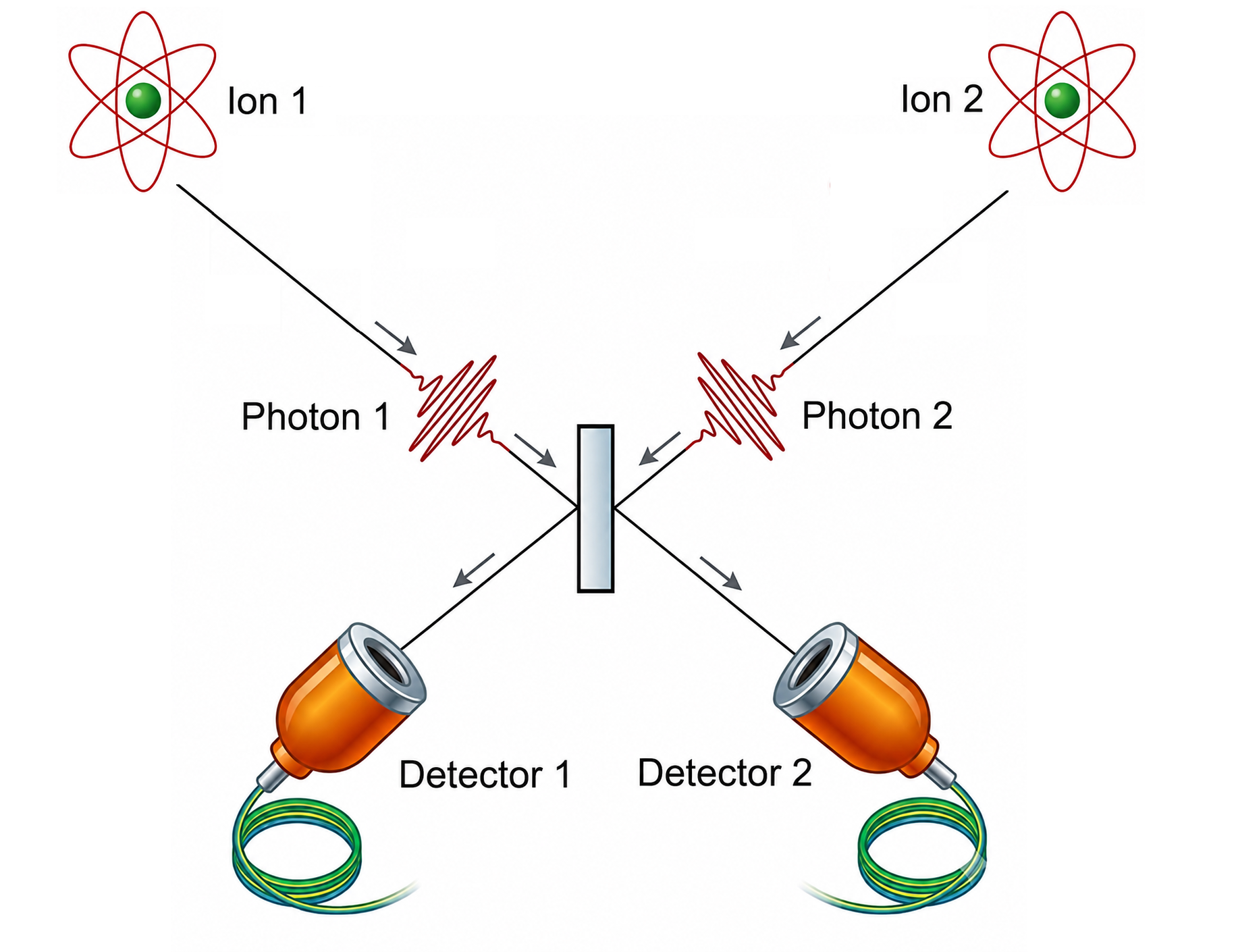}%
    } \par \medskip
    \subfloat[SiV memory-assisted protocol.]{%
        \includegraphics[width=0.8\linewidth]{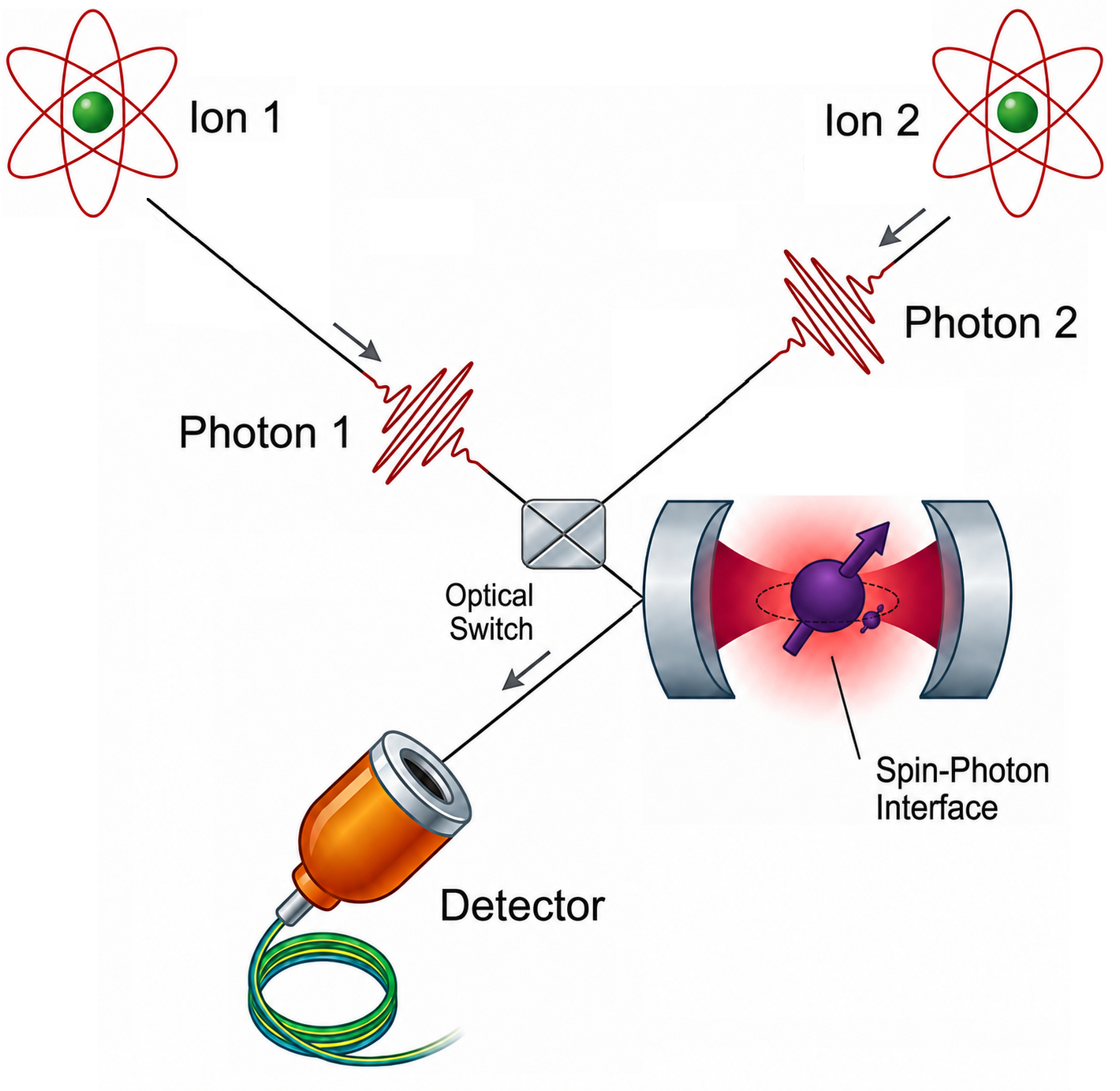}%
    }
    \caption{Schematics for the two entanglement distribution protocols: double-click (a) and memory-assisted (b).}
    \label{fig:protocol_cartoon}
\end{figure}

Entanglement distribution protocols are used to generate Bell pairs between two QPUs, Alice and Bob, usually with the help of an auxiliary device, Charlie (see Fig.~\ref{fig:protocol_cartoon}). In the multiplexed regime, the entanglement distribution protocol can be performed simultaneously on multiple lanes for Alice, Bob, and Charlie.  Each lane is assumed to carry out the protocols below independently of the others. 
We investigate two different entanglement distribution protocols, illustrated in Fig.~\ref{fig:protocol_cartoon}, which we refer to as the double-click (DC) and memory-assisted (MA) protocols. In both protocols, each QPU attempts to generate qubit--photon entanglement of the form $\ket{\Phi^+} = \frac{1}{\sqrt{2}}\ab(\ket{0}\ket{0}_{\text{ph}} + \ket{1}\ket{1}_{\text{ph}})$, where $\ket{0},\ket{1}$ are the states of the QPU qubit and $\ket{0}_{\text{ph}},\ket{1}_{\text{ph}}$ are the photonic qubit states. For atomic qubits, this can be achieved through different emission schemes, with the photonic qubit encoded, e.g., in polarization or time-bin states, depending on the QPU hardware~\cite{van2022entangling,Lintao2025,Chiarella2025,saha2025high}. For our purposes, we abstract away the details of the specific generation and conversion schemes and describe generation at the system level through the fidelity of the generated state and the success probability of a generation attempt, as detailed below.

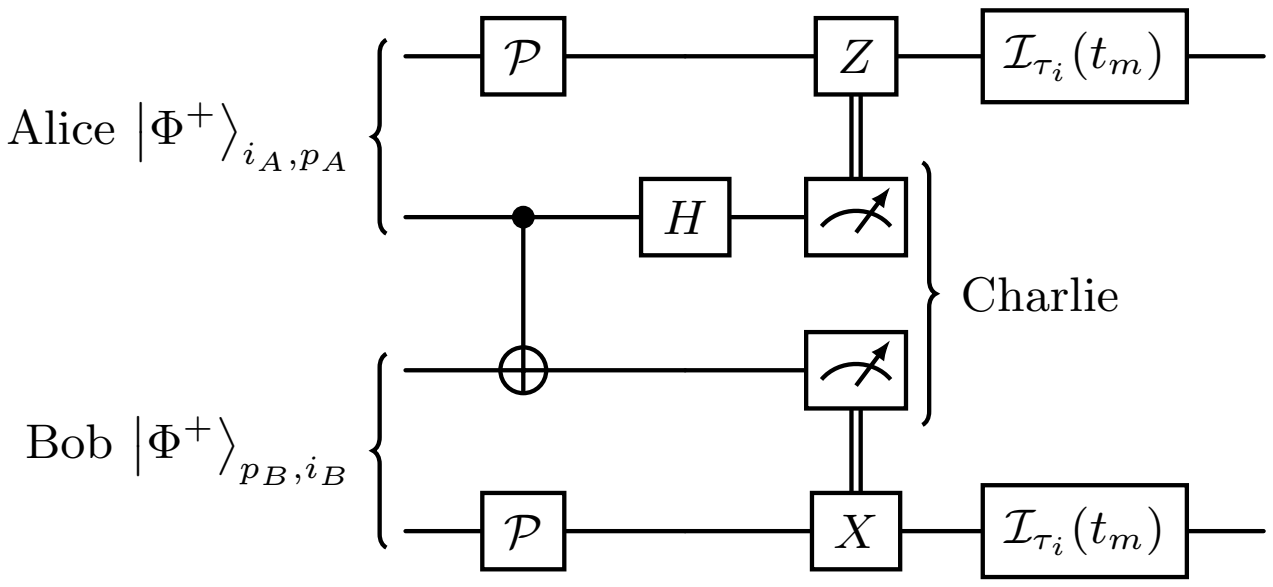
\begin{figure}
    \centering
    \resizebox{\linewidth}{!}{\input{figures/DC-circuit}}
    \caption{Circuit diagram for the linear-optics double-click protocol. First and fourth rails represent Alice's and Bob's QPU qubits, $i_A$ and $i_B$; second and third rails represent Alice's and Bob's photons, $p_A$ and $p_B$. In addition to the error channels shown, each measurement suffers a bit-flip error with probability $\epsilon_g / 10$. Pauli gates conditioned on measurements are assumed to be implemented via error-free frame tracking.}
    \label{fig:linoptdiag}
\end{figure}

In the DC protocol~\cite{van2022entangling}, Charlie performs a partial BSM on the photons. The photons from the two QPUs must be indistinguishable in all degrees of freedom other than their time bins, and synchronized so that corresponding time bins overlap at a 50/50 beam splitter. The output photons are measured using time-resolved detectors. When the photons are detected in different time bins, the detection pattern distinguishes the $\ket{\Psi^\pm} = \frac{1}{\sqrt{2}}\ab(\ket{01}_{\text{ph}} \pm \ket{10}_{\text{ph}})$ Bell states. When they are detected in the same time bin, the result is inconclusive and the attempt is discarded. Thus, even in the absence of loss and noise, the protocol succeeds with probability \qty{50}{\percent}. 

\begin{figure*}
    \centering
    \resizebox{\linewidth}{!}{\input{figures/MA-circuit}}
    \caption{The circuit diagram for the memory-assisted protocol. First and sixth rails represent Alice's and Bob's QPU qubits, $i_A$ and $i_B$; second and fifth rails represent Alice's and Bob's photons, $p_A$ and $p_B$; third and fourth rails represent the nuclear and electronic spin degrees of freedom of the SiV memory, $n$ and $e$. $t_{\text{W}}$ denotes the time spent idle between the arrivals of Alice's and Bob's photons, and $t_m$ is the time spent idle between the establishment of the shared Bell pair and its consumption as a distillation input. Some noisy channels have been omitted for the sake of visual clarity. In addition to the error channels shown, the SiV--photon CZ gates are followed by a depolarizing error on the electron spin with probability $\epsilon_s$, the SWAP and CNOT gates acting between the SiV spins are followed by a depolarizing error on each spin with probability $\epsilon_m$, and Hadamard gates on the SiV spins are followed by depolarizing errors with probability $\epsilon_m / 10$. During preparation, one depolarizing idle channel with error probability $\epsilon_m/100$ is applied to each of the nuclear and electronic spins. SiV spin measurements also suffer bit-flip errors with probability $\epsilon_m / 10$, as do photon measurements with probability $\epsilon_g / 10$. Pauli gates conditioned on measurements are assumed to be implemented via error-free frame tracking.}
    \label{fig:memdiag}
\end{figure*}
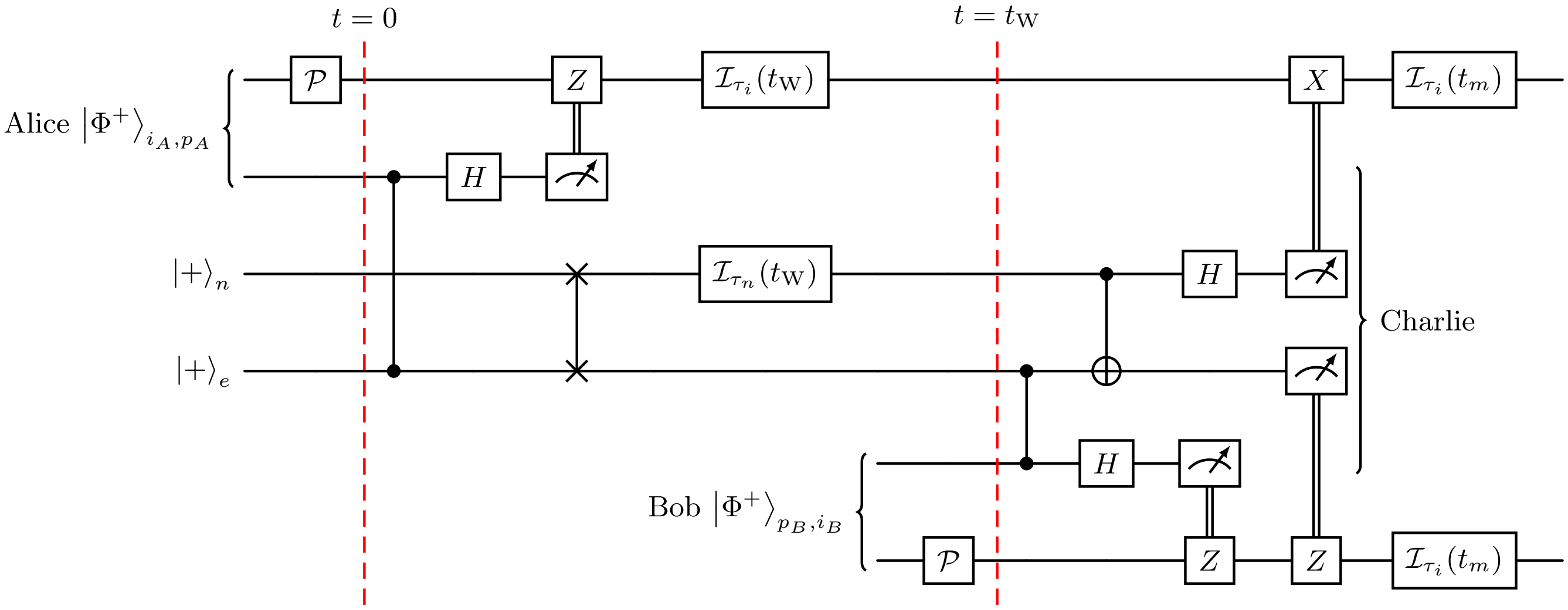

For the MA protocol, Charlie uses a quantum memory to store the photons before performing the Bell state measurement. We consider the use of an SiV center in a diamond nanophotonic cavity. Use of the isotope $^{29}$Si provides access to both an electronic spin qubit with optical coupling to the cavity field and a nuclear spin that can act as a longer-lived memory qubit~\cite{bhaskar2020experimental,nguyen2019quantum}. High-fidelity single- and two-qubit gates on the spin qubits can be implemented with microwave and radio-frequency control. 

We consider the use of an overcoupled cavity to enable a phase-based entangling gate between the photon and the electronic spin qubit~\cite{duan2004scalable,beukers2024remote,Reiserer2014,Tiecke2014}. The cavity is overcoupled with a high rear reflectance such that a fraction $r_C$ of all incident photons is reflected back out of the cavity. The cavity is tuned such that, ideally, photons reflected from the cavity acquire a relative phase shift of $\pi$ depending on the electronic spin state. This interaction implements a CZ gate between the photon and the electronic spin. A subsequent measurement of the photon in the $X$ basis heralds the transfer of the photonic qubit information to the electronic spin, which can subsequently be transferred to the nuclear spin.

When Alice and Bob wish to establish shared entanglement, Alice begins by preparing QPU--photon Bell states and attempts to send the photons to Charlie while Bob sits idle. Meanwhile, Charlie initializes his memory in anticipation of storing an incoming photon. To guard against decoherence and photon loss between the memory and the detector, each time Charlie fails to herald the arrival of a photon, he reinitializes his electron spin before the next photon is set to arrive. This is repeated until storage of Alice's photon is successfully heralded. Charlie then uses microwave control pulses to transfer the stored information to the nuclear spin~\cite{stas2022robust}, at which point Charlie announces the successful storage to Alice and Bob. Bob now begins preparing QPU--photon Bell states and sends the photons to Charlie while Alice sits idle. Again, each time Charlie fails to herald the storage of Bob's photon, he reinitializes the electron spin, while ideally preserving the state of the nuclear spin. Eventually, storage of Bob's photon in the electron spin is successfully heralded. Charlie then uses microwave control pulses and electron spin measurements to carry out a BSM between his two spins~\cite{zukowski1993event}.

\section{Error model} \label{sec:err}
Imperfect gates, photon loss, and environmental noise reduce the fidelity of the Bell pairs during distribution and distillation. In both protocols, we consider three main sources of error---preparation error, gate and measurement error, and idling error---which are captured by nine physically relevant parameters with typical ranges shown in Table~\ref{tab:parameters}. While the exact form of these error channels depends on detailed device physics, for the purposes of our simulations, all will be treated as simple uncorrelated single-qubit depolarizing channels applied to all relevant qubits with the exception of measurement errors, which are modeled as classical bit flips. The depolarizing channel is given by: 
\begin{equation}
    \mathcal{D}(\rho, \epsilon) = \ab(1 - \epsilon) \rho + \frac{\epsilon}{3}\ab(X \rho X + Y \rho Y + Z \rho Z),
\end{equation}
where $\rho$ is the density matrix describing the input state, $\epsilon$ is the total probability of the qubit suffering an error, and $X$, $Y$, and $Z$ are the single-qubit Pauli gates acting on the relevant qubit. The properties of maximally entangled Bell states allow any errors acting on the photonic qubits to be replaced with corresponding errors acting on their QPU partners, so, without loss of generality, we assume no errors are suffered by the photonic qubits besides loss and measurement error. We also assume Alice's and Bob's systems and connections to Charlie are identical. Preparation errors for Alice's and Bob's QPU qubits are introduced with the channel $\mathcal{P}(\rho) = \mathcal{D}(\rho, \epsilon_p)$. Each two-qubit gate acting on the QPU is accompanied by a depolarizing channel $\mathcal{D}(\rho, \epsilon_g)$ acting on each involved qubit, each single-qubit gate is accompanied by a depolarizing channel $\mathcal{D}(\rho, \epsilon_g / 10)$, and any qubits not otherwise acted upon while gates are being applied to other qubits are sent through a depolarizing channel $\mathcal{D}(\rho, \epsilon_g / 100)$ to account for idling errors while Alice and Bob perform computations. Each single-qubit measurement is similarly subject to a bit-flip error with probability $\epsilon_g / 10$. While Alice and Bob work on establishing shared Bell pairs, previously established pairs typically sit idle and suffer depolarizing errors with lifetime $\tau_i$; if they sit idle for a time $t$, we apply the depolarizing channel $\mathcal{I}_{\tau_i}(\rho, t) = \mathcal{D}\ab(\rho, \frac{3}{4}\ab(1 - e^{-t / \tau_i}))$. This simple noise model~\cite{dobbs2025advantage,tripier2026fault} is motivated by recent hardware demonstrations~\cite{chen2024benchmarking,hughes2025trapped,an2022high}.

Low collection efficiencies, fiber losses, and imperfect optical elements reduce the probability that a photon sent by Alice or Bob makes it to Charlie and is subsequently able to be used in a successful BSM. This impacts the rate at which Alice and Bob can generate shared Bell pairs and thus the amount of time already-prepared pairs sit idle. We assume that for either protocol, any given photon transmitted by either Alice or Bob successfully arrives at Charlie with probability $p_a$. Detector efficiencies are also assumed to be the same for either protocol, and so these can also be absorbed into the definition of $p_a$. Other sources of photon loss and the conditions under which Charlie successfully makes a BSM differ between the two protocols and will be discussed further below.

We assume that under the double-click scheme, there are no additional losses or failure conditions beyond the intrinsic \qty{50}{\percent} efficiency of the partial BSM. Thus, for any given attempt by Alice and Bob to establish a shared Bell pair, the probability of success ends up being $p_{\text{DC}} = p_a^2 / 2$, independent of any other variables. The expected time required to successfully generate a shared Bell pair is then $\braket[1]{t}_{\text{DC}} = t_0 / p_{\text{DC}} = 2 t_0 / p_a^2$, where $t_0$ is the time required for a single attempt. As no additional errors are suffered during pair distribution, the infidelity of the shared pairs just after generation is due to the state preparation error and the photon measurement error, though these pairs are then subject to idle errors while additional Bell pairs are being generated. We assume perfectly indistinguishable photons. Errors related to mode mismatch, which would impact the double-click scheme, can be absorbed into an effective $\epsilon_p$; however, these are assumed to be small. An example circuit diagram for the double-click protocol is shown in Fig.~\ref{fig:linoptdiag}. 

We also assume that all sources of photon loss specific to the memory-assisted scheme can be absorbed into an appropriate redefinition of the reflectance $r_C$, so that the probability of successful heralded storage of a photon state is $p_{\text{MA}} = p_a r_C$. A critically coupled SiV device has demonstrated a spin-averaged cavity reflectance of 0.493~\cite{bhaskar2020experimental}, while the hybrid ion–SiV experiment achieved a combined memory coupling and reflection efficiency of 0.349(11)~\cite{hartung2026quantum}. We explore effective reflectances $r_C = \numrange{0.5}{0.8}$ to assess the potential gain from an overcoupled phase gate, which can reflect photons in both spin states~\cite{hartung2026quantum,nguyen2019quantum,beukers2024remote}. The upper end of this range assumes low loss throughout the memory interface. As Charlie must successfully store a photon first from Alice and then from Bob, assuming the same attempt rate as in the double-click scheme, the expected time required to successfully generate a shared Bell pair is $\braket[1]{t}_{\text{MA}} = 2 t_0 / p_{\text{MA}} = 2 t_0 / (p_a r_C)$, so the average generation rate of the memory-assisted scheme will be greater than that of the double-click scheme by a factor of $r_C / p_a$.

This faster pair generation does come at a cost, however. Unlike in the double-click scheme, there are several new sources of error introduced by Charlie's equipment in the memory-assisted scheme. Imperfect qubit and optical control, imperfect calibration of the photon--SiV CZ gate, electron spin readout errors, unwanted interaction between the electron and nuclear spins, and finite spin lifetimes all introduce error channels impacting the memory that are not otherwise present in the double-click scheme~\cite{stas2022robust,beukers2024remote,hartung2026quantum}. Additionally, whereas in the double-click scheme both photons arrive simultaneously and so the ions are always freshly prepared on success, in the memory-assisted scheme, the party whose photon arrives first and is stored in the nuclear spin spends some time $t_{\text{W}}$ waiting for the heralded storage of the second photon. Given the probability of heralded storage, we see that the expected waiting time is $\braket[1]{t}_{\text{W}} = t_0 / p_{\text{MA}}$. We account for any errors associated with the heralded storage of a photon with the storage error channel $\mathcal{D}(\rho, \epsilon_s)$ applied to the electron spin after the photon state is stored.
 
Other errors can be taken into account with gate error channels applied to the memory spin qubits just as for the QPU qubits. Again, we condense these other error sources into three error channel types. Imperfect control and time spent idle during operations on the memory can be incorporated into gate errors as in the case of the ions, with depolarizing channels $\mathcal{D}(\rho, \epsilon_m)$, $\mathcal{D}(\rho, \epsilon_m / 10)$, and $\mathcal{D}(\rho, \epsilon_m / 100)$ applied after each two-qubit gate, single-qubit gate, and identity acting on the memory qubits only, respectively, and electron spin readout errors can be incorporated with a bit-flip error applied before measurement with probability $\epsilon_m / 10$. Similar to the idling QPU qubits, errors accumulated by the nucleus while waiting for the arrival of a photon are incorporated with a memory idling channel $\mathcal{I}_{\tau_n}(\rho, t_\text{W})$, where $\tau_n$ is the nuclear spin lifetime. Finally, as one electron spin reset occurs for every attempt at photonic qubit storage, errors suffered by the nucleus due to unwanted spin--spin interactions during electron reset can be incorporated with a suitable redefinition of the nuclear spin lifetime $\tau_n$. In reality, spin--spin interactions in SiV centers are such that the errors suffered by the nucleus during failed attempts at photon storage are dependent on the electron spin state~\cite{stas2022robust}, so nuclear errors on electronic reset in real devices can be higher or lower depending on the measured state of the electronic spin. For our purposes, we elect to simply take the average error suffered by the nucleus and incorporate that into the redefinition of $\tau_n$ rather than treating each outcome separately during simulations. An example circuit diagram for the memory-assisted protocol is shown in Fig.~\ref{fig:memdiag}.

\section{Results and discussion} \label{sec:results}
We analyze and compare the two pair-distribution protocols with two types of simulations. The Rains-bound simulations simulate probabilistic generation of shared entanglement and the associated noise and use Rains' bound to estimate the total distillable entanglement of the distributed Bell pairs. Rains' bound is cheap to compute, but it ignores many of the details, such as the distillation protocol used. For a more concrete comparison, we also perform gate-level simulations including DEJMPS distillation following entanglement distribution.

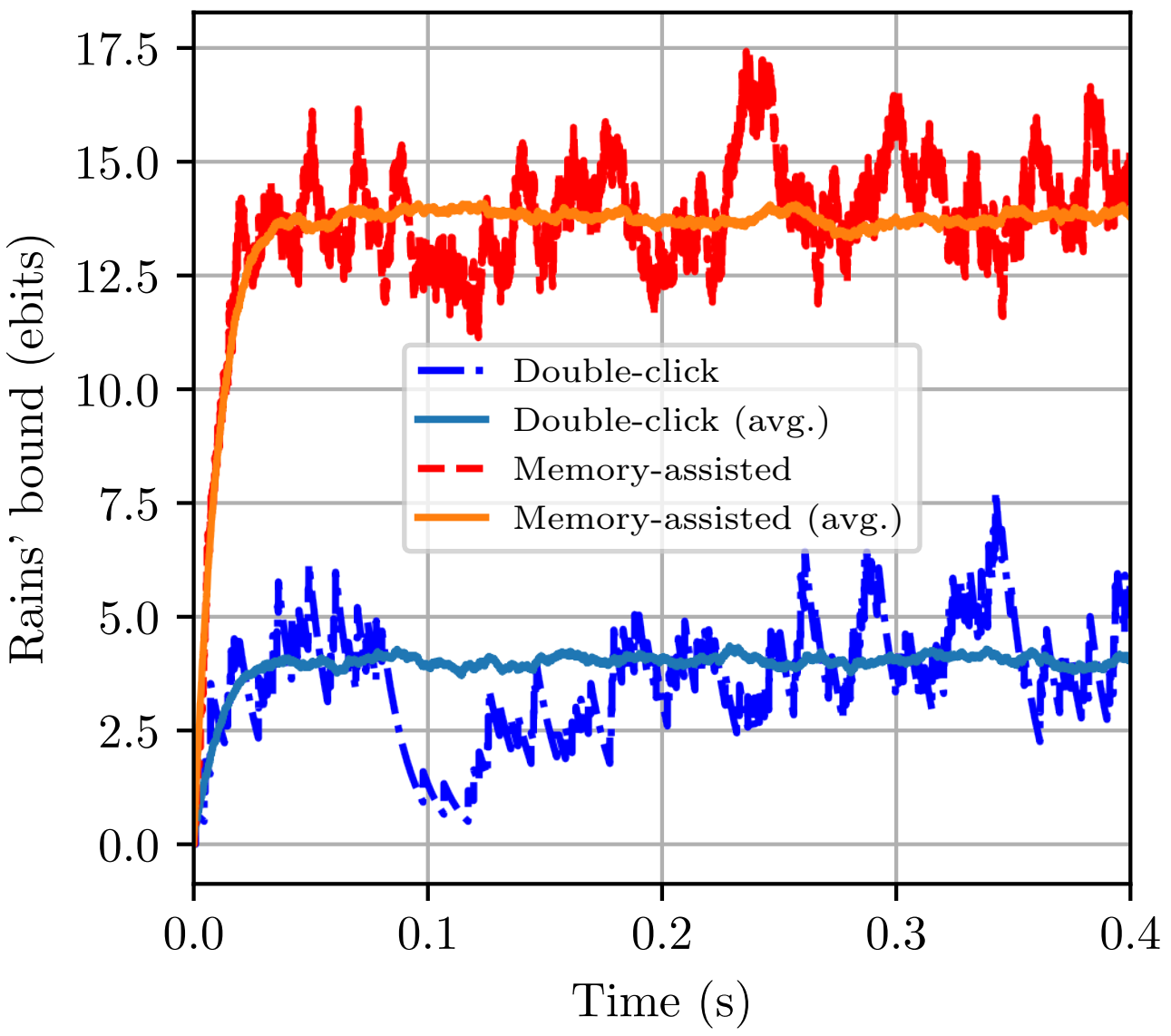
\begin{figure}
    \centering
    \input{figures/ebits_vs_time.pgf}
    \caption{Time-dependent simulation of pair generation. A representative evolution of Rains' bound is plotted for both protocols, illustrating the gap over time. Solid lines show the average of 100 trials. The simulation parameters are set as follows: $p_a = 0.1$, $t_0 = \qty{10}{\micro\second}$,   $\tau_n = \tau_i = \qty{100}{\milli\second}$, $\epsilon_s = \epsilon_p = 0.03$, $\epsilon_g = \epsilon_m = 0.001$, and $r_C = 0.5$.}
    \label{fig:R_vs_time}
\end{figure}

\begin{figure}
    \centering
    \input{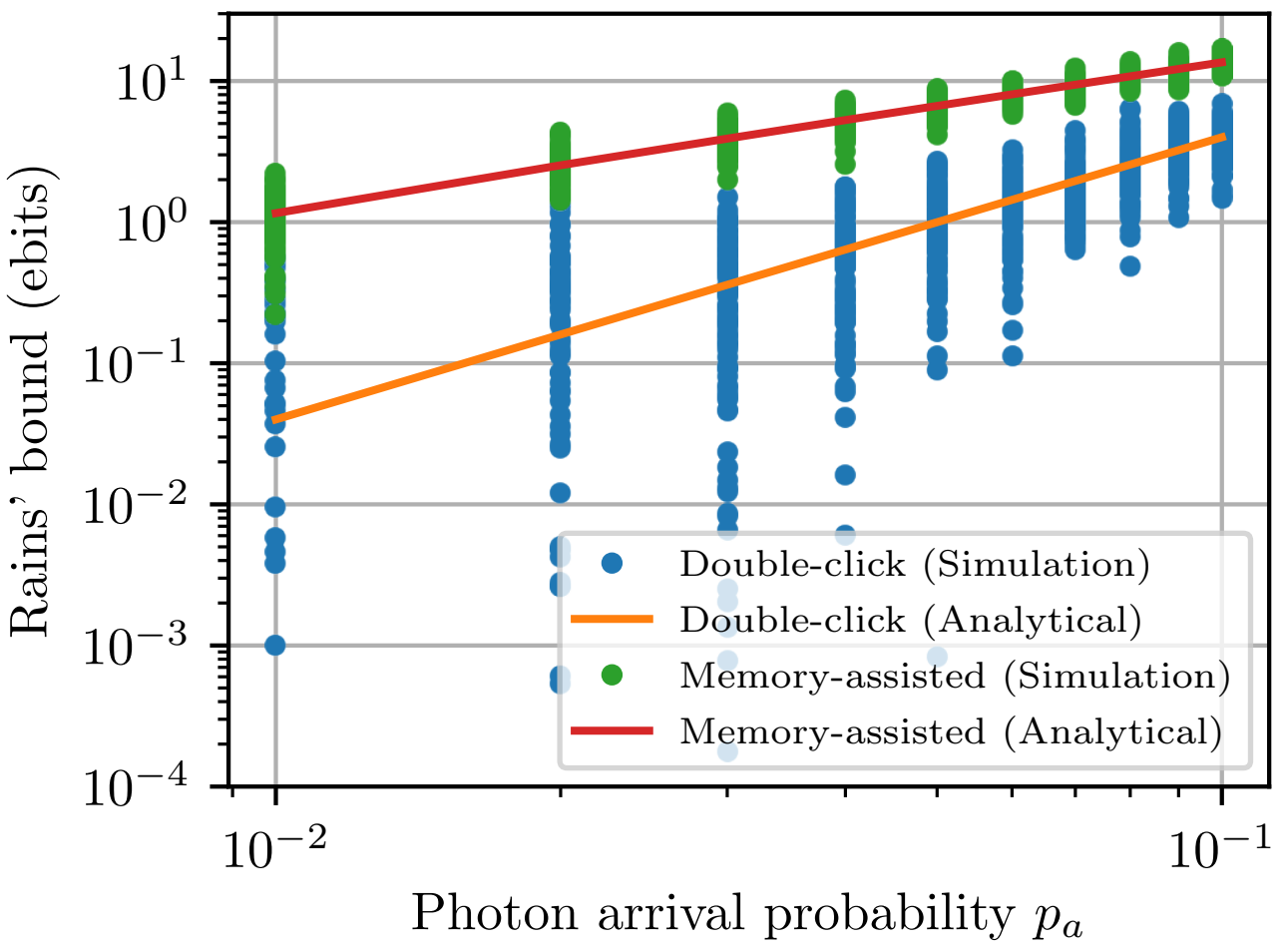}
    \caption{Rains' bounds versus $p_a$ after \qty{0.1}{\second} of entanglement distribution. Solid lines display the analytical bounds, while markers indicate the results of 100 simulation trials for each value of $p_a$ across both protocols. The other simulation parameters are the same as those in Fig.~\ref{fig:R_vs_time}.}
    \label{fig:steadystate}
\end{figure}

\begin{figure*}
    \centering
    \input{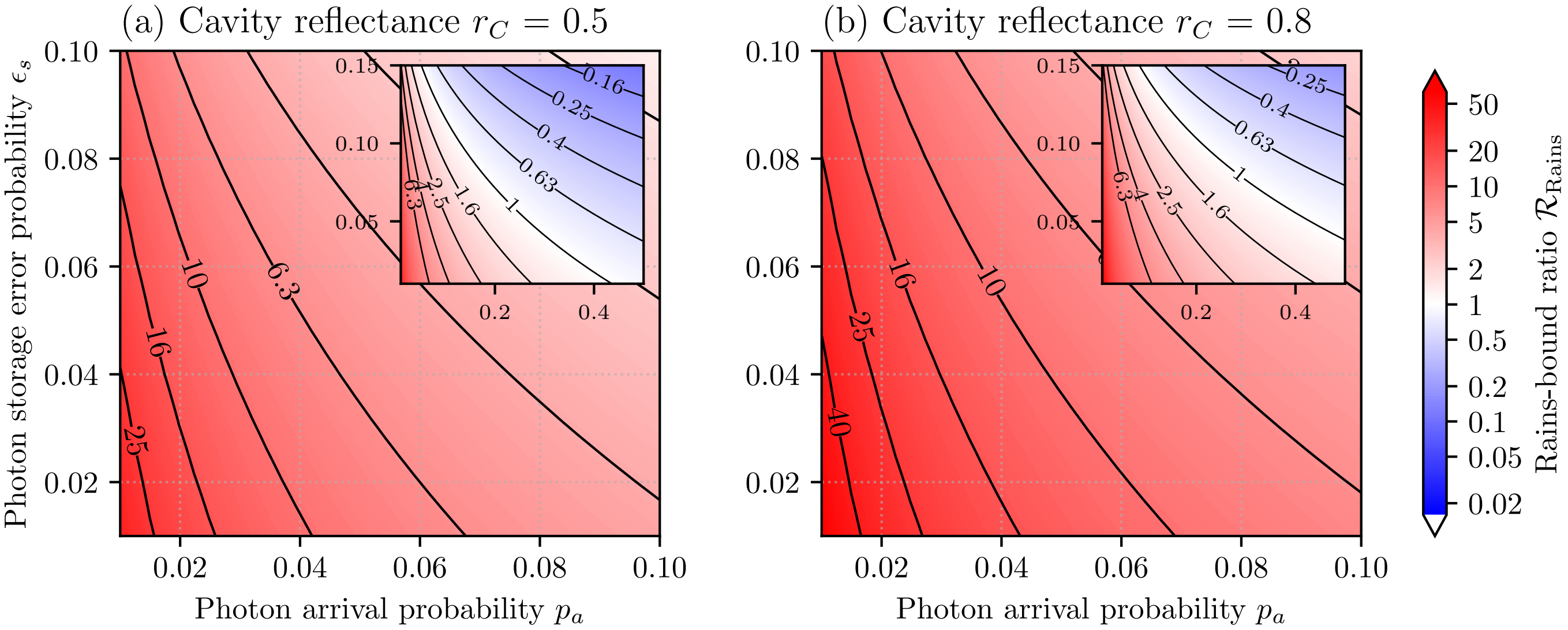}
    \caption{Ratio of Rains' bounds plotted on a logarithmic scale. Regions where Rains' bound on the memory-assisted protocol's output state is larger are shown in red, while smaller values are shown in blue. Insets display the same quantity over a broader region of the parameter space.  The simulation parameters other than $\epsilon_s$, $r_C$, and $p_a$ are the same as those in Fig.~\ref{fig:R_vs_time}.}
    \label{fig:RainsRains}
\end{figure*}

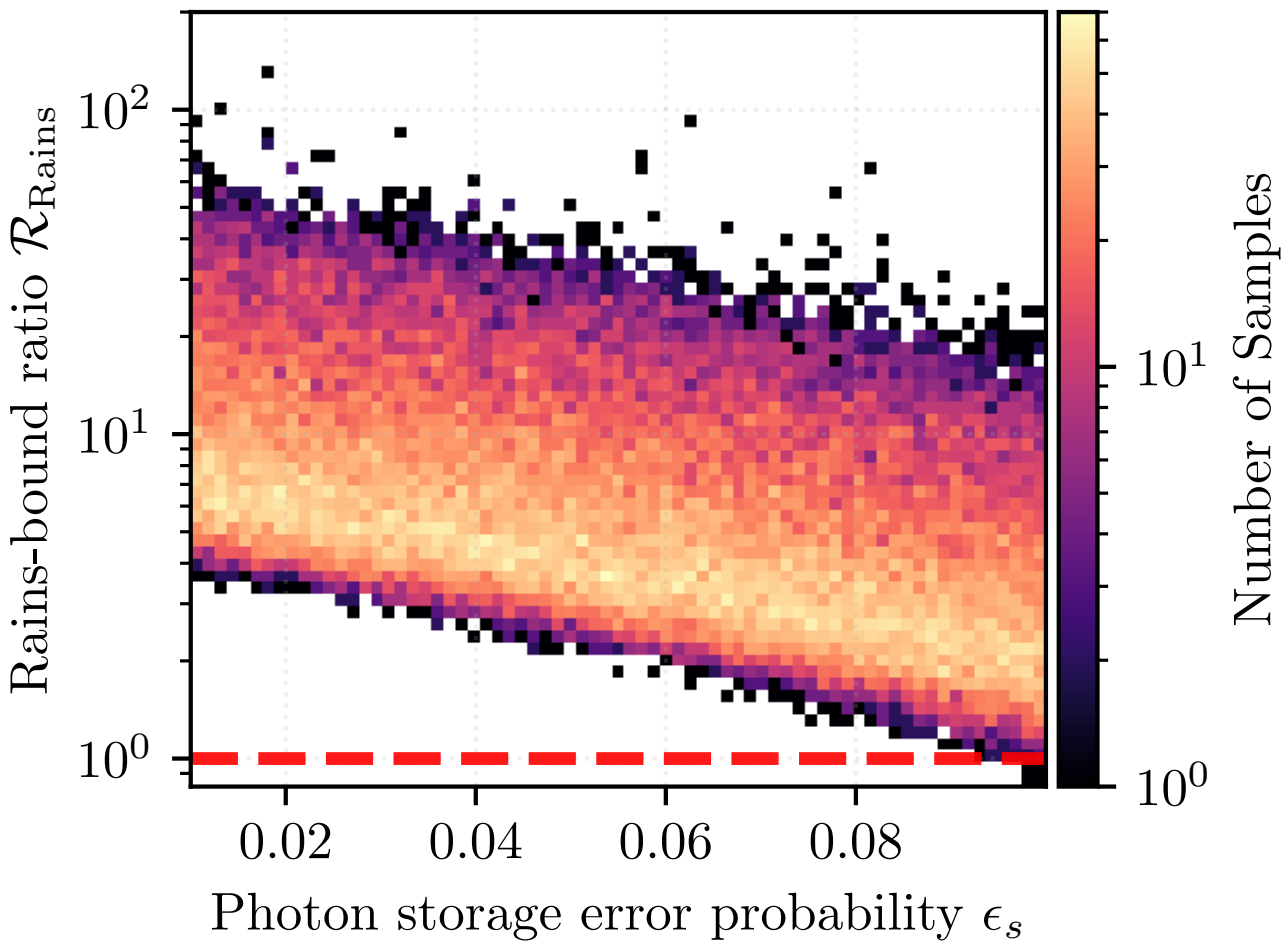
\begin{figure}
    \centering
    \input{figures/randparam_rains_heatmap.pgf}
    \caption{Simulation results with randomized parameters. The $y$-axis shows the ratios of Rains' bounds achieved by the memory-assisted and double-click protocols, averaged over 100 simulations. The red dashed line shows where the ratio is equal to 1. The color scale shows the number of samples that achieve the ratio at that point.}
    \label{fig:randparam}
\end{figure}

\subsection{Rains-bound simulations}
We simulate pair generation between Alice and Bob as probabilistic, with successful photon heralding events sampled from a geometric distribution $P(t_{\text{arrival}} = n t_0) = (1 - p)^{n - 1} p$, where $p = p_{\text{DC}}$ for the double-click protocol and $p = p_{\text{MA}}$ for the memory-assisted protocol. We calculate Rains' bound for the output states of both protocols to quantify their potential relative performance for a given choice of parameters. Because we assume only depolarizing noise, states remain Bell-diagonal, so Rains' bound can be calculated from the fidelity using Eq.~\eqref{eq:rains}. We abstract away the circuit evolution, calculating the fidelity of each generated pair from the net effect of all error sources determined by the parameters in Table~\ref{tab:parameters}. Pairs are assumed to be stored throughout the simulation, with their fidelities decaying over time based on the ion lifetime.

Rains' bound for all shared pairs increases when a new pair is generated and decays due to depolarization while waiting for the next pair. Eventually, the gain from new pairs balances the loss to decoherence, and Rains' bound settles around a steady-state value. Rains' bound over time in a representative time-dependent simulation is shown in Fig.~\ref{fig:R_vs_time}. Our assumption is that in the asymptotic regime we begin distillation once enough pairs are available and that the number of lanes is adjusted so that there is sufficient distillable entanglement at the steady state. 

The expected steady-state value of Rains' bound for all shared pairs can be approximated with an analytical upper bound shown in Appendix~\ref{appA}. Figure~\ref{fig:steadystate} compares the analytical bound with the steady-state simulation results. Each point denotes Rains' bound evaluated after a simulated \qty{0.1}{\second} of entanglement distribution. The 100 trials shown at each value of $p_a$ scatter around the analytical bound. The memory-assisted and double-click protocols follow a linear and quadratic trend with respect to $p_a$, respectively, as expected. With the chosen parameters, the memory-assisted protocol shows a clear advantage.

We plotted the ratio of the analytical bounds $\rainsratio$ for both protocols for a range of $p_a$ and $\epsilon_s$ in Fig.~\ref{fig:RainsRains}, using the expected wait time $\braket[1]{t}_{\text{W}}$ in the calculation of the memory-assisted protocol's fidelity. The difference is more pronounced at smaller $p_a$ and $\epsilon_s$. This is expected because the success probability of the double-click protocol decreases at a faster rate than that of the memory-assisted protocol with decreasing $p_a$, and smaller $\epsilon_s$ improves the performance of the memory-assisted protocol. We make a similar comparison using the hashing bound~\cite{bennett1996mixed} (a lower bound on distillable entanglement) in Appendix~\ref{appB}.

To see how the two protocols compare across the parameter space, we ran simulations over \num{50000} randomly sampled parameter sets. In each set, every parameter was drawn uniformly at random, on a linear scale, from the range given in Table~\ref{tab:parameters}. Then, 100 simulations were run for each set, with each simulation running for a total time of $\num{40000} t_0$. The ratios of Rains' bounds, averaged over the 100 simulations, are plotted in Fig.~\ref{fig:randparam}. In most cases, this ratio is above 1 (dashed red line), indicating an advantage for the MA protocol.

\subsection{Gate-level simulations}

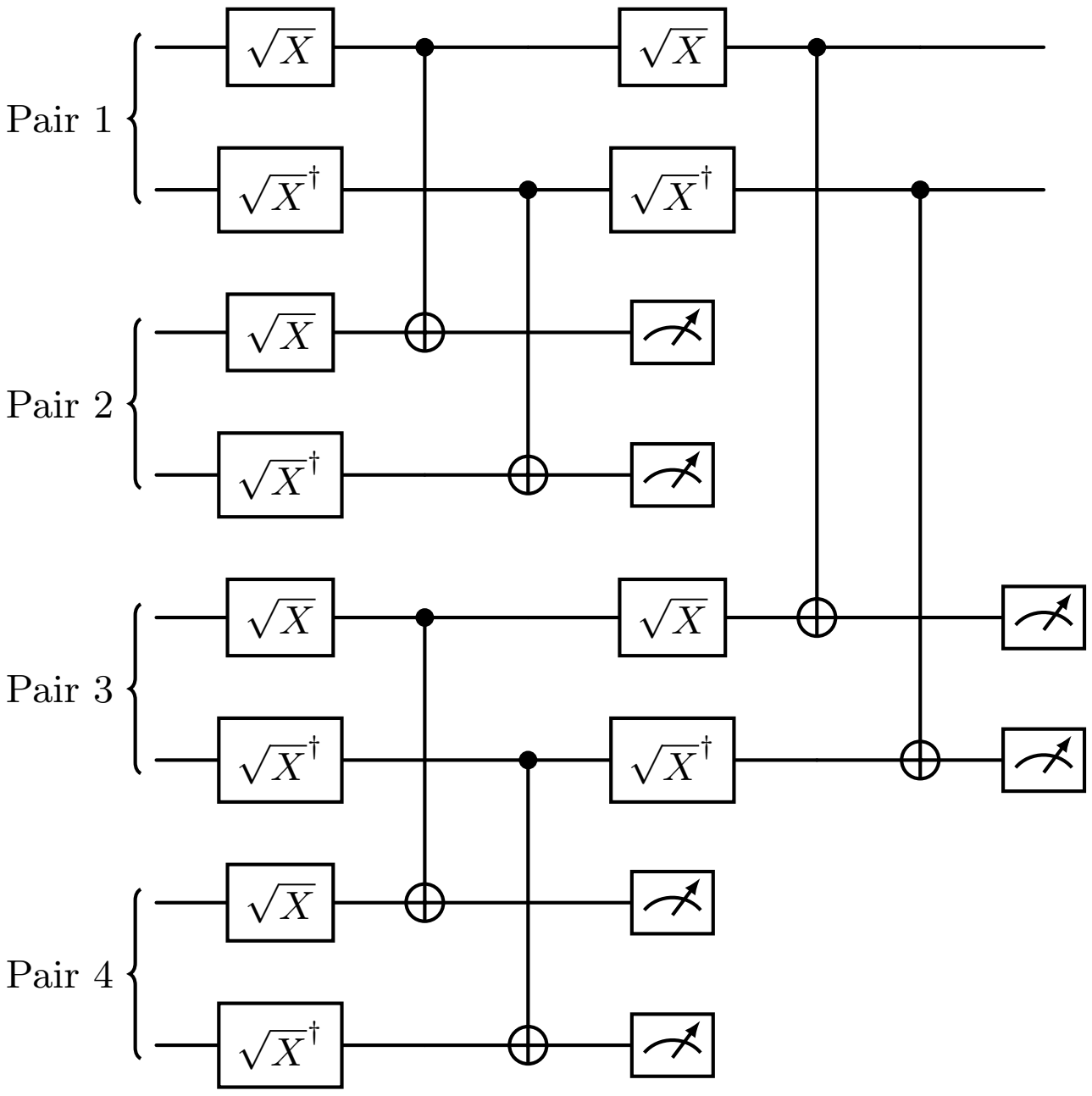
\begin{figure}
    \centering
    \resizebox{\linewidth}{!}{\input{figures/DEJMPS-circuit}}
    \caption{Circuit showing two successive rounds of DEJMPS distillation as used in our gate-level simulations. Within each pair, the upper and lower rails represent Alice's and Bob's qubits, respectively. Input pairs come from the entanglement distribution protocol and are ordered from most to least recently arrived, i.e., pair 4 has been idle following initial pair generation the longest. Pair 1 is retained as successfully distilled only if all pairs of measurements have even parity; otherwise, it is discarded. Gate noise channels are not shown to simplify the diagram. Every CNOT is followed by a depolarizing error on each qubit with probability $\epsilon_g$, each single-qubit gate is followed by a depolarizing error with probability $\epsilon_g / 10$, and each measurement suffers a bit-flip error with probability $\epsilon_g / 10$.}
    \label{fig:DEJMPS}
\end{figure}

In the gate-level simulations, because the distribution and distillation subcircuits, as well as the error channels, are all in the Clifford group, we can exactly simulate all of the error channels encountered by Alice, Bob, and Charlie through entanglement generation and distillation at the gate level using Stim~\cite{gidney2021stim}. In each simulation, we assume that the three have a fixed number of interconnects that they use simultaneously for entanglement generation. Once per attempt time $t_0$, Alice or Bob attempts to send a photon to Charlie via each interconnect. Each such attempt has a probability of successfully heralding either a successful storage or a successful pair generation. Alice and Bob then use successive rounds of 2-to-1 DEJMPS distillation to refine the fidelity of their entangled pairs as shown in Fig.~\ref{fig:DEJMPS}.

To construct a circuit, we independently sample arrival times for each lane as before until sufficiently many pair-distribution events have been accumulated. For each pair-distribution event, we insert a pair-preparation subcircuit, accounting for all relevant errors based on the timing of the sampled heralding events. For each distillation round, we insert successive layers of DEJMPS subcircuits (Fig.~\ref{fig:DEJMPS}), accounting for gate and measurement noise. We then add an error-free Bell state measurement of each final distilled pair.

Once we have constructed a circuit, we draw \num{1000} measurement shots. For each shot, we count how many of the final measured pairs would have been retained based on the corresponding DEJMPS target pair measurements, and then how many of those retained pairs would be found in the correct $\ket{\Phi^+}$ state based on the final Bell state measurement. For a given set of parameters, we take the sums of these over all shots of sufficiently many randomly generated circuits to get robust statistics, then take their ratio to be the average fidelity of the pairs produced. To get the average generation rate, we assume that the time spent during distillation is negligible, sum the average number of pairs generated per shot over all circuits, and divide by the total time spent generating entanglement over all circuits.

If, during an individual 2-to-1 distillation, Alice and Bob measure a target pair to have odd parity, the corresponding control pair is discarded and cannot be used as an input for later rounds. Realistically, if Alice and Bob have sufficient control conditioned on mid-circuit measurements, they would simply discard such a pair and proceed to later rounds with all of their remaining successfully distilled pairs. This is not something that can be easily simulated using a fixed distillation circuit, so for simplicity, when any individual 2-to-1 distillation associated with a given final pair fails, we take it to be a complete loss of the final pair and effectively discard all of the inputs. Lower initial fidelities require more rounds of distillation to reach the target threshold, the number of individual distillations needed grows exponentially with the number of rounds, and the probability that an individual distillation succeeds goes as the square of the input fidelities. This severely reduces the probability of a successful distillation as the initial pair fidelity decreases, making this a very inefficient distillation protocol when the initial fidelity is low. 

As the number of rounds of distillation increases, final pair fidelity becomes limited by QPU gate errors, and further distillation becomes pointless. As such, Alice and Bob always aim to do the minimum number of rounds to reach a distilled-pair infidelity less than $10 \epsilon_g$. Using a fixed distillation circuit, however, means that the number of DEJMPS rounds must be chosen up front, before the average fidelity of the final distilled pairs is known. To find the minimum number of rounds, we iteratively calculate statistics over many circuits for a given set of fixed parameters, increasing the number of rounds of distillation as we go, until we find the smallest number of rounds that yields an average infidelity below our chosen threshold.

\begin{figure}
    \centering
    \input{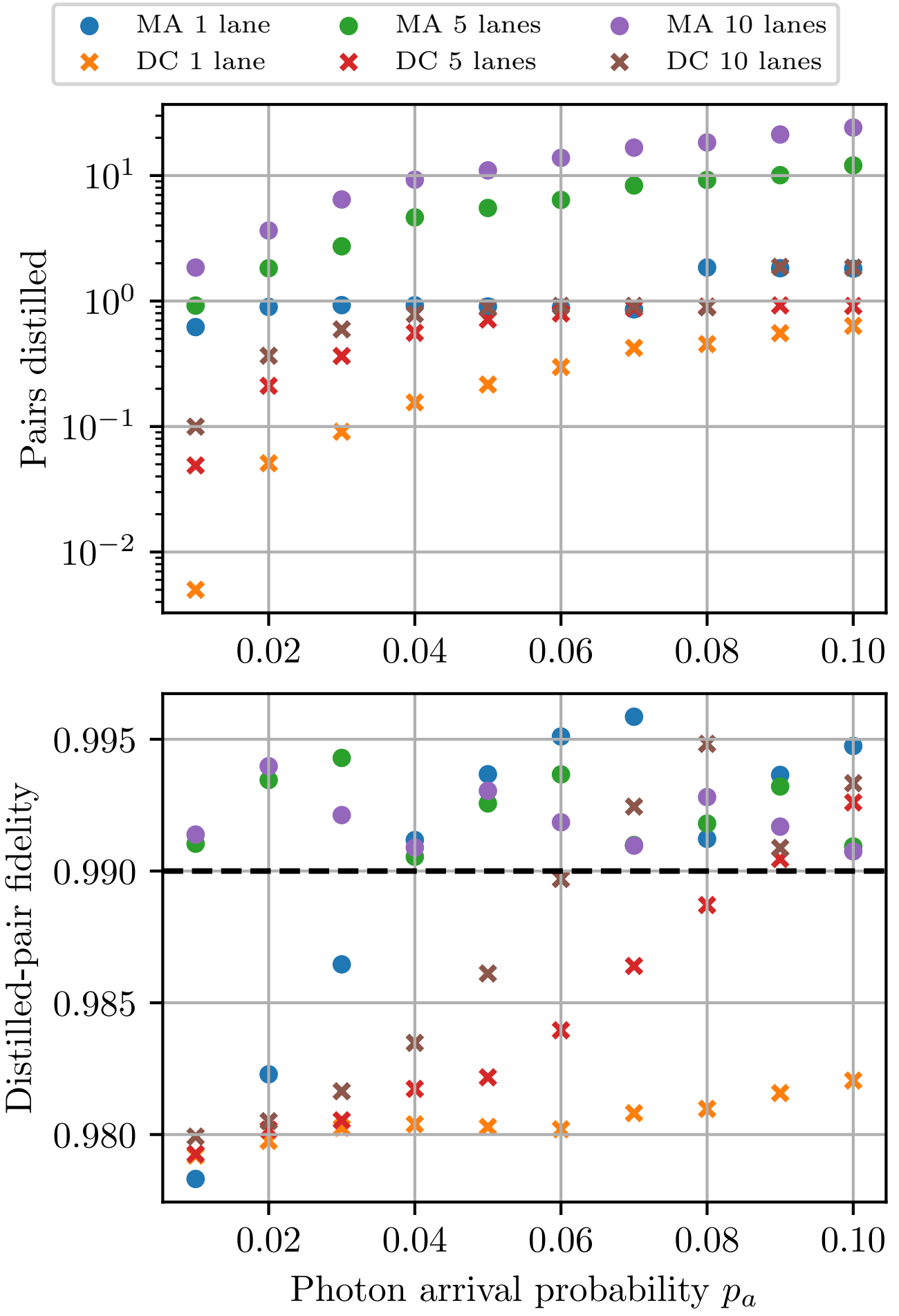}
    \caption{Number of Bell pairs successfully distilled from pairs generated via the double-click protocol and an idealized memory-assisted protocol, as well as their average fidelities, for various numbers of lanes and arrival probabilities. The dashed line indicates the target fidelity threshold, with points below the dashed line failing to reach infidelity less than $10 \epsilon_g$. Pairs were generated for a total of $\qty{2}{\milli\second}$ with $t_0 = \qty{10}{\micro\second}$, $r_C = 0.8$, $\epsilon_p = 0.01$, $\tau_i = \tau_n = \qty{7.5}{\second}$, $\epsilon_g = \epsilon_m = 0.001$, and $\epsilon_s = 0$. Each data point represents an average over \num{1000} randomly generated circuits.}
    \label{fig:fixed_generation_time}
\end{figure}

We look at two sets of simulations in this framework to evaluate the capacity of the two entanglement distribution protocols. In the first set, Alice and Bob spend a fixed time generating as many individual pairs as possible with a variable number of interconnects. Distillation and fidelity measurement are carried out only at the end, once the total number of distributed pairs is known. Since the generation time is fixed, it is possible that not enough pairs will have been generated to carry out enough distillation to reach the target fidelity. In this case, Alice and Bob simply do as much distillation as possible. Results are shown in Fig.~\ref{fig:fixed_generation_time}. In this regime, the memory-assisted protocol distills more pairs than the double-click protocol for every lane count and arrival probability shown. For arrival probabilities from 0.02 to 0.06, it also reaches a higher distilled-pair fidelity at every lane count, because the double-click protocol cannot generate enough pairs to distill to the target fidelity in the allotted time. This demonstrates that even though the memory-assisted pairs are of a lower initial quality, their quantity not only facilitates a higher final rate, but can also yield a higher final fidelity when there is a limited window for generating entanglement.

\begin{figure*}
    \centering
    \input{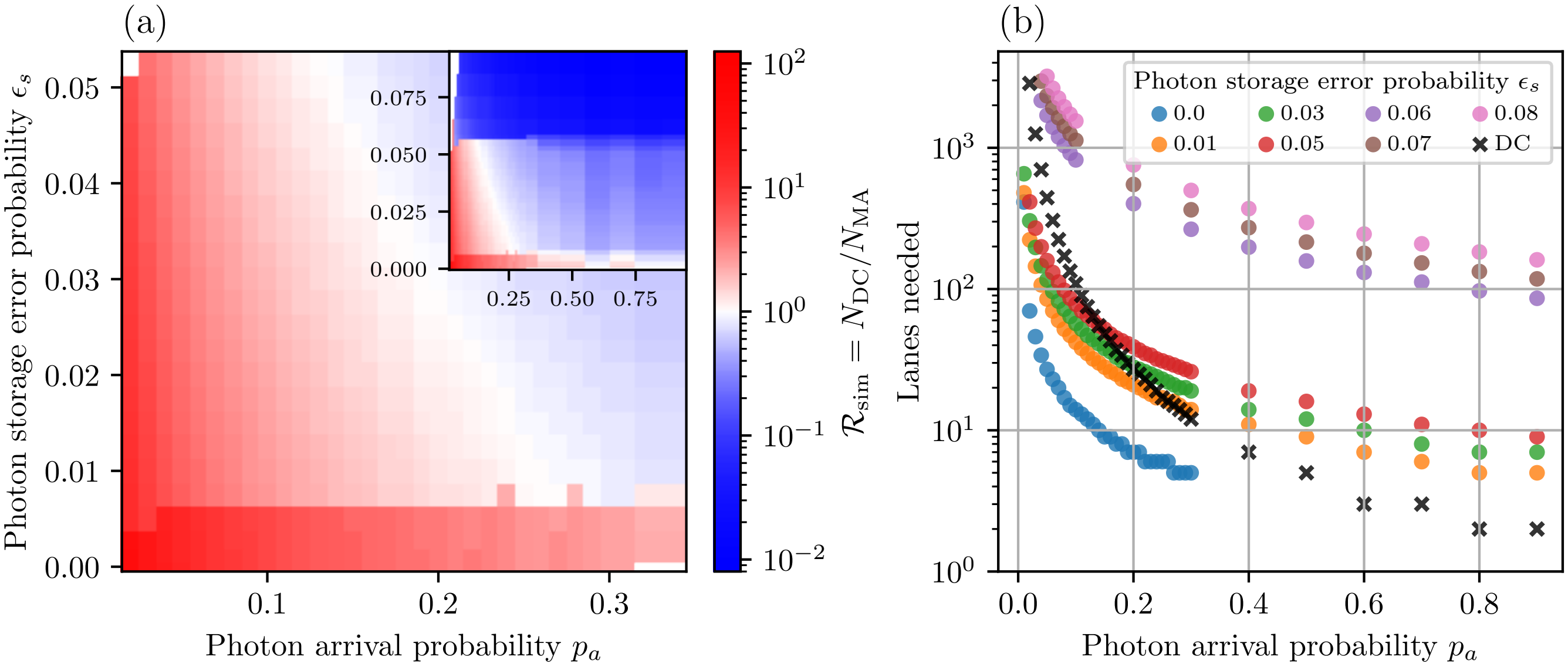}
    \caption{Comparison of the resources needed to obtain, on average, a distilled-pair generation rate of \qty{10}{\kilo\hertz} for the double-click and memory-assisted protocols with $r_C = 0.8$, $\tau_n = \tau_i = \qty{100}{\milli\second}$, $t_0 = \qty{10}{\micro\second}$, $\epsilon_p = 0.03$, and $\epsilon_g = \epsilon_m = 0.001$. Note that we intentionally select a very demanding target rate relative to the attempt rate. This is to ensure that the number of lanes required is large over a wide range of parameters, allowing a more precise comparison between the two protocols. We also sample much more densely at low probabilities to better resolve the transition where the protocols offer the same performance. Each data point represents an average over 75 randomly generated circuits, with at least 50 successful initial pair-distribution events per interconnect in each circuit. (a) Heatmap showing the gain of the memory-assisted protocol over the double-click protocol for various levels of photon storage error. The inset shows a broader region of parameter space. (b) Absolute number of interconnects needed for the two protocols for select photon storage error probabilities. As error increases, additional rounds are required to obtain the same target distilled-pair fidelity, leading to large jumps in the resources required for high-fidelity pair generation.}
    \label{fig:lanes_heatmap}
\end{figure*}

In the second set of gate-level simulations, we target the asymptotic behavior as Alice and Bob continually generate and consume Bell pairs. To compare the protocols, we find $N_{\text{DC}}$ and $N_{\text{MA}}$, the minimum number of interconnects needed for the double-click protocol and for the memory-assisted protocol, respectively, to obtain a given distilled-pair generation rate. For any given set of parameters, we generate circuits and compute average distilled-pair generation rates and fidelities for varying numbers of distillation rounds and interconnects, then choose the smallest number of rounds and interconnects such that the infidelity is less than $10 \epsilon_g$ and the average rate is above the chosen threshold. Here, Alice and Bob carry out distillation as soon as sufficiently many Bell pairs have been distributed to distill a single high-fidelity pair, and each distilled pair is consumed immediately following distillation. Holding all other variables fixed, for each arrival probability, we first compute the resources needed for the double-click protocol and then compare the resources needed for the memory-assisted protocol for various levels of photon storage error $\epsilon_s$. The results of these simulations are shown in Fig.~\ref{fig:lanes_heatmap}. Figure~\ref{fig:lanes_heatmap}(a) shows the gain of the memory-assisted protocol over the double-click protocol, $\simratio=N_{\text{DC}}/N_{\text{MA}}$, while Fig.~\ref{fig:lanes_heatmap}(b) shows the absolute number of interconnects needed. As we expect from the Rains-bound simulations, when the arrival probability is high or the photon storage is noisy, the double-click protocol needs fewer interconnects to achieve the same distilled-pair generation rate. This is particularly true when the additional error suffered by the memory-assisted protocol forces the use of additional rounds of distillation to achieve the same distilled-pair fidelity. At presently achievable arrival probabilities and with reasonably high-fidelity photon storage, however, the memory-assisted protocol gains a significant advantage, reducing the number of interconnects needed by more than an order of magnitude.

\begin{figure}
    \centering
    \input{figures/ratio_comparison.pgf}
    \caption{Ratio $\rainsratio/\simratio$, comparing the Rains-bound ratio, computed as in Fig.~\ref{fig:RainsRains}(b), with the ratio of interconnects needed shown in Fig.~\ref{fig:lanes_heatmap}(a), with $r_C = 0.8$, $\tau_n = \tau_i = \qty{100}{\milli\second}$, $t_0 = \qty{10}{\micro\second}$, $\epsilon_p = 0.03$, and $\epsilon_g = \epsilon_m = 0.001$.}
    \label{fig:ratio_comparison}
\end{figure}
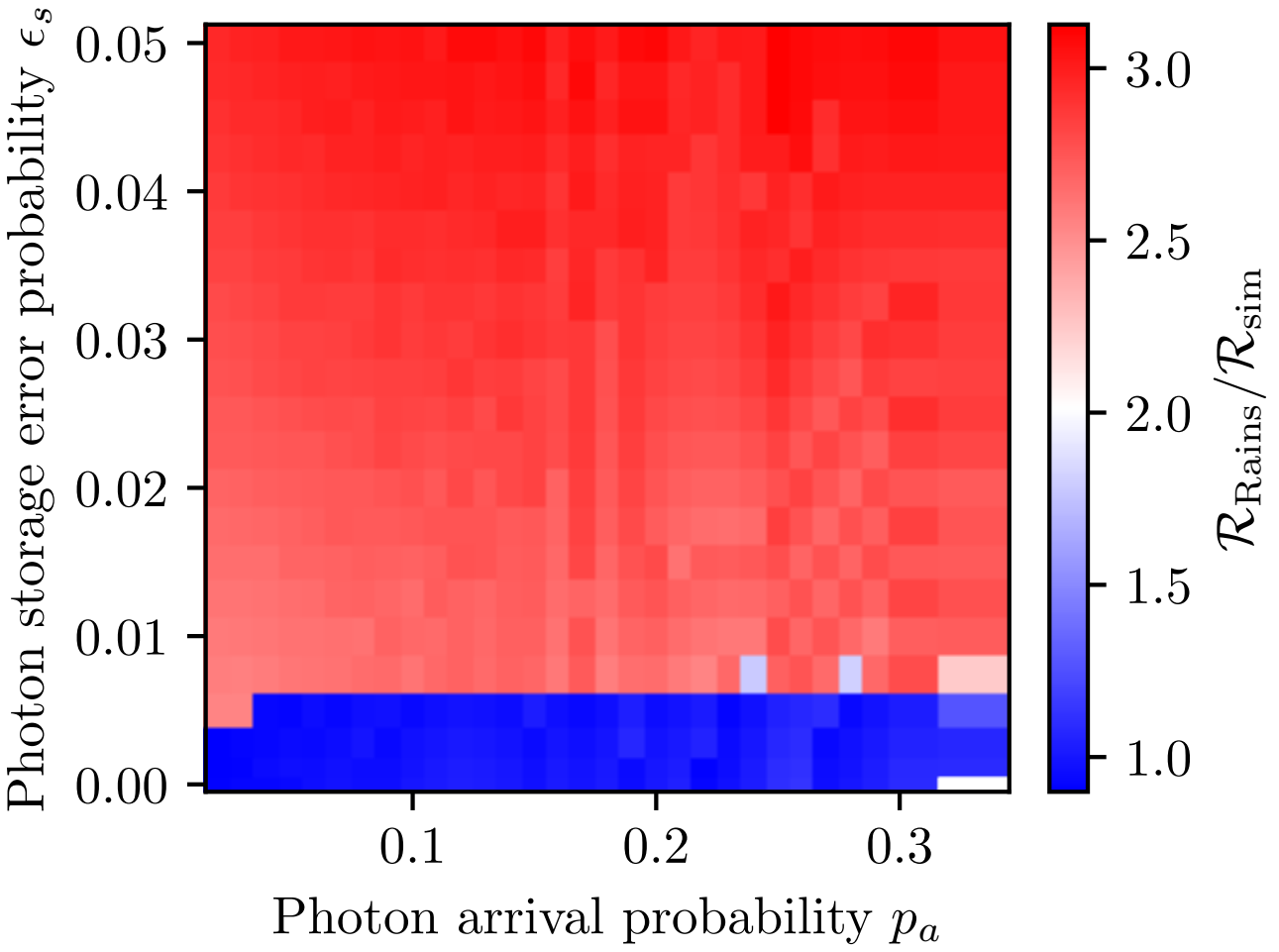

To quantify how well the Rains-bound estimate predicts the relative performance of the two protocols, we plot the ratio $\rainsratio/\simratio$ in Fig.~\ref{fig:ratio_comparison} for the same system parameters used in Fig.~\ref{fig:RainsRains} and Fig.~\ref{fig:lanes_heatmap}. A value greater than one indicates that the Rains-bound estimate overestimates the advantage of the memory-assisted protocol relative to DEJMPS-based distillation, while a value less than one indicates an underestimate. Across the parameter range shown in Fig.~\ref{fig:ratio_comparison}, the two estimates agree to within a factor of about 3, which is much smaller than the range of both $\rainsratio$ and $\simratio$. The discrepancy is also nearly independent of $p_a$, indicating that the Rains-bound estimate correctly captures the scaling of both protocols with photon loss. Instead, the deviation is governed almost entirely by the photon storage error, with a sharp transition near $\epsilon_s \approx 0.0075$. Above this value, the memory-assisted pairs require an additional round of DEJMPS distillation, which at least doubles the number of raw pairs consumed per distilled pair. $\rainsratio$ and $\simratio$ differ in each region by an approximately constant factor which changes abruptly from $\approx 0.98$ to $\approx 2.84$. These discrete jumps are caused by the increase in the number of DEJMPS distillation rounds required to compensate for the low initial fidelity in the MA protocol, and reflect inefficiencies in the distillation protocol, including our all-or-nothing treatment of failed DEJMPS steps. Although the Rains-bound estimate captures the general trend of the DEJMPS simulations, this discrepancy means that it incorrectly predicts the exact location of the crossover point where the double-click protocol gains advantage over the memory-assisted protocol under DEJMPS distillation. Our gate-level simulations find that for photon storage errors above \qty{5.5}{\percent}, the double-click protocol is favored for all sampled points (Fig.~\ref{fig:lanes_heatmap}) while the Rains-bound estimate predicts advantage for the memory-assisted protocol for all arrival probabilities below about 0.3 in this range. This suggests a practical approach: a small number of gate-level simulations per region fixes this factor, after which the rescaled ratio of Rains' bounds provides an inexpensive estimate of the interconnect ratio throughout that region. Because the region boundaries are set by round-count transitions, they shift as other parameters such as $\tau_n$, $\tau_i$, and $r_C$ change, and a higher-dimensional parameter space may contain more regions. The region boundaries can still be estimated cheaply from the raw-pair fidelities by iterating the DEJMPS recurrence relation. We leave exploring how this ratio is impacted by other parameters and distillation protocols for future work.

\section{Conclusions} \label{sec:conclusions}
 Understanding the inter-QPU constraints and multiplexing requirements is important for designing distributed systems. We propose Rains' bound as an inexpensive metric for comparing the multiplexing requirements of interconnects. We assessed the performance of the linear-optics double-click protocol and the memory-assisted protocol in terms of Rains' bound, the output rate, and the number of multiplexed interconnects required for a given target. We ran both Rains-bound simulations and full-circuit simulations of pair generation followed by DEJMPS distillation. Rains' bound provides a fast, approximate comparison, and the full-circuit simulations give a more detailed and computationally intensive analysis. The Rains-bound calculations and the full-circuit simulations differ roughly by a factor of 3 over the parameter range common to Fig.~\ref{fig:ratio_comparison} and Table~\ref{tab:parameters}, with near-perfect agreement at lower photon storage error probability, also depending on the specifics of the distillation protocol. This suggests that Rains' bound, once rescaled by the factor found from a few gate-level simulations, is a good benchmark in this parameter range. The parameter ranges considered here overlap with free-space photon collection efficiencies demonstrated with current atom and ion hardware~\cite{van2022entangling,Lintao2025,saha2025high} and with the higher efficiencies achievable using cavity-based interfaces~\cite{Chiarella2025,Schupp2021,Li2024}. This suggests that the memory-assisted protocol could offer a substantial reduction in the number of parallel interconnects for free-space collection compatible with the architecture of existing QPUs that use optical fluorescence for qubit readout~\cite{tham2026,Chiu2025}. Conversely, improved photon collection, for example, through cavity-based interfaces, can move the system into a regime where the double-click protocol becomes competitive. Extending our framework to single-click schemes is a natural direction to answer questions about how well phase and recoil errors have to be corrected to reduce the multiplexing requirements. 

\section*{Acknowledgments}
The authors thank Ezad Shojaee and Nicolas Delfosse for insightful discussions. This research has been funded in part by IonQ Canada, Mitacs, the Canada Research Chairs program, the Jeffrey Skoll Chair in Computer Networks and Innovation, and through the Quantum Software Consortium (QSC), under grant \mbox{\#ALLRP587590-23} from the Natural Sciences and Engineering Research Council of Canada (NSERC) Alliance Consortia Quantum Grants program. Figure~\ref{fig:protocol_cartoon} was made using ChatGPT, a generative AI tool.

\bibliographystyle{apsrev4-2}
\bibliography{refs}
\appendix

\begin{figure*}
    \centering
    \input{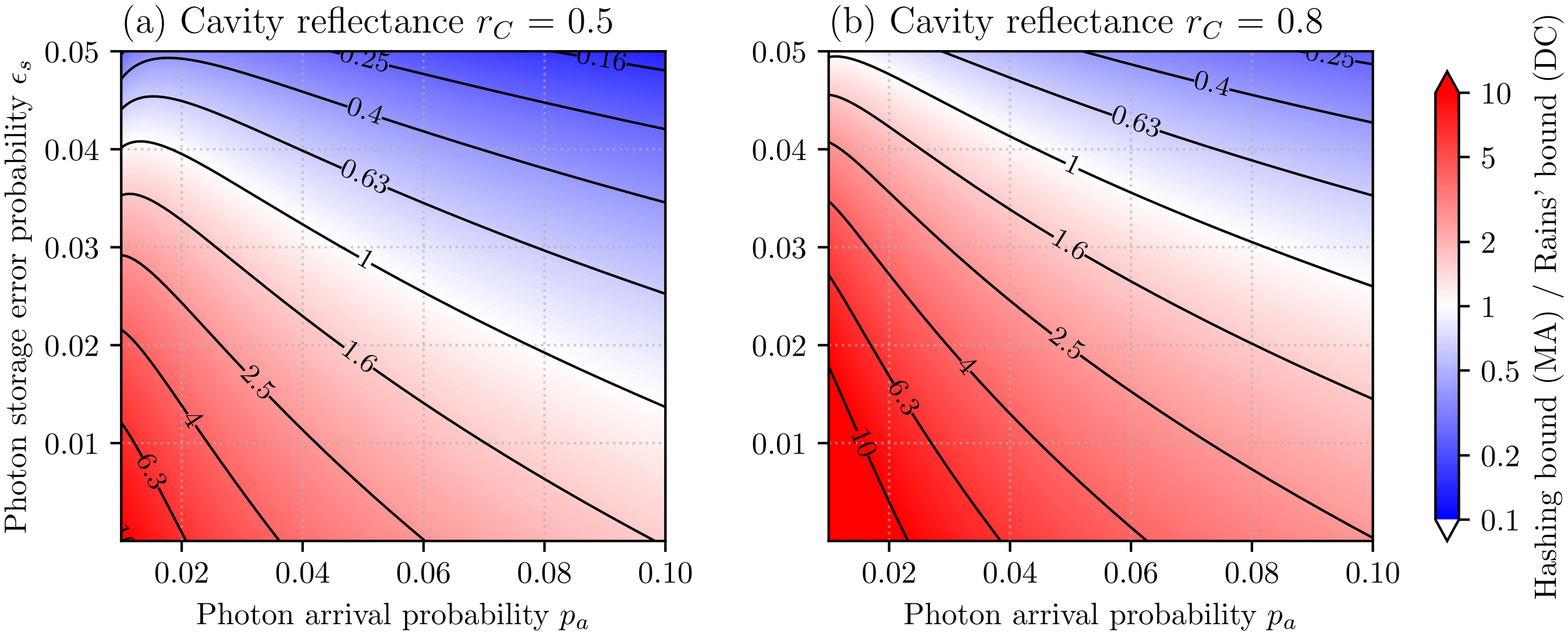}
    \caption{Ratio of the hashing bound for the memory-assisted protocol to Rains' bound on the double-click protocol, plotted on a logarithmic scale. The simulation parameters other than $\epsilon_s$, $r_C$, and $p_a$ are the same as in Fig.~\ref{fig:R_vs_time}.}
    \label{fig:Hash}
\end{figure*}

\section{Analytical limit on distillable entanglement of multiple pairs} \label{appA}
Suppose Alice and Bob share a channel through which they establish an endless stream of shared Bell pairs. We assume that all pairs are independently prepared in the same Bell-diagonal state and thereafter are subject to the same uncorrelated noise. The $n$th most recently generated pair is described by the density matrix $\rho(T_n)$, where $T_n$ is the time since its generation. As discussed in Sec.~\ref{sec:distillable_entanglement}, the distillable entanglement of a state $\rho(t)$ is bounded above by Rains' bound $R(\rho(t))$, and depends only on the state's fidelity $f(t) = \braket[3]{\Phi^+}{\rho(t)}{\Phi^+}$ if $\rho(t)$ is Bell-diagonal with $f(t)$ its largest component, as we assume here. Additionally, Rains' bound is subadditive~\cite{rains1999bound,audenaert2002asymptotic,miranowicz2008closed}, so the total distillable entanglement shared by Alice and Bob is bounded by
\begin{align*}
    D &\leq R\left(\bigotimes_{n = 1}^\infty \rho(T_n)\right) \\
    &\leq \sum_{n = 1}^\infty R(\rho(T_n)) \\
    &= \int_0^\infty R\left(\rho\left(\tilde{t}(t)\right)\right) r(t)\, \mathrm{d}t,
\end{align*}
where $\tilde{t}(t) = T_n$ and $r(t) = \frac{1}{T_n - T_{n - 1}}$ when $T_{n - 1} < t \leq T_n$, and we fix $T_0 = 0$. Since $R(\rho(t))$ increases monotonically with fidelity $f(t)$, $f(t)$ decreases monotonically with $t$, and $t \leq \tilde{t}$, we retain an upper bound by approximating entanglement distribution as a continuous process:
\begin{equation*}
    D \leq \int_0^\infty R(\rho(t)) r(t)\, \mathrm{d}t.
\end{equation*}

Now assume Alice and Bob generate their qubits at a constant rate so that $r(t) = r$. Assume also that the error channel is such that $f'(t) = -\Gamma(f(t) - \alpha)$ for some decay rate $\Gamma$ and some limiting fidelity $0 \leq \alpha \leq \frac{1}{2}$. Then
\begin{align*}
    D &\leq \frac{r}{\Gamma} \int_{\alpha}^{f(0)} \frac{R(\rho(f^{-1}(f)))}{f - \alpha}\, \mathrm{d}f \\
    &= \frac{r}{\Gamma} \int_{\frac{1}{2}}^{f(0)} \frac{1 + f \log_2 f + (1 - f) \log_2(1 - f)}{f - \alpha}\, \mathrm{d}f \\
    &= \frac{r}{\Gamma} \Omega(f(0), \alpha) \\
    &\leq \frac{r}{\Gamma} \Omega(1, \alpha),
\end{align*}
where
\begin{align*}
    \Omega(f, \alpha) &= 1 + f \log_2 f + (1 - f) \log_2 (1 - f) \\
    &\quad + \left(1 + \alpha \log_2 \alpha + (1 - \alpha) \log_2 (1 - \alpha)\right) \ln\left(\frac{f - \alpha}{\frac{1}{2} - \alpha}\right) \\
    &\quad - \frac{\alpha}{\ln 2} \left(\Li_2\left(1 - \frac{f}{\alpha}\right) - \Li_2\left(1 - \frac{1}{2\alpha}\right)\right) \\
    &\quad - \frac{1 - \alpha}{\ln 2} \left(\Li_2\left(\frac{f - \alpha}{1 - \alpha}\right) - \Li_2\left(\frac{\frac{1}{2} - \alpha}{1 - \alpha}\right)\right),
\end{align*}
and $\Li_2(x)$ is the dilogarithm.

For pure depolarizing noise, $\alpha = \frac{1}{4}$, and we get
\begin{align*}
    \Omega\left(f, \frac{1}{4}\right) &= 1 + f \log_2 f + (1 - f) \log_2 (1 - f) \\
    &\quad + \left(\frac{3}{4} \log_2 3 - 1\right) \ln(4f - 1) \\
    &\quad - \frac{1}{4 \ln 2} \left(\Li_2(1 - 4f) + 3 \Li_2\left(\frac{4 f - 1}{3}\right)\right) \\
    &\quad + \frac{3}{4 \ln 2}\Li_2\left(\frac{1}{3}\right) - \frac{\pi^2}{48 \ln 2}, \\
    \Omega\left(1,\frac{1}{4}\right) &= 1 + \log_2\left(\frac{3}{2}\right) \ln 3 + \frac{5}{4 \ln 2}\Li_2\left(\frac{1}{3}\right) - \frac{7 \pi^2}{48 \ln 2} \\
    &\approx 0.2266.
\end{align*}
This latter value imposes an absolute upper limit on the pool of entanglement Alice and Bob can maintain for a fixed constant pair-generation rate and depolarization rate if they simply let their qubits idle after generation.

\section{Lower bound on the ratio of multiplexed interconnects} \label{appB}
Ratios of Rains' bounds can be used for a computationally inexpensive comparison between the \mbox{$d$-dimensional} bipartite states $\rho_1$ and $\rho_2$ shared between Alice and Bob. A more conservative approach is to calculate the hashing bound~\cite{bennett1996mixed}, a lower bound for distillable entanglement. For a state $\rho_2$ with reduced density matrix $\rho_{2B} = \operatorname{Tr}_A(\rho_2)$, the hashing bound is equal to
\begin{align}
H(\rho_2) &= S(\rho_{2B}) - S(\rho_2) \nonumber\\
         &= -\operatorname{Tr}(\rho_{2B}\log_2\rho_{2B}) + \operatorname{Tr}(\rho_2\log_2\rho_2).
\end{align}

Since $H(\rho_2) \leq E_\infty(\rho_2)$ and $R(\rho_1) \geq E_\infty(\rho_1)$, the ratio $H(\rho_2) / R(\rho_1)$ provides a lower bound on the ratio of the distillable entanglements of $\rho_2$ and $\rho_1$, as well as the multiplexing ratio required to achieve equivalent entanglement rates:
\begin{equation}
    \frac{H(\rho_2) }{R(\rho_1)} \leq \frac{E_\infty(\rho_2)}{E_\infty(\rho_1)} = \frac{N_\infty(\rho_1)}{N_\infty(\rho_2)}.
\end{equation}

If $H(\rho_2) / R(\rho_1) >1$, the state $\rho_2$ is guaranteed to yield more distillable entanglement than $\rho_1$ and requires fewer multiplexed interconnects to achieve the same target rate. Conversely, if $H(\rho_2) / R(\rho_1) <1$, no definite conclusion can be drawn. Figure~\ref{fig:Hash} shows the comparison over a range of values of $p_a$ and $\epsilon_s$. For small $p_a$ and $\epsilon_s$, the memory-assisted protocol demonstrates a clear advantage.

\end{document}

%% file: figures/DC-circuit.tex
\begin{quantikz}
    \lstick[2]{Alice $\ket{\Phi^+}_{i_A, p_A}$} 
        & \gate{\mathcal{P}}
        &
        & \gate{Z}
        & \gate{\mathcal{I}_{\tau_i}(t_m)}
        & \\
        & \ctrl{1}
        & \gate{H}
        & \meter{} \wire[u][1]{c} \rstick[2, label style = {xshift = 7mm}]{Charlie} \\
    \lstick[2]{Bob $\ket{\Phi^+}_{p_B,i_B}$} 
        & \targ{}
        &
        & \meter{} \wire[d][1]{c} \\
        & \gate{\mathcal{P}}
        &
        & \gate{X}
        & \gate{\mathcal{I}_{\tau_i}(t_m)}
        &
\end{quantikz}

%% file: figures/MA-circuit.tex
\begin{quantikz}
    \lstick[2]{Alice $\ket{\Phi^+}_{i_A,p_A}$} 
        & \gate{\mathcal{P}} \slice{$t=0$}
        &
        &
        & \gate{Z}
        &
        & \gate{\mathcal{I}_{\tau_i}(t_\text{W})}
        &
        & \slice{$t=t_\text{W}$}
        &
        &
        &
        & \gate{X}
        & \gate{\mathcal{I}_{\tau_i}(t_m)}
        & \\
        &
        & \ctrl{2}
        & \gate{H}
        & \meter{} \wire[u][1]{c}
        & \setwiretype{n}
        &
        &
        &
        &
        &
        &
        & \rstick[4, label style = {xshift = 7mm}]{Charlie} \\
    \lstick{$\ket{+}_{n}$} 
        &
        &
        &
        & \swap{1}
        &
        & \gate{\mathcal{I}_{\tau_n}(t_\text{W})}
        &
        &
        &
        & \ctrl{1}
        & \gate{H}
        & \meter{} \wire[u][2]{c} \\
    \lstick{$\ket{+}_{e}$} 
        &
        & \control{}
        &
        & \targX{1}
        &
        &
        &
        &
        & \control{}
        & \targ{}
        &
        & \meter{} \wire[d][2]{c} \\
    \setwiretype{n} 
        &
        &
        &
        &
        &
        &
        & \lstick[2]{Bob $\ket{\Phi^+}_{p_B,i_B}$}
        & \setwiretype{q}
        & \ctrl{-1}
        & \gate{H}
        & \meter{} \wire[d][1]{c}
        & \setwiretype{n} \\
    \setwiretype{n} 
        &
        &
        &
        &
        &
        &
        &
        & \gate{\mathcal{P}} \setwiretype{q}
        &
        &
        & \gate{Z}
        & \gate{Z}
        & \gate{\mathcal{I}_{\tau_i}(t_m)}
        &
\end{quantikz}

%% file: figures/ebits_vs_time.pgf
\begingroup%
\makeatletter%
\begin{pgfpicture}%
\pgfpathrectangle{\pgfpointorigin}{\pgfqpoint{3.400000in}{3.000000in}}%
\pgfusepath{use as bounding box, clip}%
\begin{pgfscope}%
\pgfsetbuttcap%
\pgfsetmiterjoin%
\definecolor{currentfill}{rgb}{1.000000,1.000000,1.000000}%
\pgfsetfillcolor{currentfill}%
\pgfsetlinewidth{0.000000pt}%
\definecolor{currentstroke}{rgb}{1.000000,1.000000,1.000000}%
\pgfsetstrokecolor{currentstroke}%
\pgfsetdash{}{0pt}%
\pgfpathmoveto{\pgfqpoint{0.000000in}{0.000000in}}%
\pgfpathlineto{\pgfqpoint{3.400000in}{0.000000in}}%
\pgfpathlineto{\pgfqpoint{3.400000in}{3.000000in}}%
\pgfpathlineto{\pgfqpoint{0.000000in}{3.000000in}}%
\pgfpathlineto{\pgfqpoint{0.000000in}{0.000000in}}%
\pgfpathclose%
\pgfusepath{fill}%
\end{pgfscope}%
\begin{pgfscope}%
\pgfsetbuttcap%
\pgfsetmiterjoin%
\definecolor{currentfill}{rgb}{1.000000,1.000000,1.000000}%
\pgfsetfillcolor{currentfill}%
\pgfsetlinewidth{0.000000pt}%
\definecolor{currentstroke}{rgb}{0.000000,0.000000,0.000000}%
\pgfsetstrokecolor{currentstroke}%
\pgfsetstrokeopacity{0.000000}%
\pgfsetdash{}{0pt}%
\pgfpathmoveto{\pgfqpoint{0.580251in}{0.456793in}}%
\pgfpathlineto{\pgfqpoint{3.269595in}{0.456793in}}%
\pgfpathlineto{\pgfqpoint{3.269595in}{2.958330in}}%
\pgfpathlineto{\pgfqpoint{0.580251in}{2.958330in}}%
\pgfpathlineto{\pgfqpoint{0.580251in}{0.456793in}}%
\pgfpathclose%
\pgfusepath{fill}%
\end{pgfscope}%
\begin{pgfscope}%
\pgfpathrectangle{\pgfqpoint{0.580251in}{0.456793in}}{\pgfqpoint{2.689344in}{2.501537in}}%
\pgfusepath{clip}%
\pgfsetrectcap%
\pgfsetroundjoin%
\pgfsetlinewidth{0.803000pt}%
\definecolor{currentstroke}{rgb}{0.690196,0.690196,0.690196}%
\pgfsetstrokecolor{currentstroke}%
\pgfsetdash{}{0pt}%
\pgfpathmoveto{\pgfqpoint{0.580251in}{0.456793in}}%
\pgfpathlineto{\pgfqpoint{0.580251in}{2.958330in}}%
\pgfusepath{stroke}%
\end{pgfscope}%
\begin{pgfscope}%
\pgfsetbuttcap%
\pgfsetroundjoin%
\definecolor{currentfill}{rgb}{0.000000,0.000000,0.000000}%
\pgfsetfillcolor{currentfill}%
\pgfsetlinewidth{0.803000pt}%
\definecolor{currentstroke}{rgb}{0.000000,0.000000,0.000000}%
\pgfsetstrokecolor{currentstroke}%
\pgfsetdash{}{0pt}%
\pgfsys@defobject{currentmarker}{\pgfqpoint{0.000000in}{-0.048611in}}{\pgfqpoint{0.000000in}{0.000000in}}{%
\pgfpathmoveto{\pgfqpoint{0.000000in}{0.000000in}}%
\pgfpathlineto{\pgfqpoint{0.000000in}{-0.048611in}}%
\pgfusepath{stroke,fill}%
}%
\begin{pgfscope}%
\pgfsys@transformshift{0.580251in}{0.456793in}%
\pgfsys@useobject{currentmarker}{}%
\end{pgfscope}%
\end{pgfscope}%
\begin{pgfscope}%
\definecolor{textcolor}{rgb}{0.000000,0.000000,0.000000}%
\pgfsetstrokecolor{textcolor}%
\pgfsetfillcolor{textcolor}%
\pgftext[x=0.580251in,y=0.359571in,,top]{\color{textcolor}{\rmfamily\fontsize{10.000000}{12.000000}\selectfont\catcode`\^=\active\def^{\ifmmode\sp\else\^{}\fi}\catcode`\%=\active\def
\end{pgfscope}%
\begin{pgfscope}%
\pgfpathrectangle{\pgfqpoint{0.580251in}{0.456793in}}{\pgfqpoint{2.689344in}{2.501537in}}%
\pgfusepath{clip}%
\pgfsetrectcap%
\pgfsetroundjoin%
\pgfsetlinewidth{0.803000pt}%
\definecolor{currentstroke}{rgb}{0.690196,0.690196,0.690196}%
\pgfsetstrokecolor{currentstroke}%
\pgfsetdash{}{0pt}%
\pgfpathmoveto{\pgfqpoint{1.252587in}{0.456793in}}%
\pgfpathlineto{\pgfqpoint{1.252587in}{2.958330in}}%
\pgfusepath{stroke}%
\end{pgfscope}%
\begin{pgfscope}%
\pgfsetbuttcap%
\pgfsetroundjoin%
\definecolor{currentfill}{rgb}{0.000000,0.000000,0.000000}%
\pgfsetfillcolor{currentfill}%
\pgfsetlinewidth{0.803000pt}%
\definecolor{currentstroke}{rgb}{0.000000,0.000000,0.000000}%
\pgfsetstrokecolor{currentstroke}%
\pgfsetdash{}{0pt}%
\pgfsys@defobject{currentmarker}{\pgfqpoint{0.000000in}{-0.048611in}}{\pgfqpoint{0.000000in}{0.000000in}}{%
\pgfpathmoveto{\pgfqpoint{0.000000in}{0.000000in}}%
\pgfpathlineto{\pgfqpoint{0.000000in}{-0.048611in}}%
\pgfusepath{stroke,fill}%
}%
\begin{pgfscope}%
\pgfsys@transformshift{1.252587in}{0.456793in}%
\pgfsys@useobject{currentmarker}{}%
\end{pgfscope}%
\end{pgfscope}%
\begin{pgfscope}%
\definecolor{textcolor}{rgb}{0.000000,0.000000,0.000000}%
\pgfsetstrokecolor{textcolor}%
\pgfsetfillcolor{textcolor}%
\pgftext[x=1.252587in,y=0.359571in,,top]{\color{textcolor}{\rmfamily\fontsize{10.000000}{12.000000}\selectfont\catcode`\^=\active\def^{\ifmmode\sp\else\^{}\fi}\catcode`\%=\active\def
\end{pgfscope}%
\begin{pgfscope}%
\pgfpathrectangle{\pgfqpoint{0.580251in}{0.456793in}}{\pgfqpoint{2.689344in}{2.501537in}}%
\pgfusepath{clip}%
\pgfsetrectcap%
\pgfsetroundjoin%
\pgfsetlinewidth{0.803000pt}%
\definecolor{currentstroke}{rgb}{0.690196,0.690196,0.690196}%
\pgfsetstrokecolor{currentstroke}%
\pgfsetdash{}{0pt}%
\pgfpathmoveto{\pgfqpoint{1.924923in}{0.456793in}}%
\pgfpathlineto{\pgfqpoint{1.924923in}{2.958330in}}%
\pgfusepath{stroke}%
\end{pgfscope}%
\begin{pgfscope}%
\pgfsetbuttcap%
\pgfsetroundjoin%
\definecolor{currentfill}{rgb}{0.000000,0.000000,0.000000}%
\pgfsetfillcolor{currentfill}%
\pgfsetlinewidth{0.803000pt}%
\definecolor{currentstroke}{rgb}{0.000000,0.000000,0.000000}%
\pgfsetstrokecolor{currentstroke}%
\pgfsetdash{}{0pt}%
\pgfsys@defobject{currentmarker}{\pgfqpoint{0.000000in}{-0.048611in}}{\pgfqpoint{0.000000in}{0.000000in}}{%
\pgfpathmoveto{\pgfqpoint{0.000000in}{0.000000in}}%
\pgfpathlineto{\pgfqpoint{0.000000in}{-0.048611in}}%
\pgfusepath{stroke,fill}%
}%
\begin{pgfscope}%
\pgfsys@transformshift{1.924923in}{0.456793in}%
\pgfsys@useobject{currentmarker}{}%
\end{pgfscope}%
\end{pgfscope}%
\begin{pgfscope}%
\definecolor{textcolor}{rgb}{0.000000,0.000000,0.000000}%
\pgfsetstrokecolor{textcolor}%
\pgfsetfillcolor{textcolor}%
\pgftext[x=1.924923in,y=0.359571in,,top]{\color{textcolor}{\rmfamily\fontsize{10.000000}{12.000000}\selectfont\catcode`\^=\active\def^{\ifmmode\sp\else\^{}\fi}\catcode`\%=\active\def
\end{pgfscope}%
\begin{pgfscope}%
\pgfpathrectangle{\pgfqpoint{0.580251in}{0.456793in}}{\pgfqpoint{2.689344in}{2.501537in}}%
\pgfusepath{clip}%
\pgfsetrectcap%
\pgfsetroundjoin%
\pgfsetlinewidth{0.803000pt}%
\definecolor{currentstroke}{rgb}{0.690196,0.690196,0.690196}%
\pgfsetstrokecolor{currentstroke}%
\pgfsetdash{}{0pt}%
\pgfpathmoveto{\pgfqpoint{2.597259in}{0.456793in}}%
\pgfpathlineto{\pgfqpoint{2.597259in}{2.958330in}}%
\pgfusepath{stroke}%
\end{pgfscope}%
\begin{pgfscope}%
\pgfsetbuttcap%
\pgfsetroundjoin%
\definecolor{currentfill}{rgb}{0.000000,0.000000,0.000000}%
\pgfsetfillcolor{currentfill}%
\pgfsetlinewidth{0.803000pt}%
\definecolor{currentstroke}{rgb}{0.000000,0.000000,0.000000}%
\pgfsetstrokecolor{currentstroke}%
\pgfsetdash{}{0pt}%
\pgfsys@defobject{currentmarker}{\pgfqpoint{0.000000in}{-0.048611in}}{\pgfqpoint{0.000000in}{0.000000in}}{%
\pgfpathmoveto{\pgfqpoint{0.000000in}{0.000000in}}%
\pgfpathlineto{\pgfqpoint{0.000000in}{-0.048611in}}%
\pgfusepath{stroke,fill}%
}%
\begin{pgfscope}%
\pgfsys@transformshift{2.597259in}{0.456793in}%
\pgfsys@useobject{currentmarker}{}%
\end{pgfscope}%
\end{pgfscope}%
\begin{pgfscope}%
\definecolor{textcolor}{rgb}{0.000000,0.000000,0.000000}%
\pgfsetstrokecolor{textcolor}%
\pgfsetfillcolor{textcolor}%
\pgftext[x=2.597259in,y=0.359571in,,top]{\color{textcolor}{\rmfamily\fontsize{10.000000}{12.000000}\selectfont\catcode`\^=\active\def^{\ifmmode\sp\else\^{}\fi}\catcode`\%=\active\def
\end{pgfscope}%
\begin{pgfscope}%
\pgfpathrectangle{\pgfqpoint{0.580251in}{0.456793in}}{\pgfqpoint{2.689344in}{2.501537in}}%
\pgfusepath{clip}%
\pgfsetrectcap%
\pgfsetroundjoin%
\pgfsetlinewidth{0.803000pt}%
\definecolor{currentstroke}{rgb}{0.690196,0.690196,0.690196}%
\pgfsetstrokecolor{currentstroke}%
\pgfsetdash{}{0pt}%
\pgfpathmoveto{\pgfqpoint{3.269595in}{0.456793in}}%
\pgfpathlineto{\pgfqpoint{3.269595in}{2.958330in}}%
\pgfusepath{stroke}%
\end{pgfscope}%
\begin{pgfscope}%
\pgfsetbuttcap%
\pgfsetroundjoin%
\definecolor{currentfill}{rgb}{0.000000,0.000000,0.000000}%
\pgfsetfillcolor{currentfill}%
\pgfsetlinewidth{0.803000pt}%
\definecolor{currentstroke}{rgb}{0.000000,0.000000,0.000000}%
\pgfsetstrokecolor{currentstroke}%
\pgfsetdash{}{0pt}%
\pgfsys@defobject{currentmarker}{\pgfqpoint{0.000000in}{-0.048611in}}{\pgfqpoint{0.000000in}{0.000000in}}{%
\pgfpathmoveto{\pgfqpoint{0.000000in}{0.000000in}}%
\pgfpathlineto{\pgfqpoint{0.000000in}{-0.048611in}}%
\pgfusepath{stroke,fill}%
}%
\begin{pgfscope}%
\pgfsys@transformshift{3.269595in}{0.456793in}%
\pgfsys@useobject{currentmarker}{}%
\end{pgfscope}%
\end{pgfscope}%
\begin{pgfscope}%
\definecolor{textcolor}{rgb}{0.000000,0.000000,0.000000}%
\pgfsetstrokecolor{textcolor}%
\pgfsetfillcolor{textcolor}%
\pgftext[x=3.269595in,y=0.359571in,,top]{\color{textcolor}{\rmfamily\fontsize{10.000000}{12.000000}\selectfont\catcode`\^=\active\def^{\ifmmode\sp\else\^{}\fi}\catcode`\%=\active\def
\end{pgfscope}%
\begin{pgfscope}%
\definecolor{textcolor}{rgb}{0.000000,0.000000,0.000000}%
\pgfsetstrokecolor{textcolor}%
\pgfsetfillcolor{textcolor}%
\pgftext[x=1.924923in,y=0.180559in,,top]{\color{textcolor}{\rmfamily\fontsize{10.000000}{12.000000}\selectfont\catcode`\^=\active\def^{\ifmmode\sp\else\^{}\fi}\catcode`\%=\active\def
\end{pgfscope}%
\begin{pgfscope}%
\pgfpathrectangle{\pgfqpoint{0.580251in}{0.456793in}}{\pgfqpoint{2.689344in}{2.501537in}}%
\pgfusepath{clip}%
\pgfsetrectcap%
\pgfsetroundjoin%
\pgfsetlinewidth{0.803000pt}%
\definecolor{currentstroke}{rgb}{0.690196,0.690196,0.690196}%
\pgfsetstrokecolor{currentstroke}%
\pgfsetdash{}{0pt}%
\pgfpathmoveto{\pgfqpoint{0.580251in}{0.570500in}}%
\pgfpathlineto{\pgfqpoint{3.269595in}{0.570500in}}%
\pgfusepath{stroke}%
\end{pgfscope}%
\begin{pgfscope}%
\pgfsetbuttcap%
\pgfsetroundjoin%
\definecolor{currentfill}{rgb}{0.000000,0.000000,0.000000}%
\pgfsetfillcolor{currentfill}%
\pgfsetlinewidth{0.803000pt}%
\definecolor{currentstroke}{rgb}{0.000000,0.000000,0.000000}%
\pgfsetstrokecolor{currentstroke}%
\pgfsetdash{}{0pt}%
\pgfsys@defobject{currentmarker}{\pgfqpoint{-0.048611in}{0.000000in}}{\pgfqpoint{-0.000000in}{0.000000in}}{%
\pgfpathmoveto{\pgfqpoint{-0.000000in}{0.000000in}}%
\pgfpathlineto{\pgfqpoint{-0.048611in}{0.000000in}}%
\pgfusepath{stroke,fill}%
}%
\begin{pgfscope}%
\pgfsys@transformshift{0.580251in}{0.570500in}%
\pgfsys@useobject{currentmarker}{}%
\end{pgfscope}%
\end{pgfscope}%
\begin{pgfscope}%
\definecolor{textcolor}{rgb}{0.000000,0.000000,0.000000}%
\pgfsetstrokecolor{textcolor}%
\pgfsetfillcolor{textcolor}%
\pgftext[x=0.305559in, y=0.522274in, left, base]{\color{textcolor}{\rmfamily\fontsize{10.000000}{12.000000}\selectfont\catcode`\^=\active\def^{\ifmmode\sp\else\^{}\fi}\catcode`\%=\active\def
\end{pgfscope}%
\begin{pgfscope}%
\pgfpathrectangle{\pgfqpoint{0.580251in}{0.456793in}}{\pgfqpoint{2.689344in}{2.501537in}}%
\pgfusepath{clip}%
\pgfsetrectcap%
\pgfsetroundjoin%
\pgfsetlinewidth{0.803000pt}%
\definecolor{currentstroke}{rgb}{0.690196,0.690196,0.690196}%
\pgfsetstrokecolor{currentstroke}%
\pgfsetdash{}{0pt}%
\pgfpathmoveto{\pgfqpoint{0.580251in}{0.897046in}}%
\pgfpathlineto{\pgfqpoint{3.269595in}{0.897046in}}%
\pgfusepath{stroke}%
\end{pgfscope}%
\begin{pgfscope}%
\pgfsetbuttcap%
\pgfsetroundjoin%
\definecolor{currentfill}{rgb}{0.000000,0.000000,0.000000}%
\pgfsetfillcolor{currentfill}%
\pgfsetlinewidth{0.803000pt}%
\definecolor{currentstroke}{rgb}{0.000000,0.000000,0.000000}%
\pgfsetstrokecolor{currentstroke}%
\pgfsetdash{}{0pt}%
\pgfsys@defobject{currentmarker}{\pgfqpoint{-0.048611in}{0.000000in}}{\pgfqpoint{-0.000000in}{0.000000in}}{%
\pgfpathmoveto{\pgfqpoint{-0.000000in}{0.000000in}}%
\pgfpathlineto{\pgfqpoint{-0.048611in}{0.000000in}}%
\pgfusepath{stroke,fill}%
}%
\begin{pgfscope}%
\pgfsys@transformshift{0.580251in}{0.897046in}%
\pgfsys@useobject{currentmarker}{}%
\end{pgfscope}%
\end{pgfscope}%
\begin{pgfscope}%
\definecolor{textcolor}{rgb}{0.000000,0.000000,0.000000}%
\pgfsetstrokecolor{textcolor}%
\pgfsetfillcolor{textcolor}%
\pgftext[x=0.305559in, y=0.848821in, left, base]{\color{textcolor}{\rmfamily\fontsize{10.000000}{12.000000}\selectfont\catcode`\^=\active\def^{\ifmmode\sp\else\^{}\fi}\catcode`\%=\active\def
\end{pgfscope}%
\begin{pgfscope}%
\pgfpathrectangle{\pgfqpoint{0.580251in}{0.456793in}}{\pgfqpoint{2.689344in}{2.501537in}}%
\pgfusepath{clip}%
\pgfsetrectcap%
\pgfsetroundjoin%
\pgfsetlinewidth{0.803000pt}%
\definecolor{currentstroke}{rgb}{0.690196,0.690196,0.690196}%
\pgfsetstrokecolor{currentstroke}%
\pgfsetdash{}{0pt}%
\pgfpathmoveto{\pgfqpoint{0.580251in}{1.223593in}}%
\pgfpathlineto{\pgfqpoint{3.269595in}{1.223593in}}%
\pgfusepath{stroke}%
\end{pgfscope}%
\begin{pgfscope}%
\pgfsetbuttcap%
\pgfsetroundjoin%
\definecolor{currentfill}{rgb}{0.000000,0.000000,0.000000}%
\pgfsetfillcolor{currentfill}%
\pgfsetlinewidth{0.803000pt}%
\definecolor{currentstroke}{rgb}{0.000000,0.000000,0.000000}%
\pgfsetstrokecolor{currentstroke}%
\pgfsetdash{}{0pt}%
\pgfsys@defobject{currentmarker}{\pgfqpoint{-0.048611in}{0.000000in}}{\pgfqpoint{-0.000000in}{0.000000in}}{%
\pgfpathmoveto{\pgfqpoint{-0.000000in}{0.000000in}}%
\pgfpathlineto{\pgfqpoint{-0.048611in}{0.000000in}}%
\pgfusepath{stroke,fill}%
}%
\begin{pgfscope}%
\pgfsys@transformshift{0.580251in}{1.223593in}%
\pgfsys@useobject{currentmarker}{}%
\end{pgfscope}%
\end{pgfscope}%
\begin{pgfscope}%
\definecolor{textcolor}{rgb}{0.000000,0.000000,0.000000}%
\pgfsetstrokecolor{textcolor}%
\pgfsetfillcolor{textcolor}%
\pgftext[x=0.305559in, y=1.175368in, left, base]{\color{textcolor}{\rmfamily\fontsize{10.000000}{12.000000}\selectfont\catcode`\^=\active\def^{\ifmmode\sp\else\^{}\fi}\catcode`\%=\active\def
\end{pgfscope}%
\begin{pgfscope}%
\pgfpathrectangle{\pgfqpoint{0.580251in}{0.456793in}}{\pgfqpoint{2.689344in}{2.501537in}}%
\pgfusepath{clip}%
\pgfsetrectcap%
\pgfsetroundjoin%
\pgfsetlinewidth{0.803000pt}%
\definecolor{currentstroke}{rgb}{0.690196,0.690196,0.690196}%
\pgfsetstrokecolor{currentstroke}%
\pgfsetdash{}{0pt}%
\pgfpathmoveto{\pgfqpoint{0.580251in}{1.550140in}}%
\pgfpathlineto{\pgfqpoint{3.269595in}{1.550140in}}%
\pgfusepath{stroke}%
\end{pgfscope}%
\begin{pgfscope}%
\pgfsetbuttcap%
\pgfsetroundjoin%
\definecolor{currentfill}{rgb}{0.000000,0.000000,0.000000}%
\pgfsetfillcolor{currentfill}%
\pgfsetlinewidth{0.803000pt}%
\definecolor{currentstroke}{rgb}{0.000000,0.000000,0.000000}%
\pgfsetstrokecolor{currentstroke}%
\pgfsetdash{}{0pt}%
\pgfsys@defobject{currentmarker}{\pgfqpoint{-0.048611in}{0.000000in}}{\pgfqpoint{-0.000000in}{0.000000in}}{%
\pgfpathmoveto{\pgfqpoint{-0.000000in}{0.000000in}}%
\pgfpathlineto{\pgfqpoint{-0.048611in}{0.000000in}}%
\pgfusepath{stroke,fill}%
}%
\begin{pgfscope}%
\pgfsys@transformshift{0.580251in}{1.550140in}%
\pgfsys@useobject{currentmarker}{}%
\end{pgfscope}%
\end{pgfscope}%
\begin{pgfscope}%
\definecolor{textcolor}{rgb}{0.000000,0.000000,0.000000}%
\pgfsetstrokecolor{textcolor}%
\pgfsetfillcolor{textcolor}%
\pgftext[x=0.305559in, y=1.501915in, left, base]{\color{textcolor}{\rmfamily\fontsize{10.000000}{12.000000}\selectfont\catcode`\^=\active\def^{\ifmmode\sp\else\^{}\fi}\catcode`\%=\active\def
\end{pgfscope}%
\begin{pgfscope}%
\pgfpathrectangle{\pgfqpoint{0.580251in}{0.456793in}}{\pgfqpoint{2.689344in}{2.501537in}}%
\pgfusepath{clip}%
\pgfsetrectcap%
\pgfsetroundjoin%
\pgfsetlinewidth{0.803000pt}%
\definecolor{currentstroke}{rgb}{0.690196,0.690196,0.690196}%
\pgfsetstrokecolor{currentstroke}%
\pgfsetdash{}{0pt}%
\pgfpathmoveto{\pgfqpoint{0.580251in}{1.876687in}}%
\pgfpathlineto{\pgfqpoint{3.269595in}{1.876687in}}%
\pgfusepath{stroke}%
\end{pgfscope}%
\begin{pgfscope}%
\pgfsetbuttcap%
\pgfsetroundjoin%
\definecolor{currentfill}{rgb}{0.000000,0.000000,0.000000}%
\pgfsetfillcolor{currentfill}%
\pgfsetlinewidth{0.803000pt}%
\definecolor{currentstroke}{rgb}{0.000000,0.000000,0.000000}%
\pgfsetstrokecolor{currentstroke}%
\pgfsetdash{}{0pt}%
\pgfsys@defobject{currentmarker}{\pgfqpoint{-0.048611in}{0.000000in}}{\pgfqpoint{-0.000000in}{0.000000in}}{%
\pgfpathmoveto{\pgfqpoint{-0.000000in}{0.000000in}}%
\pgfpathlineto{\pgfqpoint{-0.048611in}{0.000000in}}%
\pgfusepath{stroke,fill}%
}%
\begin{pgfscope}%
\pgfsys@transformshift{0.580251in}{1.876687in}%
\pgfsys@useobject{currentmarker}{}%
\end{pgfscope}%
\end{pgfscope}%
\begin{pgfscope}%
\definecolor{textcolor}{rgb}{0.000000,0.000000,0.000000}%
\pgfsetstrokecolor{textcolor}%
\pgfsetfillcolor{textcolor}%
\pgftext[x=0.236114in, y=1.828462in, left, base]{\color{textcolor}{\rmfamily\fontsize{10.000000}{12.000000}\selectfont\catcode`\^=\active\def^{\ifmmode\sp\else\^{}\fi}\catcode`\%=\active\def
\end{pgfscope}%
\begin{pgfscope}%
\pgfpathrectangle{\pgfqpoint{0.580251in}{0.456793in}}{\pgfqpoint{2.689344in}{2.501537in}}%
\pgfusepath{clip}%
\pgfsetrectcap%
\pgfsetroundjoin%
\pgfsetlinewidth{0.803000pt}%
\definecolor{currentstroke}{rgb}{0.690196,0.690196,0.690196}%
\pgfsetstrokecolor{currentstroke}%
\pgfsetdash{}{0pt}%
\pgfpathmoveto{\pgfqpoint{0.580251in}{2.203234in}}%
\pgfpathlineto{\pgfqpoint{3.269595in}{2.203234in}}%
\pgfusepath{stroke}%
\end{pgfscope}%
\begin{pgfscope}%
\pgfsetbuttcap%
\pgfsetroundjoin%
\definecolor{currentfill}{rgb}{0.000000,0.000000,0.000000}%
\pgfsetfillcolor{currentfill}%
\pgfsetlinewidth{0.803000pt}%
\definecolor{currentstroke}{rgb}{0.000000,0.000000,0.000000}%
\pgfsetstrokecolor{currentstroke}%
\pgfsetdash{}{0pt}%
\pgfsys@defobject{currentmarker}{\pgfqpoint{-0.048611in}{0.000000in}}{\pgfqpoint{-0.000000in}{0.000000in}}{%
\pgfpathmoveto{\pgfqpoint{-0.000000in}{0.000000in}}%
\pgfpathlineto{\pgfqpoint{-0.048611in}{0.000000in}}%
\pgfusepath{stroke,fill}%
}%
\begin{pgfscope}%
\pgfsys@transformshift{0.580251in}{2.203234in}%
\pgfsys@useobject{currentmarker}{}%
\end{pgfscope}%
\end{pgfscope}%
\begin{pgfscope}%
\definecolor{textcolor}{rgb}{0.000000,0.000000,0.000000}%
\pgfsetstrokecolor{textcolor}%
\pgfsetfillcolor{textcolor}%
\pgftext[x=0.236114in, y=2.155009in, left, base]{\color{textcolor}{\rmfamily\fontsize{10.000000}{12.000000}\selectfont\catcode`\^=\active\def^{\ifmmode\sp\else\^{}\fi}\catcode`\%=\active\def
\end{pgfscope}%
\begin{pgfscope}%
\pgfpathrectangle{\pgfqpoint{0.580251in}{0.456793in}}{\pgfqpoint{2.689344in}{2.501537in}}%
\pgfusepath{clip}%
\pgfsetrectcap%
\pgfsetroundjoin%
\pgfsetlinewidth{0.803000pt}%
\definecolor{currentstroke}{rgb}{0.690196,0.690196,0.690196}%
\pgfsetstrokecolor{currentstroke}%
\pgfsetdash{}{0pt}%
\pgfpathmoveto{\pgfqpoint{0.580251in}{2.529781in}}%
\pgfpathlineto{\pgfqpoint{3.269595in}{2.529781in}}%
\pgfusepath{stroke}%
\end{pgfscope}%
\begin{pgfscope}%
\pgfsetbuttcap%
\pgfsetroundjoin%
\definecolor{currentfill}{rgb}{0.000000,0.000000,0.000000}%
\pgfsetfillcolor{currentfill}%
\pgfsetlinewidth{0.803000pt}%
\definecolor{currentstroke}{rgb}{0.000000,0.000000,0.000000}%
\pgfsetstrokecolor{currentstroke}%
\pgfsetdash{}{0pt}%
\pgfsys@defobject{currentmarker}{\pgfqpoint{-0.048611in}{0.000000in}}{\pgfqpoint{-0.000000in}{0.000000in}}{%
\pgfpathmoveto{\pgfqpoint{-0.000000in}{0.000000in}}%
\pgfpathlineto{\pgfqpoint{-0.048611in}{0.000000in}}%
\pgfusepath{stroke,fill}%
}%
\begin{pgfscope}%
\pgfsys@transformshift{0.580251in}{2.529781in}%
\pgfsys@useobject{currentmarker}{}%
\end{pgfscope}%
\end{pgfscope}%
\begin{pgfscope}%
\definecolor{textcolor}{rgb}{0.000000,0.000000,0.000000}%
\pgfsetstrokecolor{textcolor}%
\pgfsetfillcolor{textcolor}%
\pgftext[x=0.236114in, y=2.481556in, left, base]{\color{textcolor}{\rmfamily\fontsize{10.000000}{12.000000}\selectfont\catcode`\^=\active\def^{\ifmmode\sp\else\^{}\fi}\catcode`\%=\active\def
\end{pgfscope}%
\begin{pgfscope}%
\pgfpathrectangle{\pgfqpoint{0.580251in}{0.456793in}}{\pgfqpoint{2.689344in}{2.501537in}}%
\pgfusepath{clip}%
\pgfsetrectcap%
\pgfsetroundjoin%
\pgfsetlinewidth{0.803000pt}%
\definecolor{currentstroke}{rgb}{0.690196,0.690196,0.690196}%
\pgfsetstrokecolor{currentstroke}%
\pgfsetdash{}{0pt}%
\pgfpathmoveto{\pgfqpoint{0.580251in}{2.856328in}}%
\pgfpathlineto{\pgfqpoint{3.269595in}{2.856328in}}%
\pgfusepath{stroke}%
\end{pgfscope}%
\begin{pgfscope}%
\pgfsetbuttcap%
\pgfsetroundjoin%
\definecolor{currentfill}{rgb}{0.000000,0.000000,0.000000}%
\pgfsetfillcolor{currentfill}%
\pgfsetlinewidth{0.803000pt}%
\definecolor{currentstroke}{rgb}{0.000000,0.000000,0.000000}%
\pgfsetstrokecolor{currentstroke}%
\pgfsetdash{}{0pt}%
\pgfsys@defobject{currentmarker}{\pgfqpoint{-0.048611in}{0.000000in}}{\pgfqpoint{-0.000000in}{0.000000in}}{%
\pgfpathmoveto{\pgfqpoint{-0.000000in}{0.000000in}}%
\pgfpathlineto{\pgfqpoint{-0.048611in}{0.000000in}}%
\pgfusepath{stroke,fill}%
}%
\begin{pgfscope}%
\pgfsys@transformshift{0.580251in}{2.856328in}%
\pgfsys@useobject{currentmarker}{}%
\end{pgfscope}%
\end{pgfscope}%
\begin{pgfscope}%
\definecolor{textcolor}{rgb}{0.000000,0.000000,0.000000}%
\pgfsetstrokecolor{textcolor}%
\pgfsetfillcolor{textcolor}%
\pgftext[x=0.236114in, y=2.808103in, left, base]{\color{textcolor}{\rmfamily\fontsize{10.000000}{12.000000}\selectfont\catcode`\^=\active\def^{\ifmmode\sp\else\^{}\fi}\catcode`\%=\active\def
\end{pgfscope}%
\begin{pgfscope}%
\definecolor{textcolor}{rgb}{0.000000,0.000000,0.000000}%
\pgfsetstrokecolor{textcolor}%
\pgfsetfillcolor{textcolor}%
\pgftext[x=0.180559in,y=1.707562in,,bottom,rotate=90.000000]{\color{textcolor}{\rmfamily\fontsize{10.000000}{12.000000}\selectfont\catcode`\^=\active\def^{\ifmmode\sp\else\^{}\fi}\catcode`\%=\active\def
\end{pgfscope}%
\begin{pgfscope}%
\pgfsys@transformshift{0.580000in}{0.556667in}%
\pgftext[left,bottom]{\includegraphics[interpolate=true,width=2.690000in,height=2.300000in]{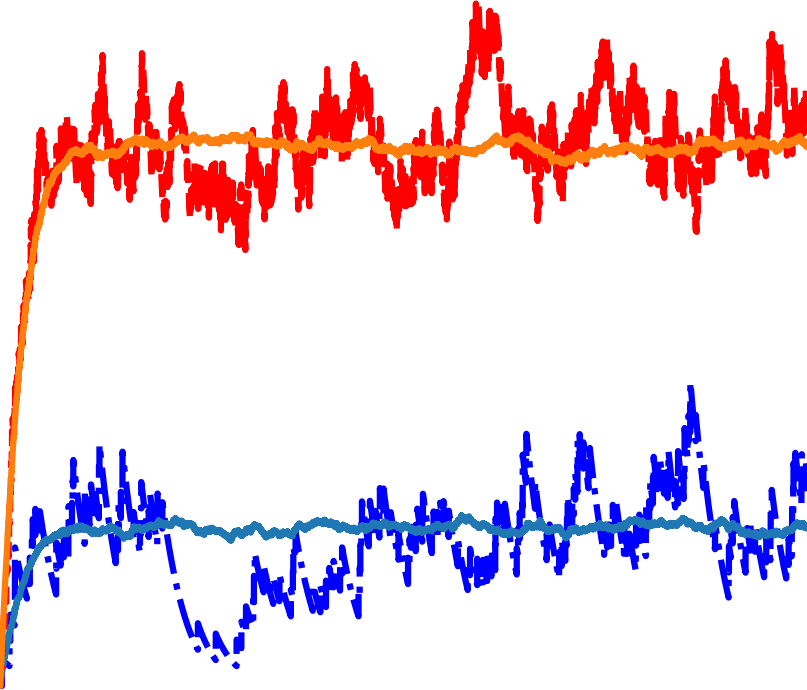}}%
\end{pgfscope}%
\begin{pgfscope}%
\pgfsetrectcap%
\pgfsetmiterjoin%
\pgfsetlinewidth{0.803000pt}%
\definecolor{currentstroke}{rgb}{0.000000,0.000000,0.000000}%
\pgfsetstrokecolor{currentstroke}%
\pgfsetdash{}{0pt}%
\pgfpathmoveto{\pgfqpoint{0.580251in}{0.456793in}}%
\pgfpathlineto{\pgfqpoint{0.580251in}{2.958330in}}%
\pgfusepath{stroke}%
\end{pgfscope}%
\begin{pgfscope}%
\pgfsetrectcap%
\pgfsetmiterjoin%
\pgfsetlinewidth{0.803000pt}%
\definecolor{currentstroke}{rgb}{0.000000,0.000000,0.000000}%
\pgfsetstrokecolor{currentstroke}%
\pgfsetdash{}{0pt}%
\pgfpathmoveto{\pgfqpoint{3.269595in}{0.456793in}}%
\pgfpathlineto{\pgfqpoint{3.269595in}{2.958330in}}%
\pgfusepath{stroke}%
\end{pgfscope}%
\begin{pgfscope}%
\pgfsetrectcap%
\pgfsetmiterjoin%
\pgfsetlinewidth{0.803000pt}%
\definecolor{currentstroke}{rgb}{0.000000,0.000000,0.000000}%
\pgfsetstrokecolor{currentstroke}%
\pgfsetdash{}{0pt}%
\pgfpathmoveto{\pgfqpoint{0.580251in}{0.456793in}}%
\pgfpathlineto{\pgfqpoint{3.269595in}{0.456793in}}%
\pgfusepath{stroke}%
\end{pgfscope}%
\begin{pgfscope}%
\pgfsetrectcap%
\pgfsetmiterjoin%
\pgfsetlinewidth{0.803000pt}%
\definecolor{currentstroke}{rgb}{0.000000,0.000000,0.000000}%
\pgfsetstrokecolor{currentstroke}%
\pgfsetdash{}{0pt}%
\pgfpathmoveto{\pgfqpoint{0.580251in}{2.958330in}}%
\pgfpathlineto{\pgfqpoint{3.269595in}{2.958330in}}%
\pgfusepath{stroke}%
\end{pgfscope}%
\begin{pgfscope}%
\pgfsetbuttcap%
\pgfsetmiterjoin%
\definecolor{currentfill}{rgb}{1.000000,1.000000,1.000000}%
\pgfsetfillcolor{currentfill}%
\pgfsetfillopacity{0.800000}%
\pgfsetlinewidth{1.003750pt}%
\definecolor{currentstroke}{rgb}{0.800000,0.800000,0.800000}%
\pgfsetstrokecolor{currentstroke}%
\pgfsetstrokeopacity{0.800000}%
\pgfsetdash{}{0pt}%
\pgfpathmoveto{\pgfqpoint{1.204473in}{1.411574in}}%
\pgfpathlineto{\pgfqpoint{2.645373in}{1.411574in}}%
\pgfpathquadraticcurveto{\pgfqpoint{2.664818in}{1.411574in}}{\pgfqpoint{2.664818in}{1.431019in}}%
\pgfpathlineto{\pgfqpoint{2.664818in}{1.984105in}}%
\pgfpathquadraticcurveto{\pgfqpoint{2.664818in}{2.003549in}}{\pgfqpoint{2.645373in}{2.003549in}}%
\pgfpathlineto{\pgfqpoint{1.204473in}{2.003549in}}%
\pgfpathquadraticcurveto{\pgfqpoint{1.185028in}{2.003549in}}{\pgfqpoint{1.185028in}{1.984105in}}%
\pgfpathlineto{\pgfqpoint{1.185028in}{1.431019in}}%
\pgfpathquadraticcurveto{\pgfqpoint{1.185028in}{1.411574in}}{\pgfqpoint{1.204473in}{1.411574in}}%
\pgfpathlineto{\pgfqpoint{1.204473in}{1.411574in}}%
\pgfpathclose%
\pgfusepath{stroke,fill}%
\end{pgfscope}%
\begin{pgfscope}%
\pgfsetbuttcap%
\pgfsetroundjoin%
\pgfsetlinewidth{1.505625pt}%
\definecolor{currentstroke}{rgb}{0.000000,0.000000,1.000000}%
\pgfsetstrokecolor{currentstroke}%
\pgfsetdash{{9.600000pt}{2.400000pt}{1.500000pt}{2.400000pt}}{0.000000pt}%
\pgfpathmoveto{\pgfqpoint{1.223917in}{1.930633in}}%
\pgfpathlineto{\pgfqpoint{1.321139in}{1.930633in}}%
\pgfpathlineto{\pgfqpoint{1.418362in}{1.930633in}}%
\pgfusepath{stroke}%
\end{pgfscope}%
\begin{pgfscope}%
\definecolor{textcolor}{rgb}{0.000000,0.000000,0.000000}%
\pgfsetstrokecolor{textcolor}%
\pgfsetfillcolor{textcolor}%
\pgftext[x=1.496139in,y=1.896605in,left,base]{\color{textcolor}{\rmfamily\fontsize{7.000000}{8.400000}\selectfont\catcode`\^=\active\def^{\ifmmode\sp\else\^{}\fi}\catcode`\%=\active\def
\end{pgfscope}%
\begin{pgfscope}%
\pgfsetrectcap%
\pgfsetroundjoin%
\pgfsetlinewidth{1.505625pt}%
\definecolor{currentstroke}{rgb}{0.121569,0.466667,0.705882}%
\pgfsetstrokecolor{currentstroke}%
\pgfsetdash{}{0pt}%
\pgfpathmoveto{\pgfqpoint{1.223917in}{1.790201in}}%
\pgfpathlineto{\pgfqpoint{1.321139in}{1.790201in}}%
\pgfpathlineto{\pgfqpoint{1.418362in}{1.790201in}}%
\pgfusepath{stroke}%
\end{pgfscope}%
\begin{pgfscope}%
\definecolor{textcolor}{rgb}{0.000000,0.000000,0.000000}%
\pgfsetstrokecolor{textcolor}%
\pgfsetfillcolor{textcolor}%
\pgftext[x=1.496139in,y=1.756173in,left,base]{\color{textcolor}{\rmfamily\fontsize{7.000000}{8.400000}\selectfont\catcode`\^=\active\def^{\ifmmode\sp\else\^{}\fi}\catcode`\%=\active\def
\end{pgfscope}%
\begin{pgfscope}%
\pgfsetbuttcap%
\pgfsetroundjoin%
\pgfsetlinewidth{1.505625pt}%
\definecolor{currentstroke}{rgb}{1.000000,0.000000,0.000000}%
\pgfsetstrokecolor{currentstroke}%
\pgfsetdash{{5.550000pt}{2.400000pt}}{0.000000pt}%
\pgfpathmoveto{\pgfqpoint{1.223917in}{1.649228in}}%
\pgfpathlineto{\pgfqpoint{1.321139in}{1.649228in}}%
\pgfpathlineto{\pgfqpoint{1.418362in}{1.649228in}}%
\pgfusepath{stroke}%
\end{pgfscope}%
\begin{pgfscope}%
\definecolor{textcolor}{rgb}{0.000000,0.000000,0.000000}%
\pgfsetstrokecolor{textcolor}%
\pgfsetfillcolor{textcolor}%
\pgftext[x=1.496139in,y=1.615201in,left,base]{\color{textcolor}{\rmfamily\fontsize{7.000000}{8.400000}\selectfont\catcode`\^=\active\def^{\ifmmode\sp\else\^{}\fi}\catcode`\%=\active\def
\end{pgfscope}%
\begin{pgfscope}%
\pgfsetrectcap%
\pgfsetroundjoin%
\pgfsetlinewidth{1.505625pt}%
\definecolor{currentstroke}{rgb}{1.000000,0.498039,0.054902}%
\pgfsetstrokecolor{currentstroke}%
\pgfsetdash{}{0pt}%
\pgfpathmoveto{\pgfqpoint{1.223917in}{1.508796in}}%
\pgfpathlineto{\pgfqpoint{1.321139in}{1.508796in}}%
\pgfpathlineto{\pgfqpoint{1.418362in}{1.508796in}}%
\pgfusepath{stroke}%
\end{pgfscope}%
\begin{pgfscope}%
\definecolor{textcolor}{rgb}{0.000000,0.000000,0.000000}%
\pgfsetstrokecolor{textcolor}%
\pgfsetfillcolor{textcolor}%
\pgftext[x=1.496139in,y=1.474769in,left,base]{\color{textcolor}{\rmfamily\fontsize{7.000000}{8.400000}\selectfont\catcode`\^=\active\def^{\ifmmode\sp\else\^{}\fi}\catcode`\%=\active\def
\end{pgfscope}%
\end{pgfpicture}%
\makeatother%
\endgroup%

%% file: figures/randparam_rains_heatmap.pgf
\begingroup%
\makeatletter%
\begin{pgfpicture}%
\pgfpathrectangle{\pgfpointorigin}{\pgfqpoint{3.516151in}{2.616660in}}%
\pgfusepath{use as bounding box, clip}%
\begin{pgfscope}%
\pgfsetbuttcap%
\pgfsetmiterjoin%
\definecolor{currentfill}{rgb}{1.000000,1.000000,1.000000}%
\pgfsetfillcolor{currentfill}%
\pgfsetlinewidth{0.000000pt}%
\definecolor{currentstroke}{rgb}{1.000000,1.000000,1.000000}%
\pgfsetstrokecolor{currentstroke}%
\pgfsetdash{}{0pt}%
\pgfpathmoveto{\pgfqpoint{0.000000in}{0.000000in}}%
\pgfpathlineto{\pgfqpoint{3.516151in}{0.000000in}}%
\pgfpathlineto{\pgfqpoint{3.516151in}{2.616660in}}%
\pgfpathlineto{\pgfqpoint{0.000000in}{2.616660in}}%
\pgfpathlineto{\pgfqpoint{0.000000in}{0.000000in}}%
\pgfpathclose%
\pgfusepath{fill}%
\end{pgfscope}%
\begin{pgfscope}%
\pgfsetbuttcap%
\pgfsetmiterjoin%
\definecolor{currentfill}{rgb}{1.000000,1.000000,1.000000}%
\pgfsetfillcolor{currentfill}%
\pgfsetlinewidth{0.000000pt}%
\definecolor{currentstroke}{rgb}{0.000000,0.000000,0.000000}%
\pgfsetstrokecolor{currentstroke}%
\pgfsetstrokeopacity{0.000000}%
\pgfsetdash{}{0pt}%
\pgfpathmoveto{\pgfqpoint{0.577431in}{0.499691in}}%
\pgfpathlineto{\pgfqpoint{2.804466in}{0.499691in}}%
\pgfpathlineto{\pgfqpoint{2.804466in}{2.516660in}}%
\pgfpathlineto{\pgfqpoint{0.577431in}{2.516660in}}%
\pgfpathlineto{\pgfqpoint{0.577431in}{0.499691in}}%
\pgfpathclose%
\pgfusepath{fill}%
\end{pgfscope}%
\begin{pgfscope}%
\pgfsys@transformshift{0.577273in}{0.503024in}%
\pgftext[left,bottom]{\includegraphics[interpolate=true,width=2.227273in,height=2.018182in]{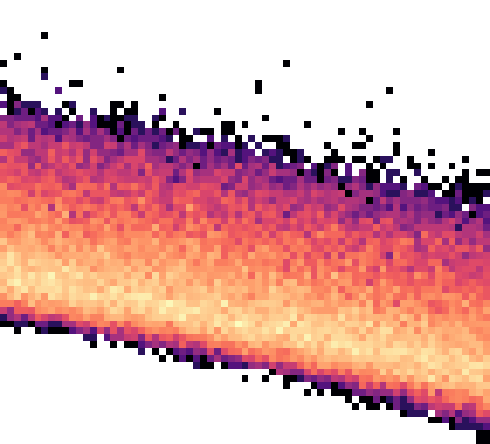}}%
\end{pgfscope}%
\begin{pgfscope}%
\pgfpathrectangle{\pgfqpoint{0.577431in}{0.499691in}}{\pgfqpoint{2.227035in}{2.016969in}}%
\pgfusepath{clip}%
\pgfsetbuttcap%
\pgfsetroundjoin%
\pgfsetlinewidth{0.803000pt}%
\definecolor{currentstroke}{rgb}{0.690196,0.690196,0.690196}%
\pgfsetstrokecolor{currentstroke}%
\pgfsetstrokeopacity{0.200000}%
\pgfsetdash{{0.800000pt}{1.320000pt}}{0.000000pt}%
\pgfpathmoveto{\pgfqpoint{0.824866in}{0.499691in}}%
\pgfpathlineto{\pgfqpoint{0.824866in}{2.516660in}}%
\pgfusepath{stroke}%
\end{pgfscope}%
\begin{pgfscope}%
\pgfsetbuttcap%
\pgfsetroundjoin%
\definecolor{currentfill}{rgb}{0.000000,0.000000,0.000000}%
\pgfsetfillcolor{currentfill}%
\pgfsetlinewidth{0.803000pt}%
\definecolor{currentstroke}{rgb}{0.000000,0.000000,0.000000}%
\pgfsetstrokecolor{currentstroke}%
\pgfsetdash{}{0pt}%
\pgfsys@defobject{currentmarker}{\pgfqpoint{0.000000in}{-0.048611in}}{\pgfqpoint{0.000000in}{0.000000in}}{%
\pgfpathmoveto{\pgfqpoint{0.000000in}{0.000000in}}%
\pgfpathlineto{\pgfqpoint{0.000000in}{-0.048611in}}%
\pgfusepath{stroke,fill}%
}%
\begin{pgfscope}%
\pgfsys@transformshift{0.824866in}{0.499691in}%
\pgfsys@useobject{currentmarker}{}%
\end{pgfscope}%
\end{pgfscope}%
\begin{pgfscope}%
\definecolor{textcolor}{rgb}{0.000000,0.000000,0.000000}%
\pgfsetstrokecolor{textcolor}%
\pgfsetfillcolor{textcolor}%
\pgftext[x=0.824866in,y=0.402469in,,top]{\color{textcolor}{\rmfamily\fontsize{10.000000}{12.000000}\selectfont\catcode`\^=\active\def^{\ifmmode\sp\else\^{}\fi}\catcode`\%=\active\def
\end{pgfscope}%
\begin{pgfscope}%
\pgfpathrectangle{\pgfqpoint{0.577431in}{0.499691in}}{\pgfqpoint{2.227035in}{2.016969in}}%
\pgfusepath{clip}%
\pgfsetbuttcap%
\pgfsetroundjoin%
\pgfsetlinewidth{0.803000pt}%
\definecolor{currentstroke}{rgb}{0.690196,0.690196,0.690196}%
\pgfsetstrokecolor{currentstroke}%
\pgfsetstrokeopacity{0.200000}%
\pgfsetdash{{0.800000pt}{1.320000pt}}{0.000000pt}%
\pgfpathmoveto{\pgfqpoint{1.319767in}{0.499691in}}%
\pgfpathlineto{\pgfqpoint{1.319767in}{2.516660in}}%
\pgfusepath{stroke}%
\end{pgfscope}%
\begin{pgfscope}%
\pgfsetbuttcap%
\pgfsetroundjoin%
\definecolor{currentfill}{rgb}{0.000000,0.000000,0.000000}%
\pgfsetfillcolor{currentfill}%
\pgfsetlinewidth{0.803000pt}%
\definecolor{currentstroke}{rgb}{0.000000,0.000000,0.000000}%
\pgfsetstrokecolor{currentstroke}%
\pgfsetdash{}{0pt}%
\pgfsys@defobject{currentmarker}{\pgfqpoint{0.000000in}{-0.048611in}}{\pgfqpoint{0.000000in}{0.000000in}}{%
\pgfpathmoveto{\pgfqpoint{0.000000in}{0.000000in}}%
\pgfpathlineto{\pgfqpoint{0.000000in}{-0.048611in}}%
\pgfusepath{stroke,fill}%
}%
\begin{pgfscope}%
\pgfsys@transformshift{1.319767in}{0.499691in}%
\pgfsys@useobject{currentmarker}{}%
\end{pgfscope}%
\end{pgfscope}%
\begin{pgfscope}%
\definecolor{textcolor}{rgb}{0.000000,0.000000,0.000000}%
\pgfsetstrokecolor{textcolor}%
\pgfsetfillcolor{textcolor}%
\pgftext[x=1.319767in,y=0.402469in,,top]{\color{textcolor}{\rmfamily\fontsize{10.000000}{12.000000}\selectfont\catcode`\^=\active\def^{\ifmmode\sp\else\^{}\fi}\catcode`\%=\active\def
\end{pgfscope}%
\begin{pgfscope}%
\pgfpathrectangle{\pgfqpoint{0.577431in}{0.499691in}}{\pgfqpoint{2.227035in}{2.016969in}}%
\pgfusepath{clip}%
\pgfsetbuttcap%
\pgfsetroundjoin%
\pgfsetlinewidth{0.803000pt}%
\definecolor{currentstroke}{rgb}{0.690196,0.690196,0.690196}%
\pgfsetstrokecolor{currentstroke}%
\pgfsetstrokeopacity{0.200000}%
\pgfsetdash{{0.800000pt}{1.320000pt}}{0.000000pt}%
\pgfpathmoveto{\pgfqpoint{1.814669in}{0.499691in}}%
\pgfpathlineto{\pgfqpoint{1.814669in}{2.516660in}}%
\pgfusepath{stroke}%
\end{pgfscope}%
\begin{pgfscope}%
\pgfsetbuttcap%
\pgfsetroundjoin%
\definecolor{currentfill}{rgb}{0.000000,0.000000,0.000000}%
\pgfsetfillcolor{currentfill}%
\pgfsetlinewidth{0.803000pt}%
\definecolor{currentstroke}{rgb}{0.000000,0.000000,0.000000}%
\pgfsetstrokecolor{currentstroke}%
\pgfsetdash{}{0pt}%
\pgfsys@defobject{currentmarker}{\pgfqpoint{0.000000in}{-0.048611in}}{\pgfqpoint{0.000000in}{0.000000in}}{%
\pgfpathmoveto{\pgfqpoint{0.000000in}{0.000000in}}%
\pgfpathlineto{\pgfqpoint{0.000000in}{-0.048611in}}%
\pgfusepath{stroke,fill}%
}%
\begin{pgfscope}%
\pgfsys@transformshift{1.814669in}{0.499691in}%
\pgfsys@useobject{currentmarker}{}%
\end{pgfscope}%
\end{pgfscope}%
\begin{pgfscope}%
\definecolor{textcolor}{rgb}{0.000000,0.000000,0.000000}%
\pgfsetstrokecolor{textcolor}%
\pgfsetfillcolor{textcolor}%
\pgftext[x=1.814669in,y=0.402469in,,top]{\color{textcolor}{\rmfamily\fontsize{10.000000}{12.000000}\selectfont\catcode`\^=\active\def^{\ifmmode\sp\else\^{}\fi}\catcode`\%=\active\def
\end{pgfscope}%
\begin{pgfscope}%
\pgfpathrectangle{\pgfqpoint{0.577431in}{0.499691in}}{\pgfqpoint{2.227035in}{2.016969in}}%
\pgfusepath{clip}%
\pgfsetbuttcap%
\pgfsetroundjoin%
\pgfsetlinewidth{0.803000pt}%
\definecolor{currentstroke}{rgb}{0.690196,0.690196,0.690196}%
\pgfsetstrokecolor{currentstroke}%
\pgfsetstrokeopacity{0.200000}%
\pgfsetdash{{0.800000pt}{1.320000pt}}{0.000000pt}%
\pgfpathmoveto{\pgfqpoint{2.309571in}{0.499691in}}%
\pgfpathlineto{\pgfqpoint{2.309571in}{2.516660in}}%
\pgfusepath{stroke}%
\end{pgfscope}%
\begin{pgfscope}%
\pgfsetbuttcap%
\pgfsetroundjoin%
\definecolor{currentfill}{rgb}{0.000000,0.000000,0.000000}%
\pgfsetfillcolor{currentfill}%
\pgfsetlinewidth{0.803000pt}%
\definecolor{currentstroke}{rgb}{0.000000,0.000000,0.000000}%
\pgfsetstrokecolor{currentstroke}%
\pgfsetdash{}{0pt}%
\pgfsys@defobject{currentmarker}{\pgfqpoint{0.000000in}{-0.048611in}}{\pgfqpoint{0.000000in}{0.000000in}}{%
\pgfpathmoveto{\pgfqpoint{0.000000in}{0.000000in}}%
\pgfpathlineto{\pgfqpoint{0.000000in}{-0.048611in}}%
\pgfusepath{stroke,fill}%
}%
\begin{pgfscope}%
\pgfsys@transformshift{2.309571in}{0.499691in}%
\pgfsys@useobject{currentmarker}{}%
\end{pgfscope}%
\end{pgfscope}%
\begin{pgfscope}%
\definecolor{textcolor}{rgb}{0.000000,0.000000,0.000000}%
\pgfsetstrokecolor{textcolor}%
\pgfsetfillcolor{textcolor}%
\pgftext[x=2.309571in,y=0.402469in,,top]{\color{textcolor}{\rmfamily\fontsize{10.000000}{12.000000}\selectfont\catcode`\^=\active\def^{\ifmmode\sp\else\^{}\fi}\catcode`\%=\active\def
\end{pgfscope}%
\begin{pgfscope}%
\definecolor{textcolor}{rgb}{0.000000,0.000000,0.000000}%
\pgfsetstrokecolor{textcolor}%
\pgfsetfillcolor{textcolor}%
\pgftext[x=1.690949in,y=0.223457in,,top]{\color{textcolor}{\rmfamily\fontsize{10.000000}{12.000000}\selectfont\catcode`\^=\active\def^{\ifmmode\sp\else\^{}\fi}\catcode`\%=\active\def
\end{pgfscope}%
\begin{pgfscope}%
\pgfpathrectangle{\pgfqpoint{0.577431in}{0.499691in}}{\pgfqpoint{2.227035in}{2.016969in}}%
\pgfusepath{clip}%
\pgfsetbuttcap%
\pgfsetroundjoin%
\pgfsetlinewidth{0.803000pt}%
\definecolor{currentstroke}{rgb}{0.690196,0.690196,0.690196}%
\pgfsetstrokecolor{currentstroke}%
\pgfsetstrokeopacity{0.200000}%
\pgfsetdash{{0.800000pt}{1.320000pt}}{0.000000pt}%
\pgfpathmoveto{\pgfqpoint{0.577431in}{0.572680in}}%
\pgfpathlineto{\pgfqpoint{2.804466in}{0.572680in}}%
\pgfusepath{stroke}%
\end{pgfscope}%
\begin{pgfscope}%
\pgfsetbuttcap%
\pgfsetroundjoin%
\definecolor{currentfill}{rgb}{0.000000,0.000000,0.000000}%
\pgfsetfillcolor{currentfill}%
\pgfsetlinewidth{0.803000pt}%
\definecolor{currentstroke}{rgb}{0.000000,0.000000,0.000000}%
\pgfsetstrokecolor{currentstroke}%
\pgfsetdash{}{0pt}%
\pgfsys@defobject{currentmarker}{\pgfqpoint{-0.048611in}{0.000000in}}{\pgfqpoint{-0.000000in}{0.000000in}}{%
\pgfpathmoveto{\pgfqpoint{-0.000000in}{0.000000in}}%
\pgfpathlineto{\pgfqpoint{-0.048611in}{0.000000in}}%
\pgfusepath{stroke,fill}%
}%
\begin{pgfscope}%
\pgfsys@transformshift{0.577431in}{0.572680in}%
\pgfsys@useobject{currentmarker}{}%
\end{pgfscope}%
\end{pgfscope}%
\begin{pgfscope}%
\definecolor{textcolor}{rgb}{0.000000,0.000000,0.000000}%
\pgfsetstrokecolor{textcolor}%
\pgfsetfillcolor{textcolor}%
\pgftext[x=0.279012in, y=0.524455in, left, base]{\color{textcolor}{\rmfamily\fontsize{10.000000}{12.000000}\selectfont\catcode`\^=\active\def^{\ifmmode\sp\else\^{}\fi}\catcode`\%=\active\def
\end{pgfscope}%
\begin{pgfscope}%
\pgfpathrectangle{\pgfqpoint{0.577431in}{0.499691in}}{\pgfqpoint{2.227035in}{2.016969in}}%
\pgfusepath{clip}%
\pgfsetbuttcap%
\pgfsetroundjoin%
\pgfsetlinewidth{0.803000pt}%
\definecolor{currentstroke}{rgb}{0.690196,0.690196,0.690196}%
\pgfsetstrokecolor{currentstroke}%
\pgfsetstrokeopacity{0.200000}%
\pgfsetdash{{0.800000pt}{1.320000pt}}{0.000000pt}%
\pgfpathmoveto{\pgfqpoint{0.577431in}{1.417511in}}%
\pgfpathlineto{\pgfqpoint{2.804466in}{1.417511in}}%
\pgfusepath{stroke}%
\end{pgfscope}%
\begin{pgfscope}%
\pgfsetbuttcap%
\pgfsetroundjoin%
\definecolor{currentfill}{rgb}{0.000000,0.000000,0.000000}%
\pgfsetfillcolor{currentfill}%
\pgfsetlinewidth{0.803000pt}%
\definecolor{currentstroke}{rgb}{0.000000,0.000000,0.000000}%
\pgfsetstrokecolor{currentstroke}%
\pgfsetdash{}{0pt}%
\pgfsys@defobject{currentmarker}{\pgfqpoint{-0.048611in}{0.000000in}}{\pgfqpoint{-0.000000in}{0.000000in}}{%
\pgfpathmoveto{\pgfqpoint{-0.000000in}{0.000000in}}%
\pgfpathlineto{\pgfqpoint{-0.048611in}{0.000000in}}%
\pgfusepath{stroke,fill}%
}%
\begin{pgfscope}%
\pgfsys@transformshift{0.577431in}{1.417511in}%
\pgfsys@useobject{currentmarker}{}%
\end{pgfscope}%
\end{pgfscope}%
\begin{pgfscope}%
\definecolor{textcolor}{rgb}{0.000000,0.000000,0.000000}%
\pgfsetstrokecolor{textcolor}%
\pgfsetfillcolor{textcolor}%
\pgftext[x=0.279012in, y=1.369285in, left, base]{\color{textcolor}{\rmfamily\fontsize{10.000000}{12.000000}\selectfont\catcode`\^=\active\def^{\ifmmode\sp\else\^{}\fi}\catcode`\%=\active\def
\end{pgfscope}%
\begin{pgfscope}%
\pgfpathrectangle{\pgfqpoint{0.577431in}{0.499691in}}{\pgfqpoint{2.227035in}{2.016969in}}%
\pgfusepath{clip}%
\pgfsetbuttcap%
\pgfsetroundjoin%
\pgfsetlinewidth{0.803000pt}%
\definecolor{currentstroke}{rgb}{0.690196,0.690196,0.690196}%
\pgfsetstrokecolor{currentstroke}%
\pgfsetstrokeopacity{0.200000}%
\pgfsetdash{{0.800000pt}{1.320000pt}}{0.000000pt}%
\pgfpathmoveto{\pgfqpoint{0.577431in}{2.262341in}}%
\pgfpathlineto{\pgfqpoint{2.804466in}{2.262341in}}%
\pgfusepath{stroke}%
\end{pgfscope}%
\begin{pgfscope}%
\pgfsetbuttcap%
\pgfsetroundjoin%
\definecolor{currentfill}{rgb}{0.000000,0.000000,0.000000}%
\pgfsetfillcolor{currentfill}%
\pgfsetlinewidth{0.803000pt}%
\definecolor{currentstroke}{rgb}{0.000000,0.000000,0.000000}%
\pgfsetstrokecolor{currentstroke}%
\pgfsetdash{}{0pt}%
\pgfsys@defobject{currentmarker}{\pgfqpoint{-0.048611in}{0.000000in}}{\pgfqpoint{-0.000000in}{0.000000in}}{%
\pgfpathmoveto{\pgfqpoint{-0.000000in}{0.000000in}}%
\pgfpathlineto{\pgfqpoint{-0.048611in}{0.000000in}}%
\pgfusepath{stroke,fill}%
}%
\begin{pgfscope}%
\pgfsys@transformshift{0.577431in}{2.262341in}%
\pgfsys@useobject{currentmarker}{}%
\end{pgfscope}%
\end{pgfscope}%
\begin{pgfscope}%
\definecolor{textcolor}{rgb}{0.000000,0.000000,0.000000}%
\pgfsetstrokecolor{textcolor}%
\pgfsetfillcolor{textcolor}%
\pgftext[x=0.279012in, y=2.214115in, left, base]{\color{textcolor}{\rmfamily\fontsize{10.000000}{12.000000}\selectfont\catcode`\^=\active\def^{\ifmmode\sp\else\^{}\fi}\catcode`\%=\active\def
\end{pgfscope}%
\begin{pgfscope}%
\pgfsetbuttcap%
\pgfsetroundjoin%
\definecolor{currentfill}{rgb}{0.000000,0.000000,0.000000}%
\pgfsetfillcolor{currentfill}%
\pgfsetlinewidth{0.602250pt}%
\definecolor{currentstroke}{rgb}{0.000000,0.000000,0.000000}%
\pgfsetstrokecolor{currentstroke}%
\pgfsetdash{}{0pt}%
\pgfsys@defobject{currentmarker}{\pgfqpoint{-0.027778in}{0.000000in}}{\pgfqpoint{-0.000000in}{0.000000in}}{%
\pgfpathmoveto{\pgfqpoint{-0.000000in}{0.000000in}}%
\pgfpathlineto{\pgfqpoint{-0.027778in}{0.000000in}}%
\pgfusepath{stroke,fill}%
}%
\begin{pgfscope}%
\pgfsys@transformshift{0.577431in}{0.534023in}%
\pgfsys@useobject{currentmarker}{}%
\end{pgfscope}%
\end{pgfscope}%
\begin{pgfscope}%
\pgfsetbuttcap%
\pgfsetroundjoin%
\definecolor{currentfill}{rgb}{0.000000,0.000000,0.000000}%
\pgfsetfillcolor{currentfill}%
\pgfsetlinewidth{0.602250pt}%
\definecolor{currentstroke}{rgb}{0.000000,0.000000,0.000000}%
\pgfsetstrokecolor{currentstroke}%
\pgfsetdash{}{0pt}%
\pgfsys@defobject{currentmarker}{\pgfqpoint{-0.027778in}{0.000000in}}{\pgfqpoint{-0.000000in}{0.000000in}}{%
\pgfpathmoveto{\pgfqpoint{-0.000000in}{0.000000in}}%
\pgfpathlineto{\pgfqpoint{-0.027778in}{0.000000in}}%
\pgfusepath{stroke,fill}%
}%
\begin{pgfscope}%
\pgfsys@transformshift{0.577431in}{0.827000in}%
\pgfsys@useobject{currentmarker}{}%
\end{pgfscope}%
\end{pgfscope}%
\begin{pgfscope}%
\pgfsetbuttcap%
\pgfsetroundjoin%
\definecolor{currentfill}{rgb}{0.000000,0.000000,0.000000}%
\pgfsetfillcolor{currentfill}%
\pgfsetlinewidth{0.602250pt}%
\definecolor{currentstroke}{rgb}{0.000000,0.000000,0.000000}%
\pgfsetstrokecolor{currentstroke}%
\pgfsetdash{}{0pt}%
\pgfsys@defobject{currentmarker}{\pgfqpoint{-0.027778in}{0.000000in}}{\pgfqpoint{-0.000000in}{0.000000in}}{%
\pgfpathmoveto{\pgfqpoint{-0.000000in}{0.000000in}}%
\pgfpathlineto{\pgfqpoint{-0.027778in}{0.000000in}}%
\pgfusepath{stroke,fill}%
}%
\begin{pgfscope}%
\pgfsys@transformshift{0.577431in}{0.975767in}%
\pgfsys@useobject{currentmarker}{}%
\end{pgfscope}%
\end{pgfscope}%
\begin{pgfscope}%
\pgfsetbuttcap%
\pgfsetroundjoin%
\definecolor{currentfill}{rgb}{0.000000,0.000000,0.000000}%
\pgfsetfillcolor{currentfill}%
\pgfsetlinewidth{0.602250pt}%
\definecolor{currentstroke}{rgb}{0.000000,0.000000,0.000000}%
\pgfsetstrokecolor{currentstroke}%
\pgfsetdash{}{0pt}%
\pgfsys@defobject{currentmarker}{\pgfqpoint{-0.027778in}{0.000000in}}{\pgfqpoint{-0.000000in}{0.000000in}}{%
\pgfpathmoveto{\pgfqpoint{-0.000000in}{0.000000in}}%
\pgfpathlineto{\pgfqpoint{-0.027778in}{0.000000in}}%
\pgfusepath{stroke,fill}%
}%
\begin{pgfscope}%
\pgfsys@transformshift{0.577431in}{1.081319in}%
\pgfsys@useobject{currentmarker}{}%
\end{pgfscope}%
\end{pgfscope}%
\begin{pgfscope}%
\pgfsetbuttcap%
\pgfsetroundjoin%
\definecolor{currentfill}{rgb}{0.000000,0.000000,0.000000}%
\pgfsetfillcolor{currentfill}%
\pgfsetlinewidth{0.602250pt}%
\definecolor{currentstroke}{rgb}{0.000000,0.000000,0.000000}%
\pgfsetstrokecolor{currentstroke}%
\pgfsetdash{}{0pt}%
\pgfsys@defobject{currentmarker}{\pgfqpoint{-0.027778in}{0.000000in}}{\pgfqpoint{-0.000000in}{0.000000in}}{%
\pgfpathmoveto{\pgfqpoint{-0.000000in}{0.000000in}}%
\pgfpathlineto{\pgfqpoint{-0.027778in}{0.000000in}}%
\pgfusepath{stroke,fill}%
}%
\begin{pgfscope}%
\pgfsys@transformshift{0.577431in}{1.163191in}%
\pgfsys@useobject{currentmarker}{}%
\end{pgfscope}%
\end{pgfscope}%
\begin{pgfscope}%
\pgfsetbuttcap%
\pgfsetroundjoin%
\definecolor{currentfill}{rgb}{0.000000,0.000000,0.000000}%
\pgfsetfillcolor{currentfill}%
\pgfsetlinewidth{0.602250pt}%
\definecolor{currentstroke}{rgb}{0.000000,0.000000,0.000000}%
\pgfsetstrokecolor{currentstroke}%
\pgfsetdash{}{0pt}%
\pgfsys@defobject{currentmarker}{\pgfqpoint{-0.027778in}{0.000000in}}{\pgfqpoint{-0.000000in}{0.000000in}}{%
\pgfpathmoveto{\pgfqpoint{-0.000000in}{0.000000in}}%
\pgfpathlineto{\pgfqpoint{-0.027778in}{0.000000in}}%
\pgfusepath{stroke,fill}%
}%
\begin{pgfscope}%
\pgfsys@transformshift{0.577431in}{1.230086in}%
\pgfsys@useobject{currentmarker}{}%
\end{pgfscope}%
\end{pgfscope}%
\begin{pgfscope}%
\pgfsetbuttcap%
\pgfsetroundjoin%
\definecolor{currentfill}{rgb}{0.000000,0.000000,0.000000}%
\pgfsetfillcolor{currentfill}%
\pgfsetlinewidth{0.602250pt}%
\definecolor{currentstroke}{rgb}{0.000000,0.000000,0.000000}%
\pgfsetstrokecolor{currentstroke}%
\pgfsetdash{}{0pt}%
\pgfsys@defobject{currentmarker}{\pgfqpoint{-0.027778in}{0.000000in}}{\pgfqpoint{-0.000000in}{0.000000in}}{%
\pgfpathmoveto{\pgfqpoint{-0.000000in}{0.000000in}}%
\pgfpathlineto{\pgfqpoint{-0.027778in}{0.000000in}}%
\pgfusepath{stroke,fill}%
}%
\begin{pgfscope}%
\pgfsys@transformshift{0.577431in}{1.286645in}%
\pgfsys@useobject{currentmarker}{}%
\end{pgfscope}%
\end{pgfscope}%
\begin{pgfscope}%
\pgfsetbuttcap%
\pgfsetroundjoin%
\definecolor{currentfill}{rgb}{0.000000,0.000000,0.000000}%
\pgfsetfillcolor{currentfill}%
\pgfsetlinewidth{0.602250pt}%
\definecolor{currentstroke}{rgb}{0.000000,0.000000,0.000000}%
\pgfsetstrokecolor{currentstroke}%
\pgfsetdash{}{0pt}%
\pgfsys@defobject{currentmarker}{\pgfqpoint{-0.027778in}{0.000000in}}{\pgfqpoint{-0.000000in}{0.000000in}}{%
\pgfpathmoveto{\pgfqpoint{-0.000000in}{0.000000in}}%
\pgfpathlineto{\pgfqpoint{-0.027778in}{0.000000in}}%
\pgfusepath{stroke,fill}%
}%
\begin{pgfscope}%
\pgfsys@transformshift{0.577431in}{1.335638in}%
\pgfsys@useobject{currentmarker}{}%
\end{pgfscope}%
\end{pgfscope}%
\begin{pgfscope}%
\pgfsetbuttcap%
\pgfsetroundjoin%
\definecolor{currentfill}{rgb}{0.000000,0.000000,0.000000}%
\pgfsetfillcolor{currentfill}%
\pgfsetlinewidth{0.602250pt}%
\definecolor{currentstroke}{rgb}{0.000000,0.000000,0.000000}%
\pgfsetstrokecolor{currentstroke}%
\pgfsetdash{}{0pt}%
\pgfsys@defobject{currentmarker}{\pgfqpoint{-0.027778in}{0.000000in}}{\pgfqpoint{-0.000000in}{0.000000in}}{%
\pgfpathmoveto{\pgfqpoint{-0.000000in}{0.000000in}}%
\pgfpathlineto{\pgfqpoint{-0.027778in}{0.000000in}}%
\pgfusepath{stroke,fill}%
}%
\begin{pgfscope}%
\pgfsys@transformshift{0.577431in}{1.378853in}%
\pgfsys@useobject{currentmarker}{}%
\end{pgfscope}%
\end{pgfscope}%
\begin{pgfscope}%
\pgfsetbuttcap%
\pgfsetroundjoin%
\definecolor{currentfill}{rgb}{0.000000,0.000000,0.000000}%
\pgfsetfillcolor{currentfill}%
\pgfsetlinewidth{0.602250pt}%
\definecolor{currentstroke}{rgb}{0.000000,0.000000,0.000000}%
\pgfsetstrokecolor{currentstroke}%
\pgfsetdash{}{0pt}%
\pgfsys@defobject{currentmarker}{\pgfqpoint{-0.027778in}{0.000000in}}{\pgfqpoint{-0.000000in}{0.000000in}}{%
\pgfpathmoveto{\pgfqpoint{-0.000000in}{0.000000in}}%
\pgfpathlineto{\pgfqpoint{-0.027778in}{0.000000in}}%
\pgfusepath{stroke,fill}%
}%
\begin{pgfscope}%
\pgfsys@transformshift{0.577431in}{1.671830in}%
\pgfsys@useobject{currentmarker}{}%
\end{pgfscope}%
\end{pgfscope}%
\begin{pgfscope}%
\pgfsetbuttcap%
\pgfsetroundjoin%
\definecolor{currentfill}{rgb}{0.000000,0.000000,0.000000}%
\pgfsetfillcolor{currentfill}%
\pgfsetlinewidth{0.602250pt}%
\definecolor{currentstroke}{rgb}{0.000000,0.000000,0.000000}%
\pgfsetstrokecolor{currentstroke}%
\pgfsetdash{}{0pt}%
\pgfsys@defobject{currentmarker}{\pgfqpoint{-0.027778in}{0.000000in}}{\pgfqpoint{-0.000000in}{0.000000in}}{%
\pgfpathmoveto{\pgfqpoint{-0.000000in}{0.000000in}}%
\pgfpathlineto{\pgfqpoint{-0.027778in}{0.000000in}}%
\pgfusepath{stroke,fill}%
}%
\begin{pgfscope}%
\pgfsys@transformshift{0.577431in}{1.820597in}%
\pgfsys@useobject{currentmarker}{}%
\end{pgfscope}%
\end{pgfscope}%
\begin{pgfscope}%
\pgfsetbuttcap%
\pgfsetroundjoin%
\definecolor{currentfill}{rgb}{0.000000,0.000000,0.000000}%
\pgfsetfillcolor{currentfill}%
\pgfsetlinewidth{0.602250pt}%
\definecolor{currentstroke}{rgb}{0.000000,0.000000,0.000000}%
\pgfsetstrokecolor{currentstroke}%
\pgfsetdash{}{0pt}%
\pgfsys@defobject{currentmarker}{\pgfqpoint{-0.027778in}{0.000000in}}{\pgfqpoint{-0.000000in}{0.000000in}}{%
\pgfpathmoveto{\pgfqpoint{-0.000000in}{0.000000in}}%
\pgfpathlineto{\pgfqpoint{-0.027778in}{0.000000in}}%
\pgfusepath{stroke,fill}%
}%
\begin{pgfscope}%
\pgfsys@transformshift{0.577431in}{1.926149in}%
\pgfsys@useobject{currentmarker}{}%
\end{pgfscope}%
\end{pgfscope}%
\begin{pgfscope}%
\pgfsetbuttcap%
\pgfsetroundjoin%
\definecolor{currentfill}{rgb}{0.000000,0.000000,0.000000}%
\pgfsetfillcolor{currentfill}%
\pgfsetlinewidth{0.602250pt}%
\definecolor{currentstroke}{rgb}{0.000000,0.000000,0.000000}%
\pgfsetstrokecolor{currentstroke}%
\pgfsetdash{}{0pt}%
\pgfsys@defobject{currentmarker}{\pgfqpoint{-0.027778in}{0.000000in}}{\pgfqpoint{-0.000000in}{0.000000in}}{%
\pgfpathmoveto{\pgfqpoint{-0.000000in}{0.000000in}}%
\pgfpathlineto{\pgfqpoint{-0.027778in}{0.000000in}}%
\pgfusepath{stroke,fill}%
}%
\begin{pgfscope}%
\pgfsys@transformshift{0.577431in}{2.008022in}%
\pgfsys@useobject{currentmarker}{}%
\end{pgfscope}%
\end{pgfscope}%
\begin{pgfscope}%
\pgfsetbuttcap%
\pgfsetroundjoin%
\definecolor{currentfill}{rgb}{0.000000,0.000000,0.000000}%
\pgfsetfillcolor{currentfill}%
\pgfsetlinewidth{0.602250pt}%
\definecolor{currentstroke}{rgb}{0.000000,0.000000,0.000000}%
\pgfsetstrokecolor{currentstroke}%
\pgfsetdash{}{0pt}%
\pgfsys@defobject{currentmarker}{\pgfqpoint{-0.027778in}{0.000000in}}{\pgfqpoint{-0.000000in}{0.000000in}}{%
\pgfpathmoveto{\pgfqpoint{-0.000000in}{0.000000in}}%
\pgfpathlineto{\pgfqpoint{-0.027778in}{0.000000in}}%
\pgfusepath{stroke,fill}%
}%
\begin{pgfscope}%
\pgfsys@transformshift{0.577431in}{2.074916in}%
\pgfsys@useobject{currentmarker}{}%
\end{pgfscope}%
\end{pgfscope}%
\begin{pgfscope}%
\pgfsetbuttcap%
\pgfsetroundjoin%
\definecolor{currentfill}{rgb}{0.000000,0.000000,0.000000}%
\pgfsetfillcolor{currentfill}%
\pgfsetlinewidth{0.602250pt}%
\definecolor{currentstroke}{rgb}{0.000000,0.000000,0.000000}%
\pgfsetstrokecolor{currentstroke}%
\pgfsetdash{}{0pt}%
\pgfsys@defobject{currentmarker}{\pgfqpoint{-0.027778in}{0.000000in}}{\pgfqpoint{-0.000000in}{0.000000in}}{%
\pgfpathmoveto{\pgfqpoint{-0.000000in}{0.000000in}}%
\pgfpathlineto{\pgfqpoint{-0.027778in}{0.000000in}}%
\pgfusepath{stroke,fill}%
}%
\begin{pgfscope}%
\pgfsys@transformshift{0.577431in}{2.131475in}%
\pgfsys@useobject{currentmarker}{}%
\end{pgfscope}%
\end{pgfscope}%
\begin{pgfscope}%
\pgfsetbuttcap%
\pgfsetroundjoin%
\definecolor{currentfill}{rgb}{0.000000,0.000000,0.000000}%
\pgfsetfillcolor{currentfill}%
\pgfsetlinewidth{0.602250pt}%
\definecolor{currentstroke}{rgb}{0.000000,0.000000,0.000000}%
\pgfsetstrokecolor{currentstroke}%
\pgfsetdash{}{0pt}%
\pgfsys@defobject{currentmarker}{\pgfqpoint{-0.027778in}{0.000000in}}{\pgfqpoint{-0.000000in}{0.000000in}}{%
\pgfpathmoveto{\pgfqpoint{-0.000000in}{0.000000in}}%
\pgfpathlineto{\pgfqpoint{-0.027778in}{0.000000in}}%
\pgfusepath{stroke,fill}%
}%
\begin{pgfscope}%
\pgfsys@transformshift{0.577431in}{2.180468in}%
\pgfsys@useobject{currentmarker}{}%
\end{pgfscope}%
\end{pgfscope}%
\begin{pgfscope}%
\pgfsetbuttcap%
\pgfsetroundjoin%
\definecolor{currentfill}{rgb}{0.000000,0.000000,0.000000}%
\pgfsetfillcolor{currentfill}%
\pgfsetlinewidth{0.602250pt}%
\definecolor{currentstroke}{rgb}{0.000000,0.000000,0.000000}%
\pgfsetstrokecolor{currentstroke}%
\pgfsetdash{}{0pt}%
\pgfsys@defobject{currentmarker}{\pgfqpoint{-0.027778in}{0.000000in}}{\pgfqpoint{-0.000000in}{0.000000in}}{%
\pgfpathmoveto{\pgfqpoint{-0.000000in}{0.000000in}}%
\pgfpathlineto{\pgfqpoint{-0.027778in}{0.000000in}}%
\pgfusepath{stroke,fill}%
}%
\begin{pgfscope}%
\pgfsys@transformshift{0.577431in}{2.223683in}%
\pgfsys@useobject{currentmarker}{}%
\end{pgfscope}%
\end{pgfscope}%
\begin{pgfscope}%
\pgfsetbuttcap%
\pgfsetroundjoin%
\definecolor{currentfill}{rgb}{0.000000,0.000000,0.000000}%
\pgfsetfillcolor{currentfill}%
\pgfsetlinewidth{0.602250pt}%
\definecolor{currentstroke}{rgb}{0.000000,0.000000,0.000000}%
\pgfsetstrokecolor{currentstroke}%
\pgfsetdash{}{0pt}%
\pgfsys@defobject{currentmarker}{\pgfqpoint{-0.027778in}{0.000000in}}{\pgfqpoint{-0.000000in}{0.000000in}}{%
\pgfpathmoveto{\pgfqpoint{-0.000000in}{0.000000in}}%
\pgfpathlineto{\pgfqpoint{-0.027778in}{0.000000in}}%
\pgfusepath{stroke,fill}%
}%
\begin{pgfscope}%
\pgfsys@transformshift{0.577431in}{2.516660in}%
\pgfsys@useobject{currentmarker}{}%
\end{pgfscope}%
\end{pgfscope}%
\begin{pgfscope}%
\definecolor{textcolor}{rgb}{0.000000,0.000000,0.000000}%
\pgfsetstrokecolor{textcolor}%
\pgfsetfillcolor{textcolor}%
\pgftext[x=0.223457in,y=1.508176in,,bottom,rotate=90.000000]{\color{textcolor}{\rmfamily\fontsize{10.000000}{12.000000}\selectfont\catcode`\^=\active\def^{\ifmmode\sp\else\^{}\fi}\catcode`\%=\active\def
\end{pgfscope}%
\begin{pgfscope}%
\pgfpathrectangle{\pgfqpoint{0.577431in}{0.499691in}}{\pgfqpoint{2.227035in}{2.016969in}}%
\pgfusepath{clip}%
\pgfsetbuttcap%
\pgfsetroundjoin%
\pgfsetlinewidth{2.409000pt}%
\definecolor{currentstroke}{rgb}{1.000000,0.000000,0.000000}%
\pgfsetstrokecolor{currentstroke}%
\pgfsetstrokeopacity{0.900000}%
\pgfsetdash{{8.880000pt}{3.840000pt}}{0.000000pt}%
\pgfpathmoveto{\pgfqpoint{0.577431in}{0.572680in}}%
\pgfpathlineto{\pgfqpoint{2.804466in}{0.572680in}}%
\pgfusepath{stroke}%
\end{pgfscope}%
\begin{pgfscope}%
\pgfsetrectcap%
\pgfsetmiterjoin%
\pgfsetlinewidth{0.803000pt}%
\definecolor{currentstroke}{rgb}{0.000000,0.000000,0.000000}%
\pgfsetstrokecolor{currentstroke}%
\pgfsetdash{}{0pt}%
\pgfpathmoveto{\pgfqpoint{0.577431in}{0.499691in}}%
\pgfpathlineto{\pgfqpoint{0.577431in}{2.516660in}}%
\pgfusepath{stroke}%
\end{pgfscope}%
\begin{pgfscope}%
\pgfsetrectcap%
\pgfsetmiterjoin%
\pgfsetlinewidth{0.803000pt}%
\definecolor{currentstroke}{rgb}{0.000000,0.000000,0.000000}%
\pgfsetstrokecolor{currentstroke}%
\pgfsetdash{}{0pt}%
\pgfpathmoveto{\pgfqpoint{2.804466in}{0.499691in}}%
\pgfpathlineto{\pgfqpoint{2.804466in}{2.516660in}}%
\pgfusepath{stroke}%
\end{pgfscope}%
\begin{pgfscope}%
\pgfsetrectcap%
\pgfsetmiterjoin%
\pgfsetlinewidth{0.803000pt}%
\definecolor{currentstroke}{rgb}{0.000000,0.000000,0.000000}%
\pgfsetstrokecolor{currentstroke}%
\pgfsetdash{}{0pt}%
\pgfpathmoveto{\pgfqpoint{0.577431in}{0.499691in}}%
\pgfpathlineto{\pgfqpoint{2.804466in}{0.499691in}}%
\pgfusepath{stroke}%
\end{pgfscope}%
\begin{pgfscope}%
\pgfsetrectcap%
\pgfsetmiterjoin%
\pgfsetlinewidth{0.803000pt}%
\definecolor{currentstroke}{rgb}{0.000000,0.000000,0.000000}%
\pgfsetstrokecolor{currentstroke}%
\pgfsetdash{}{0pt}%
\pgfpathmoveto{\pgfqpoint{0.577431in}{2.516660in}}%
\pgfpathlineto{\pgfqpoint{2.804466in}{2.516660in}}%
\pgfusepath{stroke}%
\end{pgfscope}%
\begin{pgfscope}%
\pgfsetbuttcap%
\pgfsetmiterjoin%
\definecolor{currentfill}{rgb}{1.000000,1.000000,1.000000}%
\pgfsetfillcolor{currentfill}%
\pgfsetlinewidth{0.000000pt}%
\definecolor{currentstroke}{rgb}{0.000000,0.000000,0.000000}%
\pgfsetstrokecolor{currentstroke}%
\pgfsetstrokeopacity{0.000000}%
\pgfsetdash{}{0pt}%
\pgfpathmoveto{\pgfqpoint{2.837872in}{0.499691in}}%
\pgfpathlineto{\pgfqpoint{2.938720in}{0.499691in}}%
\pgfpathlineto{\pgfqpoint{2.938720in}{2.516660in}}%
\pgfpathlineto{\pgfqpoint{2.837872in}{2.516660in}}%
\pgfpathlineto{\pgfqpoint{2.837872in}{0.499691in}}%
\pgfpathclose%
\pgfusepath{fill}%
\end{pgfscope}%
\begin{pgfscope}%
\pgfsys@transformshift{2.836364in}{0.503024in}%
\pgftext[left,bottom]{\includegraphics[interpolate=true,width=0.104545in,height=2.018182in]{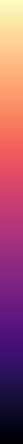}}%
\end{pgfscope}%
\begin{pgfscope}%
\pgfsetbuttcap%
\pgfsetroundjoin%
\definecolor{currentfill}{rgb}{0.000000,0.000000,0.000000}%
\pgfsetfillcolor{currentfill}%
\pgfsetlinewidth{0.803000pt}%
\definecolor{currentstroke}{rgb}{0.000000,0.000000,0.000000}%
\pgfsetstrokecolor{currentstroke}%
\pgfsetdash{}{0pt}%
\pgfsys@defobject{currentmarker}{\pgfqpoint{0.000000in}{0.000000in}}{\pgfqpoint{0.048611in}{0.000000in}}{%
\pgfpathmoveto{\pgfqpoint{0.000000in}{0.000000in}}%
\pgfpathlineto{\pgfqpoint{0.048611in}{0.000000in}}%
\pgfusepath{stroke,fill}%
}%
\begin{pgfscope}%
\pgfsys@transformshift{2.938720in}{0.499691in}%
\pgfsys@useobject{currentmarker}{}%
\end{pgfscope}%
\end{pgfscope}%
\begin{pgfscope}%
\definecolor{textcolor}{rgb}{0.000000,0.000000,0.000000}%
\pgfsetstrokecolor{textcolor}%
\pgfsetfillcolor{textcolor}%
\pgftext[x=3.035942in, y=0.451466in, left, base]{\color{textcolor}{\rmfamily\fontsize{10.000000}{12.000000}\selectfont\catcode`\^=\active\def^{\ifmmode\sp\else\^{}\fi}\catcode`\%=\active\def
\end{pgfscope}%
\begin{pgfscope}%
\pgfsetbuttcap%
\pgfsetroundjoin%
\definecolor{currentfill}{rgb}{0.000000,0.000000,0.000000}%
\pgfsetfillcolor{currentfill}%
\pgfsetlinewidth{0.803000pt}%
\definecolor{currentstroke}{rgb}{0.000000,0.000000,0.000000}%
\pgfsetstrokecolor{currentstroke}%
\pgfsetdash{}{0pt}%
\pgfsys@defobject{currentmarker}{\pgfqpoint{0.000000in}{0.000000in}}{\pgfqpoint{0.048611in}{0.000000in}}{%
\pgfpathmoveto{\pgfqpoint{0.000000in}{0.000000in}}%
\pgfpathlineto{\pgfqpoint{0.048611in}{0.000000in}}%
\pgfusepath{stroke,fill}%
}%
\begin{pgfscope}%
\pgfsys@transformshift{2.938720in}{1.592841in}%
\pgfsys@useobject{currentmarker}{}%
\end{pgfscope}%
\end{pgfscope}%
\begin{pgfscope}%
\definecolor{textcolor}{rgb}{0.000000,0.000000,0.000000}%
\pgfsetstrokecolor{textcolor}%
\pgfsetfillcolor{textcolor}%
\pgftext[x=3.035942in, y=1.544616in, left, base]{\color{textcolor}{\rmfamily\fontsize{10.000000}{12.000000}\selectfont\catcode`\^=\active\def^{\ifmmode\sp\else\^{}\fi}\catcode`\%=\active\def
\end{pgfscope}%
\begin{pgfscope}%
\pgfsetbuttcap%
\pgfsetroundjoin%
\definecolor{currentfill}{rgb}{0.000000,0.000000,0.000000}%
\pgfsetfillcolor{currentfill}%
\pgfsetlinewidth{0.602250pt}%
\definecolor{currentstroke}{rgb}{0.000000,0.000000,0.000000}%
\pgfsetstrokecolor{currentstroke}%
\pgfsetdash{}{0pt}%
\pgfsys@defobject{currentmarker}{\pgfqpoint{0.000000in}{0.000000in}}{\pgfqpoint{0.027778in}{0.000000in}}{%
\pgfpathmoveto{\pgfqpoint{0.000000in}{0.000000in}}%
\pgfpathlineto{\pgfqpoint{0.027778in}{0.000000in}}%
\pgfusepath{stroke,fill}%
}%
\begin{pgfscope}%
\pgfsys@transformshift{2.938720in}{0.828762in}%
\pgfsys@useobject{currentmarker}{}%
\end{pgfscope}%
\end{pgfscope}%
\begin{pgfscope}%
\pgfsetbuttcap%
\pgfsetroundjoin%
\definecolor{currentfill}{rgb}{0.000000,0.000000,0.000000}%
\pgfsetfillcolor{currentfill}%
\pgfsetlinewidth{0.602250pt}%
\definecolor{currentstroke}{rgb}{0.000000,0.000000,0.000000}%
\pgfsetstrokecolor{currentstroke}%
\pgfsetdash{}{0pt}%
\pgfsys@defobject{currentmarker}{\pgfqpoint{0.000000in}{0.000000in}}{\pgfqpoint{0.027778in}{0.000000in}}{%
\pgfpathmoveto{\pgfqpoint{0.000000in}{0.000000in}}%
\pgfpathlineto{\pgfqpoint{0.027778in}{0.000000in}}%
\pgfusepath{stroke,fill}%
}%
\begin{pgfscope}%
\pgfsys@transformshift{2.938720in}{1.021256in}%
\pgfsys@useobject{currentmarker}{}%
\end{pgfscope}%
\end{pgfscope}%
\begin{pgfscope}%
\pgfsetbuttcap%
\pgfsetroundjoin%
\definecolor{currentfill}{rgb}{0.000000,0.000000,0.000000}%
\pgfsetfillcolor{currentfill}%
\pgfsetlinewidth{0.602250pt}%
\definecolor{currentstroke}{rgb}{0.000000,0.000000,0.000000}%
\pgfsetstrokecolor{currentstroke}%
\pgfsetdash{}{0pt}%
\pgfsys@defobject{currentmarker}{\pgfqpoint{0.000000in}{0.000000in}}{\pgfqpoint{0.027778in}{0.000000in}}{%
\pgfpathmoveto{\pgfqpoint{0.000000in}{0.000000in}}%
\pgfpathlineto{\pgfqpoint{0.027778in}{0.000000in}}%
\pgfusepath{stroke,fill}%
}%
\begin{pgfscope}%
\pgfsys@transformshift{2.938720in}{1.157833in}%
\pgfsys@useobject{currentmarker}{}%
\end{pgfscope}%
\end{pgfscope}%
\begin{pgfscope}%
\pgfsetbuttcap%
\pgfsetroundjoin%
\definecolor{currentfill}{rgb}{0.000000,0.000000,0.000000}%
\pgfsetfillcolor{currentfill}%
\pgfsetlinewidth{0.602250pt}%
\definecolor{currentstroke}{rgb}{0.000000,0.000000,0.000000}%
\pgfsetstrokecolor{currentstroke}%
\pgfsetdash{}{0pt}%
\pgfsys@defobject{currentmarker}{\pgfqpoint{0.000000in}{0.000000in}}{\pgfqpoint{0.027778in}{0.000000in}}{%
\pgfpathmoveto{\pgfqpoint{0.000000in}{0.000000in}}%
\pgfpathlineto{\pgfqpoint{0.027778in}{0.000000in}}%
\pgfusepath{stroke,fill}%
}%
\begin{pgfscope}%
\pgfsys@transformshift{2.938720in}{1.263770in}%
\pgfsys@useobject{currentmarker}{}%
\end{pgfscope}%
\end{pgfscope}%
\begin{pgfscope}%
\pgfsetbuttcap%
\pgfsetroundjoin%
\definecolor{currentfill}{rgb}{0.000000,0.000000,0.000000}%
\pgfsetfillcolor{currentfill}%
\pgfsetlinewidth{0.602250pt}%
\definecolor{currentstroke}{rgb}{0.000000,0.000000,0.000000}%
\pgfsetstrokecolor{currentstroke}%
\pgfsetdash{}{0pt}%
\pgfsys@defobject{currentmarker}{\pgfqpoint{0.000000in}{0.000000in}}{\pgfqpoint{0.027778in}{0.000000in}}{%
\pgfpathmoveto{\pgfqpoint{0.000000in}{0.000000in}}%
\pgfpathlineto{\pgfqpoint{0.027778in}{0.000000in}}%
\pgfusepath{stroke,fill}%
}%
\begin{pgfscope}%
\pgfsys@transformshift{2.938720in}{1.350327in}%
\pgfsys@useobject{currentmarker}{}%
\end{pgfscope}%
\end{pgfscope}%
\begin{pgfscope}%
\pgfsetbuttcap%
\pgfsetroundjoin%
\definecolor{currentfill}{rgb}{0.000000,0.000000,0.000000}%
\pgfsetfillcolor{currentfill}%
\pgfsetlinewidth{0.602250pt}%
\definecolor{currentstroke}{rgb}{0.000000,0.000000,0.000000}%
\pgfsetstrokecolor{currentstroke}%
\pgfsetdash{}{0pt}%
\pgfsys@defobject{currentmarker}{\pgfqpoint{0.000000in}{0.000000in}}{\pgfqpoint{0.027778in}{0.000000in}}{%
\pgfpathmoveto{\pgfqpoint{0.000000in}{0.000000in}}%
\pgfpathlineto{\pgfqpoint{0.027778in}{0.000000in}}%
\pgfusepath{stroke,fill}%
}%
\begin{pgfscope}%
\pgfsys@transformshift{2.938720in}{1.423510in}%
\pgfsys@useobject{currentmarker}{}%
\end{pgfscope}%
\end{pgfscope}%
\begin{pgfscope}%
\pgfsetbuttcap%
\pgfsetroundjoin%
\definecolor{currentfill}{rgb}{0.000000,0.000000,0.000000}%
\pgfsetfillcolor{currentfill}%
\pgfsetlinewidth{0.602250pt}%
\definecolor{currentstroke}{rgb}{0.000000,0.000000,0.000000}%
\pgfsetstrokecolor{currentstroke}%
\pgfsetdash{}{0pt}%
\pgfsys@defobject{currentmarker}{\pgfqpoint{0.000000in}{0.000000in}}{\pgfqpoint{0.027778in}{0.000000in}}{%
\pgfpathmoveto{\pgfqpoint{0.000000in}{0.000000in}}%
\pgfpathlineto{\pgfqpoint{0.027778in}{0.000000in}}%
\pgfusepath{stroke,fill}%
}%
\begin{pgfscope}%
\pgfsys@transformshift{2.938720in}{1.486904in}%
\pgfsys@useobject{currentmarker}{}%
\end{pgfscope}%
\end{pgfscope}%
\begin{pgfscope}%
\pgfsetbuttcap%
\pgfsetroundjoin%
\definecolor{currentfill}{rgb}{0.000000,0.000000,0.000000}%
\pgfsetfillcolor{currentfill}%
\pgfsetlinewidth{0.602250pt}%
\definecolor{currentstroke}{rgb}{0.000000,0.000000,0.000000}%
\pgfsetstrokecolor{currentstroke}%
\pgfsetdash{}{0pt}%
\pgfsys@defobject{currentmarker}{\pgfqpoint{0.000000in}{0.000000in}}{\pgfqpoint{0.027778in}{0.000000in}}{%
\pgfpathmoveto{\pgfqpoint{0.000000in}{0.000000in}}%
\pgfpathlineto{\pgfqpoint{0.027778in}{0.000000in}}%
\pgfusepath{stroke,fill}%
}%
\begin{pgfscope}%
\pgfsys@transformshift{2.938720in}{1.542821in}%
\pgfsys@useobject{currentmarker}{}%
\end{pgfscope}%
\end{pgfscope}%
\begin{pgfscope}%
\pgfsetbuttcap%
\pgfsetroundjoin%
\definecolor{currentfill}{rgb}{0.000000,0.000000,0.000000}%
\pgfsetfillcolor{currentfill}%
\pgfsetlinewidth{0.602250pt}%
\definecolor{currentstroke}{rgb}{0.000000,0.000000,0.000000}%
\pgfsetstrokecolor{currentstroke}%
\pgfsetdash{}{0pt}%
\pgfsys@defobject{currentmarker}{\pgfqpoint{0.000000in}{0.000000in}}{\pgfqpoint{0.027778in}{0.000000in}}{%
\pgfpathmoveto{\pgfqpoint{0.000000in}{0.000000in}}%
\pgfpathlineto{\pgfqpoint{0.027778in}{0.000000in}}%
\pgfusepath{stroke,fill}%
}%
\begin{pgfscope}%
\pgfsys@transformshift{2.938720in}{1.921912in}%
\pgfsys@useobject{currentmarker}{}%
\end{pgfscope}%
\end{pgfscope}%
\begin{pgfscope}%
\pgfsetbuttcap%
\pgfsetroundjoin%
\definecolor{currentfill}{rgb}{0.000000,0.000000,0.000000}%
\pgfsetfillcolor{currentfill}%
\pgfsetlinewidth{0.602250pt}%
\definecolor{currentstroke}{rgb}{0.000000,0.000000,0.000000}%
\pgfsetstrokecolor{currentstroke}%
\pgfsetdash{}{0pt}%
\pgfsys@defobject{currentmarker}{\pgfqpoint{0.000000in}{0.000000in}}{\pgfqpoint{0.027778in}{0.000000in}}{%
\pgfpathmoveto{\pgfqpoint{0.000000in}{0.000000in}}%
\pgfpathlineto{\pgfqpoint{0.027778in}{0.000000in}}%
\pgfusepath{stroke,fill}%
}%
\begin{pgfscope}%
\pgfsys@transformshift{2.938720in}{2.114406in}%
\pgfsys@useobject{currentmarker}{}%
\end{pgfscope}%
\end{pgfscope}%
\begin{pgfscope}%
\pgfsetbuttcap%
\pgfsetroundjoin%
\definecolor{currentfill}{rgb}{0.000000,0.000000,0.000000}%
\pgfsetfillcolor{currentfill}%
\pgfsetlinewidth{0.602250pt}%
\definecolor{currentstroke}{rgb}{0.000000,0.000000,0.000000}%
\pgfsetstrokecolor{currentstroke}%
\pgfsetdash{}{0pt}%
\pgfsys@defobject{currentmarker}{\pgfqpoint{0.000000in}{0.000000in}}{\pgfqpoint{0.027778in}{0.000000in}}{%
\pgfpathmoveto{\pgfqpoint{0.000000in}{0.000000in}}%
\pgfpathlineto{\pgfqpoint{0.027778in}{0.000000in}}%
\pgfusepath{stroke,fill}%
}%
\begin{pgfscope}%
\pgfsys@transformshift{2.938720in}{2.250983in}%
\pgfsys@useobject{currentmarker}{}%
\end{pgfscope}%
\end{pgfscope}%
\begin{pgfscope}%
\pgfsetbuttcap%
\pgfsetroundjoin%
\definecolor{currentfill}{rgb}{0.000000,0.000000,0.000000}%
\pgfsetfillcolor{currentfill}%
\pgfsetlinewidth{0.602250pt}%
\definecolor{currentstroke}{rgb}{0.000000,0.000000,0.000000}%
\pgfsetstrokecolor{currentstroke}%
\pgfsetdash{}{0pt}%
\pgfsys@defobject{currentmarker}{\pgfqpoint{0.000000in}{0.000000in}}{\pgfqpoint{0.027778in}{0.000000in}}{%
\pgfpathmoveto{\pgfqpoint{0.000000in}{0.000000in}}%
\pgfpathlineto{\pgfqpoint{0.027778in}{0.000000in}}%
\pgfusepath{stroke,fill}%
}%
\begin{pgfscope}%
\pgfsys@transformshift{2.938720in}{2.356920in}%
\pgfsys@useobject{currentmarker}{}%
\end{pgfscope}%
\end{pgfscope}%
\begin{pgfscope}%
\pgfsetbuttcap%
\pgfsetroundjoin%
\definecolor{currentfill}{rgb}{0.000000,0.000000,0.000000}%
\pgfsetfillcolor{currentfill}%
\pgfsetlinewidth{0.602250pt}%
\definecolor{currentstroke}{rgb}{0.000000,0.000000,0.000000}%
\pgfsetstrokecolor{currentstroke}%
\pgfsetdash{}{0pt}%
\pgfsys@defobject{currentmarker}{\pgfqpoint{0.000000in}{0.000000in}}{\pgfqpoint{0.027778in}{0.000000in}}{%
\pgfpathmoveto{\pgfqpoint{0.000000in}{0.000000in}}%
\pgfpathlineto{\pgfqpoint{0.027778in}{0.000000in}}%
\pgfusepath{stroke,fill}%
}%
\begin{pgfscope}%
\pgfsys@transformshift{2.938720in}{2.443477in}%
\pgfsys@useobject{currentmarker}{}%
\end{pgfscope}%
\end{pgfscope}%
\begin{pgfscope}%
\pgfsetbuttcap%
\pgfsetroundjoin%
\definecolor{currentfill}{rgb}{0.000000,0.000000,0.000000}%
\pgfsetfillcolor{currentfill}%
\pgfsetlinewidth{0.602250pt}%
\definecolor{currentstroke}{rgb}{0.000000,0.000000,0.000000}%
\pgfsetstrokecolor{currentstroke}%
\pgfsetdash{}{0pt}%
\pgfsys@defobject{currentmarker}{\pgfqpoint{0.000000in}{0.000000in}}{\pgfqpoint{0.027778in}{0.000000in}}{%
\pgfpathmoveto{\pgfqpoint{0.000000in}{0.000000in}}%
\pgfpathlineto{\pgfqpoint{0.027778in}{0.000000in}}%
\pgfusepath{stroke,fill}%
}%
\begin{pgfscope}%
\pgfsys@transformshift{2.938720in}{2.516660in}%
\pgfsys@useobject{currentmarker}{}%
\end{pgfscope}%
\end{pgfscope}%
\begin{pgfscope}%
\definecolor{textcolor}{rgb}{0.000000,0.000000,0.000000}%
\pgfsetstrokecolor{textcolor}%
\pgfsetfillcolor{textcolor}%
\pgftext[x=3.292695in,y=1.508176in,,top,rotate=90.000000]{\color{textcolor}{\rmfamily\fontsize{10.000000}{12.000000}\selectfont\catcode`\^=\active\def^{\ifmmode\sp\else\^{}\fi}\catcode`\%=\active\def
\end{pgfscope}%
\begin{pgfscope}%
\pgfsetrectcap%
\pgfsetmiterjoin%
\pgfsetlinewidth{0.803000pt}%
\definecolor{currentstroke}{rgb}{0.000000,0.000000,0.000000}%
\pgfsetstrokecolor{currentstroke}%
\pgfsetdash{}{0pt}%
\pgfpathmoveto{\pgfqpoint{2.837872in}{0.499691in}}%
\pgfpathlineto{\pgfqpoint{2.888296in}{0.499691in}}%
\pgfpathlineto{\pgfqpoint{2.938720in}{0.499691in}}%
\pgfpathlineto{\pgfqpoint{2.938720in}{2.516660in}}%
\pgfpathlineto{\pgfqpoint{2.888296in}{2.516660in}}%
\pgfpathlineto{\pgfqpoint{2.837872in}{2.516660in}}%
\pgfpathlineto{\pgfqpoint{2.837872in}{0.499691in}}%
\pgfpathclose%
\pgfusepath{stroke}%
\end{pgfscope}%
\end{pgfpicture}%
\makeatother%
\endgroup%

%% file: figures/DEJMPS-circuit.tex
\begin{quantikz}
    \lstick[2]{Pair 1} 
        & \gate{\sqrt{X}}
        & \ctrl{2}
        &
        & \gate{\sqrt{X}}
        & \ctrl{4}
        &
        & \\
        & \gate{\sqrt{X}^\dag}
        &
        & \ctrl{2}
        & \gate{\sqrt{X}^\dag}
        &
        & \ctrl{4}
        & \\
    \lstick[2]{Pair 2} 
        & \gate{\sqrt{X}}
        & \targ{}
        &
        & \meter{} \\
        & \gate{\sqrt{X}^\dag}
        &
        & \targ{}
        & \meter{} \\
    \lstick[2]{Pair 3} 
        & \gate{\sqrt{X}}
        & \ctrl{2}
        &
        & \gate{\sqrt{X}}
        & \targ{}
        &
        & \meter{} \\
        & \gate{\sqrt{X}^\dag}
        &
        & \ctrl{2}
        & \gate{\sqrt{X}^\dag}
        &
        & \targ{}
        & \meter{} \\
    \lstick[2]{Pair 4} 
        & \gate{\sqrt{X}}
        & \targ{}
        &
        & \meter{} \\
        & \gate{\sqrt{X}^\dag}
        &
        & \targ{}
        & \meter{}
\end{quantikz}

%% file: figures/ratio_comparison.pgf
\begingroup%
\makeatletter%
\begin{pgfpicture}%
\pgfpathrectangle{\pgfpointorigin}{\pgfqpoint{3.400000in}{2.500000in}}%
\pgfusepath{use as bounding box, clip}%
\begin{pgfscope}%
\pgfsetbuttcap%
\pgfsetmiterjoin%
\definecolor{currentfill}{rgb}{1.000000,1.000000,1.000000}%
\pgfsetfillcolor{currentfill}%
\pgfsetlinewidth{0.000000pt}%
\definecolor{currentstroke}{rgb}{1.000000,1.000000,1.000000}%
\pgfsetstrokecolor{currentstroke}%
\pgfsetdash{}{0pt}%
\pgfpathmoveto{\pgfqpoint{0.000000in}{0.000000in}}%
\pgfpathlineto{\pgfqpoint{3.400000in}{0.000000in}}%
\pgfpathlineto{\pgfqpoint{3.400000in}{2.500000in}}%
\pgfpathlineto{\pgfqpoint{0.000000in}{2.500000in}}%
\pgfpathlineto{\pgfqpoint{0.000000in}{0.000000in}}%
\pgfpathclose%
\pgfusepath{fill}%
\end{pgfscope}%
\begin{pgfscope}%
\pgfsetbuttcap%
\pgfsetmiterjoin%
\definecolor{currentfill}{rgb}{1.000000,1.000000,1.000000}%
\pgfsetfillcolor{currentfill}%
\pgfsetlinewidth{0.000000pt}%
\definecolor{currentstroke}{rgb}{0.000000,0.000000,0.000000}%
\pgfsetstrokecolor{currentstroke}%
\pgfsetstrokeopacity{0.000000}%
\pgfsetdash{}{0pt}%
\pgfpathmoveto{\pgfqpoint{0.564819in}{0.441361in}}%
\pgfpathlineto{\pgfqpoint{2.677025in}{0.441361in}}%
\pgfpathlineto{\pgfqpoint{2.677025in}{2.458330in}}%
\pgfpathlineto{\pgfqpoint{0.564819in}{2.458330in}}%
\pgfpathlineto{\pgfqpoint{0.564819in}{0.441361in}}%
\pgfpathclose%
\pgfusepath{fill}%
\end{pgfscope}%
\begin{pgfscope}%
\pgfsys@transformshift{0.560000in}{0.440000in}%
\pgftext[left,bottom]{\includegraphics[interpolate=true,width=2.120000in,height=2.020000in]{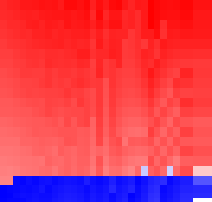}}%
\end{pgfscope}%
\begin{pgfscope}%
\pgfsetbuttcap%
\pgfsetroundjoin%
\definecolor{currentfill}{rgb}{0.000000,0.000000,0.000000}%
\pgfsetfillcolor{currentfill}%
\pgfsetlinewidth{0.803000pt}%
\definecolor{currentstroke}{rgb}{0.000000,0.000000,0.000000}%
\pgfsetstrokecolor{currentstroke}%
\pgfsetdash{}{0pt}%
\pgfsys@defobject{currentmarker}{\pgfqpoint{0.000000in}{-0.048611in}}{\pgfqpoint{0.000000in}{0.000000in}}{%
\pgfpathmoveto{\pgfqpoint{0.000000in}{0.000000in}}%
\pgfpathlineto{\pgfqpoint{0.000000in}{-0.048611in}}%
\pgfusepath{stroke,fill}%
}%
\begin{pgfscope}%
\pgfsys@transformshift{1.108872in}{0.441361in}%
\pgfsys@useobject{currentmarker}{}%
\end{pgfscope}%
\end{pgfscope}%
\begin{pgfscope}%
\definecolor{textcolor}{rgb}{0.000000,0.000000,0.000000}%
\pgfsetstrokecolor{textcolor}%
\pgfsetfillcolor{textcolor}%
\pgftext[x=1.108872in,y=0.344139in,,top]{\color{textcolor}{\rmfamily\fontsize{10.000000}{12.000000}\selectfont\catcode`\^=\active\def^{\ifmmode\sp\else\^{}\fi}\catcode`\%=\active\def
\end{pgfscope}%
\begin{pgfscope}%
\pgfsetbuttcap%
\pgfsetroundjoin%
\definecolor{currentfill}{rgb}{0.000000,0.000000,0.000000}%
\pgfsetfillcolor{currentfill}%
\pgfsetlinewidth{0.803000pt}%
\definecolor{currentstroke}{rgb}{0.000000,0.000000,0.000000}%
\pgfsetstrokecolor{currentstroke}%
\pgfsetdash{}{0pt}%
\pgfsys@defobject{currentmarker}{\pgfqpoint{0.000000in}{-0.048611in}}{\pgfqpoint{0.000000in}{0.000000in}}{%
\pgfpathmoveto{\pgfqpoint{0.000000in}{0.000000in}}%
\pgfpathlineto{\pgfqpoint{0.000000in}{-0.048611in}}%
\pgfusepath{stroke,fill}%
}%
\begin{pgfscope}%
\pgfsys@transformshift{1.748935in}{0.441361in}%
\pgfsys@useobject{currentmarker}{}%
\end{pgfscope}%
\end{pgfscope}%
\begin{pgfscope}%
\definecolor{textcolor}{rgb}{0.000000,0.000000,0.000000}%
\pgfsetstrokecolor{textcolor}%
\pgfsetfillcolor{textcolor}%
\pgftext[x=1.748935in,y=0.344139in,,top]{\color{textcolor}{\rmfamily\fontsize{10.000000}{12.000000}\selectfont\catcode`\^=\active\def^{\ifmmode\sp\else\^{}\fi}\catcode`\%=\active\def
\end{pgfscope}%
\begin{pgfscope}%
\pgfsetbuttcap%
\pgfsetroundjoin%
\definecolor{currentfill}{rgb}{0.000000,0.000000,0.000000}%
\pgfsetfillcolor{currentfill}%
\pgfsetlinewidth{0.803000pt}%
\definecolor{currentstroke}{rgb}{0.000000,0.000000,0.000000}%
\pgfsetstrokecolor{currentstroke}%
\pgfsetdash{}{0pt}%
\pgfsys@defobject{currentmarker}{\pgfqpoint{0.000000in}{-0.048611in}}{\pgfqpoint{0.000000in}{0.000000in}}{%
\pgfpathmoveto{\pgfqpoint{0.000000in}{0.000000in}}%
\pgfpathlineto{\pgfqpoint{0.000000in}{-0.048611in}}%
\pgfusepath{stroke,fill}%
}%
\begin{pgfscope}%
\pgfsys@transformshift{2.388997in}{0.441361in}%
\pgfsys@useobject{currentmarker}{}%
\end{pgfscope}%
\end{pgfscope}%
\begin{pgfscope}%
\definecolor{textcolor}{rgb}{0.000000,0.000000,0.000000}%
\pgfsetstrokecolor{textcolor}%
\pgfsetfillcolor{textcolor}%
\pgftext[x=2.388997in,y=0.344139in,,top]{\color{textcolor}{\rmfamily\fontsize{10.000000}{12.000000}\selectfont\catcode`\^=\active\def^{\ifmmode\sp\else\^{}\fi}\catcode`\%=\active\def
\end{pgfscope}%
\begin{pgfscope}%
\definecolor{textcolor}{rgb}{0.000000,0.000000,0.000000}%
\pgfsetstrokecolor{textcolor}%
\pgfsetfillcolor{textcolor}%
\pgftext[x=1.620922in,y=0.165127in,,top]{\color{textcolor}{\rmfamily\fontsize{10.000000}{12.000000}\selectfont\catcode`\^=\active\def^{\ifmmode\sp\else\^{}\fi}\catcode`\%=\active\def
\end{pgfscope}%
\begin{pgfscope}%
\pgfsetbuttcap%
\pgfsetroundjoin%
\definecolor{currentfill}{rgb}{0.000000,0.000000,0.000000}%
\pgfsetfillcolor{currentfill}%
\pgfsetlinewidth{0.803000pt}%
\definecolor{currentstroke}{rgb}{0.000000,0.000000,0.000000}%
\pgfsetstrokecolor{currentstroke}%
\pgfsetdash{}{0pt}%
\pgfsys@defobject{currentmarker}{\pgfqpoint{-0.048611in}{0.000000in}}{\pgfqpoint{-0.000000in}{0.000000in}}{%
\pgfpathmoveto{\pgfqpoint{-0.000000in}{0.000000in}}%
\pgfpathlineto{\pgfqpoint{-0.048611in}{0.000000in}}%
\pgfusepath{stroke,fill}%
}%
\begin{pgfscope}%
\pgfsys@transformshift{0.564819in}{0.460849in}%
\pgfsys@useobject{currentmarker}{}%
\end{pgfscope}%
\end{pgfscope}%
\begin{pgfscope}%
\definecolor{textcolor}{rgb}{0.000000,0.000000,0.000000}%
\pgfsetstrokecolor{textcolor}%
\pgfsetfillcolor{textcolor}%
\pgftext[x=0.220682in, y=0.412623in, left, base]{\color{textcolor}{\rmfamily\fontsize{10.000000}{12.000000}\selectfont\catcode`\^=\active\def^{\ifmmode\sp\else\^{}\fi}\catcode`\%=\active\def
\end{pgfscope}%
\begin{pgfscope}%
\pgfsetbuttcap%
\pgfsetroundjoin%
\definecolor{currentfill}{rgb}{0.000000,0.000000,0.000000}%
\pgfsetfillcolor{currentfill}%
\pgfsetlinewidth{0.803000pt}%
\definecolor{currentstroke}{rgb}{0.000000,0.000000,0.000000}%
\pgfsetstrokecolor{currentstroke}%
\pgfsetdash{}{0pt}%
\pgfsys@defobject{currentmarker}{\pgfqpoint{-0.048611in}{0.000000in}}{\pgfqpoint{-0.000000in}{0.000000in}}{%
\pgfpathmoveto{\pgfqpoint{-0.000000in}{0.000000in}}%
\pgfpathlineto{\pgfqpoint{-0.048611in}{0.000000in}}%
\pgfusepath{stroke,fill}%
}%
\begin{pgfscope}%
\pgfsys@transformshift{0.564819in}{0.850601in}%
\pgfsys@useobject{currentmarker}{}%
\end{pgfscope}%
\end{pgfscope}%
\begin{pgfscope}%
\definecolor{textcolor}{rgb}{0.000000,0.000000,0.000000}%
\pgfsetstrokecolor{textcolor}%
\pgfsetfillcolor{textcolor}%
\pgftext[x=0.220682in, y=0.802376in, left, base]{\color{textcolor}{\rmfamily\fontsize{10.000000}{12.000000}\selectfont\catcode`\^=\active\def^{\ifmmode\sp\else\^{}\fi}\catcode`\%=\active\def
\end{pgfscope}%
\begin{pgfscope}%
\pgfsetbuttcap%
\pgfsetroundjoin%
\definecolor{currentfill}{rgb}{0.000000,0.000000,0.000000}%
\pgfsetfillcolor{currentfill}%
\pgfsetlinewidth{0.803000pt}%
\definecolor{currentstroke}{rgb}{0.000000,0.000000,0.000000}%
\pgfsetstrokecolor{currentstroke}%
\pgfsetdash{}{0pt}%
\pgfsys@defobject{currentmarker}{\pgfqpoint{-0.048611in}{0.000000in}}{\pgfqpoint{-0.000000in}{0.000000in}}{%
\pgfpathmoveto{\pgfqpoint{-0.000000in}{0.000000in}}%
\pgfpathlineto{\pgfqpoint{-0.048611in}{0.000000in}}%
\pgfusepath{stroke,fill}%
}%
\begin{pgfscope}%
\pgfsys@transformshift{0.564819in}{1.240354in}%
\pgfsys@useobject{currentmarker}{}%
\end{pgfscope}%
\end{pgfscope}%
\begin{pgfscope}%
\definecolor{textcolor}{rgb}{0.000000,0.000000,0.000000}%
\pgfsetstrokecolor{textcolor}%
\pgfsetfillcolor{textcolor}%
\pgftext[x=0.220682in, y=1.192128in, left, base]{\color{textcolor}{\rmfamily\fontsize{10.000000}{12.000000}\selectfont\catcode`\^=\active\def^{\ifmmode\sp\else\^{}\fi}\catcode`\%=\active\def
\end{pgfscope}%
\begin{pgfscope}%
\pgfsetbuttcap%
\pgfsetroundjoin%
\definecolor{currentfill}{rgb}{0.000000,0.000000,0.000000}%
\pgfsetfillcolor{currentfill}%
\pgfsetlinewidth{0.803000pt}%
\definecolor{currentstroke}{rgb}{0.000000,0.000000,0.000000}%
\pgfsetstrokecolor{currentstroke}%
\pgfsetdash{}{0pt}%
\pgfsys@defobject{currentmarker}{\pgfqpoint{-0.048611in}{0.000000in}}{\pgfqpoint{-0.000000in}{0.000000in}}{%
\pgfpathmoveto{\pgfqpoint{-0.000000in}{0.000000in}}%
\pgfpathlineto{\pgfqpoint{-0.048611in}{0.000000in}}%
\pgfusepath{stroke,fill}%
}%
\begin{pgfscope}%
\pgfsys@transformshift{0.564819in}{1.630106in}%
\pgfsys@useobject{currentmarker}{}%
\end{pgfscope}%
\end{pgfscope}%
\begin{pgfscope}%
\definecolor{textcolor}{rgb}{0.000000,0.000000,0.000000}%
\pgfsetstrokecolor{textcolor}%
\pgfsetfillcolor{textcolor}%
\pgftext[x=0.220682in, y=1.581881in, left, base]{\color{textcolor}{\rmfamily\fontsize{10.000000}{12.000000}\selectfont\catcode`\^=\active\def^{\ifmmode\sp\else\^{}\fi}\catcode`\%=\active\def
\end{pgfscope}%
\begin{pgfscope}%
\pgfsetbuttcap%
\pgfsetroundjoin%
\definecolor{currentfill}{rgb}{0.000000,0.000000,0.000000}%
\pgfsetfillcolor{currentfill}%
\pgfsetlinewidth{0.803000pt}%
\definecolor{currentstroke}{rgb}{0.000000,0.000000,0.000000}%
\pgfsetstrokecolor{currentstroke}%
\pgfsetdash{}{0pt}%
\pgfsys@defobject{currentmarker}{\pgfqpoint{-0.048611in}{0.000000in}}{\pgfqpoint{-0.000000in}{0.000000in}}{%
\pgfpathmoveto{\pgfqpoint{-0.000000in}{0.000000in}}%
\pgfpathlineto{\pgfqpoint{-0.048611in}{0.000000in}}%
\pgfusepath{stroke,fill}%
}%
\begin{pgfscope}%
\pgfsys@transformshift{0.564819in}{2.019859in}%
\pgfsys@useobject{currentmarker}{}%
\end{pgfscope}%
\end{pgfscope}%
\begin{pgfscope}%
\definecolor{textcolor}{rgb}{0.000000,0.000000,0.000000}%
\pgfsetstrokecolor{textcolor}%
\pgfsetfillcolor{textcolor}%
\pgftext[x=0.220682in, y=1.971633in, left, base]{\color{textcolor}{\rmfamily\fontsize{10.000000}{12.000000}\selectfont\catcode`\^=\active\def^{\ifmmode\sp\else\^{}\fi}\catcode`\%=\active\def
\end{pgfscope}%
\begin{pgfscope}%
\pgfsetbuttcap%
\pgfsetroundjoin%
\definecolor{currentfill}{rgb}{0.000000,0.000000,0.000000}%
\pgfsetfillcolor{currentfill}%
\pgfsetlinewidth{0.803000pt}%
\definecolor{currentstroke}{rgb}{0.000000,0.000000,0.000000}%
\pgfsetstrokecolor{currentstroke}%
\pgfsetdash{}{0pt}%
\pgfsys@defobject{currentmarker}{\pgfqpoint{-0.048611in}{0.000000in}}{\pgfqpoint{-0.000000in}{0.000000in}}{%
\pgfpathmoveto{\pgfqpoint{-0.000000in}{0.000000in}}%
\pgfpathlineto{\pgfqpoint{-0.048611in}{0.000000in}}%
\pgfusepath{stroke,fill}%
}%
\begin{pgfscope}%
\pgfsys@transformshift{0.564819in}{2.409611in}%
\pgfsys@useobject{currentmarker}{}%
\end{pgfscope}%
\end{pgfscope}%
\begin{pgfscope}%
\definecolor{textcolor}{rgb}{0.000000,0.000000,0.000000}%
\pgfsetstrokecolor{textcolor}%
\pgfsetfillcolor{textcolor}%
\pgftext[x=0.220682in, y=2.361386in, left, base]{\color{textcolor}{\rmfamily\fontsize{10.000000}{12.000000}\selectfont\catcode`\^=\active\def^{\ifmmode\sp\else\^{}\fi}\catcode`\%=\active\def
\end{pgfscope}%
\begin{pgfscope}%
\definecolor{textcolor}{rgb}{0.000000,0.000000,0.000000}%
\pgfsetstrokecolor{textcolor}%
\pgfsetfillcolor{textcolor}%
\pgftext[x=0.165127in,y=1.449846in,,bottom,rotate=90.000000]{\color{textcolor}{\rmfamily\fontsize{10.000000}{12.000000}\selectfont\catcode`\^=\active\def^{\ifmmode\sp\else\^{}\fi}\catcode`\%=\active\def
\end{pgfscope}%
\begin{pgfscope}%
\pgfsetrectcap%
\pgfsetmiterjoin%
\pgfsetlinewidth{0.803000pt}%
\definecolor{currentstroke}{rgb}{0.000000,0.000000,0.000000}%
\pgfsetstrokecolor{currentstroke}%
\pgfsetdash{}{0pt}%
\pgfpathmoveto{\pgfqpoint{0.564819in}{0.441361in}}%
\pgfpathlineto{\pgfqpoint{0.564819in}{2.458330in}}%
\pgfusepath{stroke}%
\end{pgfscope}%
\begin{pgfscope}%
\pgfsetrectcap%
\pgfsetmiterjoin%
\pgfsetlinewidth{0.803000pt}%
\definecolor{currentstroke}{rgb}{0.000000,0.000000,0.000000}%
\pgfsetstrokecolor{currentstroke}%
\pgfsetdash{}{0pt}%
\pgfpathmoveto{\pgfqpoint{2.677025in}{0.441361in}}%
\pgfpathlineto{\pgfqpoint{2.677025in}{2.458330in}}%
\pgfusepath{stroke}%
\end{pgfscope}%
\begin{pgfscope}%
\pgfsetrectcap%
\pgfsetmiterjoin%
\pgfsetlinewidth{0.803000pt}%
\definecolor{currentstroke}{rgb}{0.000000,0.000000,0.000000}%
\pgfsetstrokecolor{currentstroke}%
\pgfsetdash{}{0pt}%
\pgfpathmoveto{\pgfqpoint{0.564819in}{0.441361in}}%
\pgfpathlineto{\pgfqpoint{2.677025in}{0.441361in}}%
\pgfusepath{stroke}%
\end{pgfscope}%
\begin{pgfscope}%
\pgfsetrectcap%
\pgfsetmiterjoin%
\pgfsetlinewidth{0.803000pt}%
\definecolor{currentstroke}{rgb}{0.000000,0.000000,0.000000}%
\pgfsetstrokecolor{currentstroke}%
\pgfsetdash{}{0pt}%
\pgfpathmoveto{\pgfqpoint{0.564819in}{2.458330in}}%
\pgfpathlineto{\pgfqpoint{2.677025in}{2.458330in}}%
\pgfusepath{stroke}%
\end{pgfscope}%
\begin{pgfscope}%
\pgfsetbuttcap%
\pgfsetmiterjoin%
\definecolor{currentfill}{rgb}{1.000000,1.000000,1.000000}%
\pgfsetfillcolor{currentfill}%
\pgfsetlinewidth{0.000000pt}%
\definecolor{currentstroke}{rgb}{0.000000,0.000000,0.000000}%
\pgfsetstrokecolor{currentstroke}%
\pgfsetstrokeopacity{0.000000}%
\pgfsetdash{}{0pt}%
\pgfpathmoveto{\pgfqpoint{2.782636in}{0.441361in}}%
\pgfpathlineto{\pgfqpoint{2.883484in}{0.441361in}}%
\pgfpathlineto{\pgfqpoint{2.883484in}{2.458330in}}%
\pgfpathlineto{\pgfqpoint{2.782636in}{2.458330in}}%
\pgfpathlineto{\pgfqpoint{2.782636in}{0.441361in}}%
\pgfpathclose%
\pgfusepath{fill}%
\end{pgfscope}%
\begin{pgfscope}%
\pgfsys@transformshift{2.780000in}{0.440000in}%
\pgftext[left,bottom]{\includegraphics[interpolate=true,width=0.100000in,height=2.020000in]{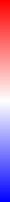}}%
\end{pgfscope}%
\begin{pgfscope}%
\pgfsetbuttcap%
\pgfsetroundjoin%
\definecolor{currentfill}{rgb}{0.000000,0.000000,0.000000}%
\pgfsetfillcolor{currentfill}%
\pgfsetlinewidth{0.803000pt}%
\definecolor{currentstroke}{rgb}{0.000000,0.000000,0.000000}%
\pgfsetstrokecolor{currentstroke}%
\pgfsetdash{}{0pt}%
\pgfsys@defobject{currentmarker}{\pgfqpoint{0.000000in}{0.000000in}}{\pgfqpoint{0.048611in}{0.000000in}}{%
\pgfpathmoveto{\pgfqpoint{0.000000in}{0.000000in}}%
\pgfpathlineto{\pgfqpoint{0.048611in}{0.000000in}}%
\pgfusepath{stroke,fill}%
}%
\begin{pgfscope}%
\pgfsys@transformshift{2.883484in}{0.532683in}%
\pgfsys@useobject{currentmarker}{}%
\end{pgfscope}%
\end{pgfscope}%
\begin{pgfscope}%
\definecolor{textcolor}{rgb}{0.000000,0.000000,0.000000}%
\pgfsetstrokecolor{textcolor}%
\pgfsetfillcolor{textcolor}%
\pgftext[x=2.980706in, y=0.484457in, left, base]{\color{textcolor}{\rmfamily\fontsize{10.000000}{12.000000}\selectfont\catcode`\^=\active\def^{\ifmmode\sp\else\^{}\fi}\catcode`\%=\active\def
\end{pgfscope}%
\begin{pgfscope}%
\pgfsetbuttcap%
\pgfsetroundjoin%
\definecolor{currentfill}{rgb}{0.000000,0.000000,0.000000}%
\pgfsetfillcolor{currentfill}%
\pgfsetlinewidth{0.803000pt}%
\definecolor{currentstroke}{rgb}{0.000000,0.000000,0.000000}%
\pgfsetstrokecolor{currentstroke}%
\pgfsetdash{}{0pt}%
\pgfsys@defobject{currentmarker}{\pgfqpoint{0.000000in}{0.000000in}}{\pgfqpoint{0.048611in}{0.000000in}}{%
\pgfpathmoveto{\pgfqpoint{0.000000in}{0.000000in}}%
\pgfpathlineto{\pgfqpoint{0.048611in}{0.000000in}}%
\pgfusepath{stroke,fill}%
}%
\begin{pgfscope}%
\pgfsys@transformshift{2.883484in}{0.985394in}%
\pgfsys@useobject{currentmarker}{}%
\end{pgfscope}%
\end{pgfscope}%
\begin{pgfscope}%
\definecolor{textcolor}{rgb}{0.000000,0.000000,0.000000}%
\pgfsetstrokecolor{textcolor}%
\pgfsetfillcolor{textcolor}%
\pgftext[x=2.980706in, y=0.937169in, left, base]{\color{textcolor}{\rmfamily\fontsize{10.000000}{12.000000}\selectfont\catcode`\^=\active\def^{\ifmmode\sp\else\^{}\fi}\catcode`\%=\active\def
\end{pgfscope}%
\begin{pgfscope}%
\pgfsetbuttcap%
\pgfsetroundjoin%
\definecolor{currentfill}{rgb}{0.000000,0.000000,0.000000}%
\pgfsetfillcolor{currentfill}%
\pgfsetlinewidth{0.803000pt}%
\definecolor{currentstroke}{rgb}{0.000000,0.000000,0.000000}%
\pgfsetstrokecolor{currentstroke}%
\pgfsetdash{}{0pt}%
\pgfsys@defobject{currentmarker}{\pgfqpoint{0.000000in}{0.000000in}}{\pgfqpoint{0.048611in}{0.000000in}}{%
\pgfpathmoveto{\pgfqpoint{0.000000in}{0.000000in}}%
\pgfpathlineto{\pgfqpoint{0.048611in}{0.000000in}}%
\pgfusepath{stroke,fill}%
}%
\begin{pgfscope}%
\pgfsys@transformshift{2.883484in}{1.438105in}%
\pgfsys@useobject{currentmarker}{}%
\end{pgfscope}%
\end{pgfscope}%
\begin{pgfscope}%
\definecolor{textcolor}{rgb}{0.000000,0.000000,0.000000}%
\pgfsetstrokecolor{textcolor}%
\pgfsetfillcolor{textcolor}%
\pgftext[x=2.980706in, y=1.389880in, left, base]{\color{textcolor}{\rmfamily\fontsize{10.000000}{12.000000}\selectfont\catcode`\^=\active\def^{\ifmmode\sp\else\^{}\fi}\catcode`\%=\active\def
\end{pgfscope}%
\begin{pgfscope}%
\pgfsetbuttcap%
\pgfsetroundjoin%
\definecolor{currentfill}{rgb}{0.000000,0.000000,0.000000}%
\pgfsetfillcolor{currentfill}%
\pgfsetlinewidth{0.803000pt}%
\definecolor{currentstroke}{rgb}{0.000000,0.000000,0.000000}%
\pgfsetstrokecolor{currentstroke}%
\pgfsetdash{}{0pt}%
\pgfsys@defobject{currentmarker}{\pgfqpoint{0.000000in}{0.000000in}}{\pgfqpoint{0.048611in}{0.000000in}}{%
\pgfpathmoveto{\pgfqpoint{0.000000in}{0.000000in}}%
\pgfpathlineto{\pgfqpoint{0.048611in}{0.000000in}}%
\pgfusepath{stroke,fill}%
}%
\begin{pgfscope}%
\pgfsys@transformshift{2.883484in}{1.890817in}%
\pgfsys@useobject{currentmarker}{}%
\end{pgfscope}%
\end{pgfscope}%
\begin{pgfscope}%
\definecolor{textcolor}{rgb}{0.000000,0.000000,0.000000}%
\pgfsetstrokecolor{textcolor}%
\pgfsetfillcolor{textcolor}%
\pgftext[x=2.980706in, y=1.842591in, left, base]{\color{textcolor}{\rmfamily\fontsize{10.000000}{12.000000}\selectfont\catcode`\^=\active\def^{\ifmmode\sp\else\^{}\fi}\catcode`\%=\active\def
\end{pgfscope}%
\begin{pgfscope}%
\pgfsetbuttcap%
\pgfsetroundjoin%
\definecolor{currentfill}{rgb}{0.000000,0.000000,0.000000}%
\pgfsetfillcolor{currentfill}%
\pgfsetlinewidth{0.803000pt}%
\definecolor{currentstroke}{rgb}{0.000000,0.000000,0.000000}%
\pgfsetstrokecolor{currentstroke}%
\pgfsetdash{}{0pt}%
\pgfsys@defobject{currentmarker}{\pgfqpoint{0.000000in}{0.000000in}}{\pgfqpoint{0.048611in}{0.000000in}}{%
\pgfpathmoveto{\pgfqpoint{0.000000in}{0.000000in}}%
\pgfpathlineto{\pgfqpoint{0.048611in}{0.000000in}}%
\pgfusepath{stroke,fill}%
}%
\begin{pgfscope}%
\pgfsys@transformshift{2.883484in}{2.343528in}%
\pgfsys@useobject{currentmarker}{}%
\end{pgfscope}%
\end{pgfscope}%
\begin{pgfscope}%
\definecolor{textcolor}{rgb}{0.000000,0.000000,0.000000}%
\pgfsetstrokecolor{textcolor}%
\pgfsetfillcolor{textcolor}%
\pgftext[x=2.980706in, y=2.295303in, left, base]{\color{textcolor}{\rmfamily\fontsize{10.000000}{12.000000}\selectfont\catcode`\^=\active\def^{\ifmmode\sp\else\^{}\fi}\catcode`\%=\active\def
\end{pgfscope}%
\begin{pgfscope}%
\definecolor{textcolor}{rgb}{0.000000,0.000000,0.000000}%
\pgfsetstrokecolor{textcolor}%
\pgfsetfillcolor{textcolor}%
\pgftext[x=3.213732in,y=1.449846in,,top,rotate=90.000000]{\color{textcolor}{\rmfamily\fontsize{10.000000}{12.000000}\selectfont\catcode`\^=\active\def^{\ifmmode\sp\else\^{}\fi}\catcode`\%=\active\def
\end{pgfscope}%
\begin{pgfscope}%
\pgfsetrectcap%
\pgfsetmiterjoin%
\pgfsetlinewidth{0.803000pt}%
\definecolor{currentstroke}{rgb}{0.000000,0.000000,0.000000}%
\pgfsetstrokecolor{currentstroke}%
\pgfsetdash{}{0pt}%
\pgfpathmoveto{\pgfqpoint{2.782636in}{0.441361in}}%
\pgfpathlineto{\pgfqpoint{2.833060in}{0.441361in}}%
\pgfpathlineto{\pgfqpoint{2.883484in}{0.441361in}}%
\pgfpathlineto{\pgfqpoint{2.883484in}{2.458330in}}%
\pgfpathlineto{\pgfqpoint{2.833060in}{2.458330in}}%
\pgfpathlineto{\pgfqpoint{2.782636in}{2.458330in}}%
\pgfpathlineto{\pgfqpoint{2.782636in}{0.441361in}}%
\pgfpathclose%
\pgfusepath{stroke}%
\end{pgfscope}%
\end{pgfpicture}%
\makeatother%
\endgroup%